\documentclass[a4paper,12pt]{article}%
\usepackage{amsmath}
\usepackage{amsfonts}
\usepackage{mathrsfs}
\usepackage{amssymb}
\usepackage{amsthm}
\usepackage{MnSymbol}
\usepackage{graphics}
\usepackage{mathtools}
\usepackage{bm}
\usepackage{soul}
\usepackage{centernot}
\usepackage{oubraces}
\usepackage{cancel}
\usepackage{enumitem}
\usepackage{mathrsfs}
\usepackage{caption}
\usepackage{subcaption}
\usepackage{subcaption}
\usepackage{listings}
\usepackage{color}
\usepackage{colortbl}
\usepackage{diagbox}
\usepackage{tikz}
\usetikzlibrary{shapes.geometric}
\usetikzlibrary{arrows,arrows.meta}
\usepackage{eso-pic}
\everymath{\displaystyle}
\tikzstyle{arrow}=[arrows={-Stealth[scale=0.7]}]
\tikzstyle{shadow}=[preaction={fill=black,opacity=.5,transform canvas={xshift=0.5mm,yshift=-0.5mm},shading=radial,shading angle=20},fill=red]

\tikzset{
    treenode/.style = {shape=rectangle, rounded corners,
        draw, align=center,
        top color=white, bottom color=blue!20},
    root/.style     = {treenode, font=\footnotesize, bottom color=blue!20},
    env/.style      = {treenode, font=\ttfamily\footnotesize},
}
\usepackage{indentfirst}
\usepackage[margin=1in]{geometry}
\usepackage{times}
\usepackage{natbib}
\usepackage{rotating}
\usepackage{hyperref}%
\providecommand{\U}[1]{\protect\rule{.1in}{.1in}}

\usepackage[normalem]{ulem}

\hypersetup{bookmarksopen=true,citecolor=blue,
    linkcolor=blue,colorlinks,bookmarksopenlevel=2,pdfstartview=Fit,
    pdftitle={RandomBundles}, pdfauthor={SCandPL}}

\renewcommand{\cite}{\citet}
\renewcommand{\leq}{\leqslant}
\renewcommand{\geq}{\geqslant}

\arrayrulecolor{cyan}
\definecolor{OliveGreen}{cmyk}{0.64,0,0.95,0.40}

\makeatother

\newtheorem*{theorem*}{Theorem}
\newtheorem{definition}{Definition}
\newtheorem{remark}{Remark}
\newtheorem{lemma}{Lemma}

\newtheorem{proposition}{Proposition}

\newtheorem{example}{Example}
\newtheorem{corollary}{Corollary}

\newtheorem{fact}{Fact}

\makeatletter
\DeclareFontFamily{U}{MnSymbolA}{}
\DeclareFontShape{U}{MnSymbolA}{m}{n}{
    <-6>  MnSymbolA5
   <6-7>  MnSymbolA6
   <7-8>  MnSymbolA7
   <8-9>  MnSymbolA8
   <9-10> MnSymbolA9
  <10-12> MnSymbolA10
  <12->   MnSymbolA12}{}
\DeclareFontShape{U}{MnSymbolA}{b}{n}{
    <-6>  MnSymbolA-Bold5
   <6-7>  MnSymbolA-Bold6
   <7-8>  MnSymbolA-Bold7
   <8-9>  MnSymbolA-Bold8
   <9-10> MnSymbolA-Bold9
  <10-12> MnSymbolA-Bold10
  <12->   MnSymbolA-Bold12}{}
\DeclareSymbolFont{MnSyA}{U}{MnSymbolA}{m}{n}
\SetSymbolFont{MnSyA}{bold}{U}{MnSymbolA}{b}{n}

\DeclareRobustCommand{\overleftharpoon}{\mathpalette{\overarrow@\leftharpoonfill@}}
\DeclareRobustCommand{\overrightharpoon}{\mathpalette{\overarrow@\rightharpoonfill@}}
\def\leftharpoonfill@{\arrowfill@\leftharpoondown\mn@relbar\mn@relbar}
\def\rightharpoonfill@{\arrowfill@\mn@relbar\mn@relbar\rightharpoonup}

\DeclareMathSymbol{\leftharpoondown}{\mathrel}{MnSyA}{'112}
\DeclareMathSymbol{\rightharpoonup}{\mathrel}{MnSyA}{'100}
\DeclareMathSymbol{\mn@relbar}{\mathrel}{MnSyA}{'320}
\makeatother

\makeatletter
\def\overrightharpoonfill@{\arrowfill@\relbar\relbar\rightharpoonup}
\DeclareRobustCommand{\overrightharpoon}{\mathpalette{\overarrow@\overrightharpoonfill@}}

\def\downrightharpoonfill@{\arrowfill@\relbar\relbar\rightharpoondown}
\DeclareRobustCommand{\downrightharpoon}{\mathpalette{\raise0.2em\underarrow@\downrightharpoonfill@}}
\makeatother

\makeatletter
\DeclareRobustCommand{\triangledot}{%
  \mathrel{%
    \vphantom{\vartriangleleft}%
    \mathpalette\dot@vartriangle{{\vartriangleleft}{2.2mu}}%
  }%
}
\newcommand{\dot@vartriangle}[2]{%
  \dot@@vartriangle#1#2%
}
\newcommand{\dot@@vartriangle}[3]{%
  \ooalign{$\m@th#1#2$\cr\hidewidth$\m@th#1\mkern#3{\cdot}$\hidewidth\cr}%
}
\makeatother

\begin{document}

\title{\sc \Large Voting via Copulas\thanks{Huaxia Zeng particularly thanks Hanghui Zhang for constructive discussions. Huaxia Zeng acknowledges support from the National Natural Science Foundation of China (No.~72573105), and the Program for Professor of Special Appointment (Eastern
Scholar) at Shanghai Institutions of Higher Learning (No.~2019140015).}}
\author{Shurojit Chatterji\thanks{%
School of Economics, Singapore Management University, Singapore}~ and
Huaxia Zeng\thanks{%
School of Economics, Shanghai University of Finance and Economics, and the Key Laboratory of Mathematical Economics (SUFE), Ministry of Education, China}}
\date{\today }
\maketitle

\begin{abstract}
\noindent
This paper introduces a new family of voting rules, \textit{voting via copulas}, 
where the social planner adapts the device of copula in statistics that models dependence relations in a multivariate distribution, to aggregate marginal distributions selected by given marginal voting schemes into a joint distribution for each preference profile. The main result shows that under multidimensional single-peaked preferences, a random social choice function (RSCF) is unanimous, invariant and strategy-proof if and only if it is a voting via a copula. Analogous results are also established for the case of separable preferences, where the equal generalized random dictatorship turns out to be the unique strategy-proof RSCF that satisfies the desirable properties of unanimity, anonymity and invariance.

\medskip \noindent \textit{Keywords}:
Random social choice functions; strategy-proofness; invariance; copulas

\noindent \textit{JEL Classification}: D71.
\end{abstract}

\newpage
\section{Introduction}\label{sec:Introduction}

In economic environments, the objects of choice frequently have multiple attributes (or components). In such multidimensional settings,  particularly prominent formulations are ones where preferences are either multidimensional single-peaked \citep{BGS1993} or separable \citep{BSZ1991,LS1999}.
Deterministic mechanisms in this formulation are well studied. Truthful reporting forces these mechanisms to be decomposable, so that the decision on each of the components is made solely on the basis of marginal preferences on that component. These component-wise decisions are then pieced together to constitute the final social decision for each profile of preferences. This structure of strategy-proof mechanisms though tractable, limits the scope for economic design to the choice of a strategy-proof marginal voting rule for each component, for it leaves no flexibility for the social planner to incorporate decisions on the components in different ways depending on her objectives. We propose a class of random mechanisms that retain the simplicity associated with decomposability, in that the social planner specifies a strategy-proof random marginal voting rule on each component, but then aggregates these marginal decisions into a final joint distribution over outcomes using a device - an adaption of the copula in statistics, that allows the incorporation of dependence relations across components. The choice of copula or its weakening is then an additional instrument that a social planner can utilize to calibrate the social decision to fit with her priorities, while retaining the merit of strategy-proofness.

We illustrate the workings of our random mechanisms using the following example. An investment company is considering two projects:
Project $\alpha$, initiated by an internet company, aims to develop a next-generation AI agent;
Project $\beta$, proposed by a pharmaceutical company, focuses on 
creating  new gene therapy for treating Type-II diabetes.
The board appoints two of its members, Adam and Beth, each of which is a local expert, to vote on the adoption of the projects:
Adam is a computer scientist whose expertise is more related to Project $\alpha$,
and Beth is a biochemist whose expertise aligns more closely with Project $\beta$. 
Both Adam and Beth lead their own teams to independently investigate \textit{both} projects, and eventually formulate their own private preferences $P_{\textrm{Adam}}$ and $P_{\textrm{Beth}}$ (linear orderings) over all four subsets of the two projects: $\emptyset, \{\alpha\}, \{\beta\}$ and $\{\alpha, \beta\}$,
which respectively refer to the investment outcomes of ``Decline both projects'' $(0,0)$, ``Invest in Project $\alpha$ only'' $(1,0)$, ``Invest in Project $\beta$ only'' $(0,1)$ and ``Invest in both projects'' $(1,1)$.
After the investigation, Adam and Beth submit to the board their preferences, 
based on which the board will make a final decision via a lottery over the set of possible investment outcomes $\{0,1\}^2 = \{(0,0), (1,0), (0,1), (1,1)\}$.

The top-ranked outcome in a board member's submitted preference is regarded by the board as this member's top recommendation. 
The board's decision making will be assumed to be based on the following two criteria. 
\begin{itemize}
\item[\rm (i)]
When both members' top recommendations agree on one project, but disagree on the other,
the board follows their unanimous recommendation on the former, and favors, but not entirely the member with expertise on the latter.
 
\item[\rm (ii)] 
Whenever both members' top recommendations are polar opposites,
the outcome of declining both projects is assigned positive probability if and only if both recommend \textit{not} to invest in their respective related project of expertise. 
\end{itemize}

Does there exist a decision rule that satisfies these criteria? We propose the following simple mechanism which we claim does. It works as follows: Given Adam's and Beth's submitted preferences $P_{\textrm{Adam}}$ and $P_{\textrm{Beth}}$, where Adam's top recommendation is denoted $a \coloneqq (a^{\alpha}, a^{\beta}) \in \{0,1\}^2$ and
Beth's top recommendation is denoted $b \coloneqq (b^{\alpha}, b^{\beta}) \in \{0,1\}^2$, 
the objective is to derive a lottery $\bm{\lambda}$ over the outcomes $\{0,1\}^2$ according to the following three steps for the preference profile $(P_{\textrm{Adam}},P_{\textrm{Beth}})$ that is consistent with the aforementioned criteria.

\begin{description}
\item[\sc Step 1:] 
We postulate that the probability of \textit{not investing} a project $s \in \{\alpha, \beta\}$, denoted $\lambda^s \in [0,1]$, is determined completely by the marginal top recommendations $a^{s}$ and $b^{s}$ using a marginal voting scheme of a random dictatorship. To that end, assign each member a weight per project: $\varepsilon^{\alpha}(\textrm{Adam}) = 2/3$, $\varepsilon^{\alpha}(\textrm{Beth})= 1/3$,  
$\varepsilon^{\beta}(\textrm{Adam}) = 1/3$ and $\varepsilon^{\beta}(\textrm{Beth})= 2/3$, and then compute the marginal probability of not investing:
        $\lambda^{s} = \varepsilon^s(\textrm{Adam}) \times \bm{1}(a^s=0) + \varepsilon^s(\textrm{Beth}) \times \bm{1}(b^s=0) \in \{0,1/3,2/3,1\}$ and the marginal probability of investing: $1-\lambda^s$.\footnote{Throughout the paper, $\bm{1}(\cdot)$ represents an indicator function.}

\item[\sc Step 2:]
We next aggregate the marginal decisions and generate a \textit{cumulative distribution} over $\{0,1\}^2$. To this end, we introduce a particular function below
\begin{align*}
    \mathcal{C}(\theta^{\alpha}, \theta^{\beta}) = \max \big(\theta^{\alpha}+ \theta^{\beta}-1,0 \big)~ \textrm{for all}~\big(\theta^{\alpha}, \theta^{\beta}\big) \in [0,1]^2,
\end{align*}
to generate the following cumulative probabilities:
\begin{align*}
    \textrm{Prob}(\{0\}\times \{0\}) = &~ \mathcal{C}(\lambda^{\alpha},\lambda^{\beta}) =\max(\lambda^{\alpha}+\lambda^{\beta}-1,0),\\
    \textrm{Prob}(\{0,1\}\times \{0\}) = &~ \mathcal{C}\big(\lambda^{\alpha}+(1-\lambda^{\alpha}),\lambda^{\beta}\big)
    = \mathcal{C}(1,\lambda^{\beta}) =\lambda^{\beta},\\
    \textrm{Prob}(\{0\}\times \{0,1\}) = &~ \mathcal{C}\big(\lambda^{\alpha}, \lambda^{\beta}+(1-\lambda^{\beta})\big)=  \mathcal{C}(\lambda^{\alpha},1)
    =\lambda^{\alpha}, ~\textrm{and}\\
    \textrm{Prob}(\{0,1\}\times \{0,1\}) = &~ \mathcal{C}\big(\lambda^{\alpha}+(1-\lambda^{\alpha}), \lambda^{\beta}+(1-\lambda^{\beta})\big)
    = \mathcal{C}(1, 1) = 1.
\end{align*}
\item[\sc Step 3:] We last derive a final decision - a lottery $\bm{\lambda}$ over $\{0,1\}^2$ from the cumulative probabilities above, for the preference profile $(P_{\textrm{Adam}},P_{\textrm{Beth}})$:
\begin{align*}
    \left[
    \begin{array}{cc}
        \bm{\lambda}[(0,1)] & \bm{\lambda}[(1,1)]\\
        \bm{\lambda}[(0,0)] & \bm{\lambda}[(1,0)]
    \end{array}
    \right]
    = &~\left[
        \begin{array}{cc}
            \lambda^{\alpha}-\max(\lambda^{\alpha}+\lambda^{\beta}-1,0) & 1-\lambda^{\alpha}-\lambda^{\beta}+\max(\lambda^{\alpha}+\lambda^{\beta}-1,0)\\
            \max(\lambda^{\alpha}+\lambda^{\beta}-1,0) & \lambda^{\beta}-\max(\lambda^{\alpha}+\lambda^{\beta}-1,0)
        \end{array}
        \right].
\end{align*}

\medskip

\end{description}
We call this mechanism a \textit{voting via a copula} as the function $\mathcal{C}$ used in Step 2 is a copula \citep[Definition 2.2.2 of][]{N2006}, which by Sklar's Theorem \citep{S1959} generates a well-defined lottery over outcomes $\{0,1\}^2$ for each profile of submitted preferences.

Note that by construction the criteria of the board are satisfied.
First, for instance, given $a = (0,0)$ and $b = (0,1)$,
the board follows the two members' unanimous recommendation ($a^{\alpha} = b^{\alpha} = 0$) to not invest in Project $\alpha$,
(\textit{i.e.}, $\bm{\lambda}[(1,0)] = \bm{\lambda}[(1,1)] = 0$), and favors, but not entirely the board member Beth who has expertise on Project $\beta$ (\textit{i.e.}, $ \bm{\lambda}[(0,1)] = 2/3>1/3 = \bm{\lambda}[(0,0)]>0$).
Second, whenever $a^{\alpha} \neq b^{\alpha}$ and $a^{\beta} \neq b^{\beta}$,
it must be the case that $\lambda^{\alpha} \in \{1/3, 2/3\}$ and $\lambda^{\beta} \in \{1/3, 2/3\}$, and hence
we know $\bm{\lambda}[(0,0)] =\max(\lambda^{\alpha}+\lambda^{\beta}-1,0) > 0$ if and only if $\lambda^{\alpha} = 2/3$ and $\lambda^{\beta}= 2/3$,
which imply $a^{\alpha} = 0$ and $b^{\beta} = 0$, \textit{that is}, each member recommends not investing in its  project of expertise.

Moreover, Proposition \ref{prop:strategy-proofness} of this paper implies that this mechanism always provides each one of the two board members incentive to truthfully submit the preference,
when the preference over the four outcomes $\{0,1\}^2$ has the following  structure: 
whenever $(x^{\alpha}, x^{\beta}) \in \{0,1\}^2$ is considered the best outcome,
the polar opposite $(1-x^{\alpha}, 1-x^{\beta})$ is the worst.
Importantly\textbf{}, Proposition \ref{prop:grd} of this paper tells that this mechanism is distinct from generalized random dictatorships - an important family of mechanisms in the literature of strategic voting \citep[\textit{e.g.},][]{CRS2012}. 
Indeed, no generalized random dictatorship can satisfy both criteria of the board.\footnote{See the definition of a generalized random dictatorship in Section \ref{sec:rdgrd} and the verification in Appendix \ref{app:sm}-\ref{app:nogrd}.}

Next, we turn to a variant of the original mechanism above.
Given a profile of sincere preferences $(P_{\textrm{Adam}},P_{\textrm{Beth}})$, where the corresponding top recommendations are $a \coloneqq (a^{\alpha}, a^{\beta})$ and $b \coloneqq (b^{\alpha}, b^{\beta})$, 
notice that the combination of both members' recommendations on their related projects $(a^{\alpha}, b^{\beta})$ is naturally a favorable compromise, and thereby deserves to be selected with a high probability.
Sticking to the original marginal voting schemes, in order to improve the performance of the original mechanism in admitting the favorable compromise, the board modifies the copula $\mathcal{C}$ slightly to the following: 
\begin{align*}
\mathscr{C}(\theta^{\alpha}, \theta^{\beta}) = 
\left\{
\begin{array}{ll}
1/3 & \textrm{if}~\theta^{\alpha} = \theta^{\beta} = 1/3;\\
2/3 & \textrm{if}~\theta^{\alpha} = \theta^{\beta} = 2/3;\\
\max(\theta^{\alpha}+\theta^{\beta}-1, 0) & \textrm{otherwise,}
\end{array}
\right.
\end{align*}
and adopts it to aggregate the marginal decisions.
Though the new function $\mathscr{C}$ violates the requirement of $m$-monotonicity  of a copula in statistics,
it by leveraging the discrete model setting continues to deliver for each preference profile a valid lottery over the outcomes $\{0,1\}^2$ (see Fact \ref{fact:well-definedness}) that preserves strategy-proofness (see Proposition \ref{prop:strategy-proofness}).
We continue to call the new mechanism a \textit{voting via a copula}, as $\mathscr{C}$ is an adaption the copula $\mathcal{C}$, and share a deep connection to copulas in statistics (see Remark \ref{rem:copulawrtmvs} in Appendix \ref{app:copula}).
Compared to the original mechanism, 
the favorable compromise at each preference profile receives a weakly or strictly higher probability in the new mechanism,
for instance, given a preference profile $(P_{\textrm{Adam}},P_{\textrm{Beth}})$, where the top recommendations are $a = (1,0)$ and $b = (0,1)$, the probability assigned to the favorable compromise $(1,1)$ increases to $2/3$ from $1/3$ in the original mechanism.
Moreover, we identify a key feature embedded in the function $\mathscr{C}$: \textit{disjoint additivity},
which enables us to reframe the new mechanism as a generalized random dictatorship (see Proposition \ref{prop:grd}).\footnote{The first criterion is still satisfied by the new mechanism as the same marginal voting schemes are adopted. However, as no generalized random dictatorship satisfies both criteria of the board, the new mechanism must violate the second criterion.}

Last, the board appoints a third board member Cain to join the voting, 
applies new marginal voting schemes of random dictatorships with 
redistributed weights per project: $\tilde{\varepsilon}^{\alpha}(\textrm{Adam}) = 1/2$,
$\tilde{\varepsilon}^{\alpha}(\textrm{Beth}) = 1/3$ and  $\tilde{\varepsilon}^{\alpha}(\textrm{Cain}) =1/6$;
$\tilde{\varepsilon}^{\beta}(\textrm{Adam})  = 1/3$,
$\tilde{\varepsilon}^{\beta}(\textrm{Beth})= 1/2$ and $\tilde{\varepsilon}^{\beta}(\textrm{Cain}) =1/6$, and continues to adopt the copula $\mathcal{C}$ to produce the final decision.
Given two distinct preference profiles $(P_{\textrm{Adam}}, P_{\textrm{Beth}}, P_{\textrm{Cain}})$ and $(\hat{P}_{\textrm{Adam}}, \hat{P}_{\textrm{Beth}}, \hat{P}_{\textrm{Cain}})$, where the corresponding top recommendations are
$(a,b,c) = \big((0,0),(1,1),(1,0)\big)$ and $(\hat{a}, \hat{b},\hat{c}) = \big((1,1), (0,0), (0,1)\big)$,
notice that the same marginal probability of not investing is produced:
\begin{align*}
\lambda^{\alpha} = &~ \tilde{\varepsilon}^{\alpha}(\textrm{Adam}) = 1/2
= 1/3+1/6 = \tilde{\varepsilon}^{\alpha}(\textrm{Beth})+\tilde{\varepsilon}^{\alpha}(\textrm{Cain}) = \hat{\lambda}^{\alpha}~ \textrm{and}\\
\lambda^{\beta} = &~ \tilde{\varepsilon}^{\beta}(\textrm{Adam})+\tilde{\varepsilon}^{\beta}(\textrm{Cain}) = 1/3+1/6 = 1/2
=\tilde{\varepsilon}^{\beta}(\textrm{Beth}) = \hat{\lambda}^{\beta},
\end{align*}
and the copula $\mathcal{C}$ then yields the same probability for declining both projects, \textit{i.e.}, $\bm{\lambda}[(0,0)] = \mathcal{C}(\lambda^{\alpha}, \lambda^{\beta}) = \mathcal{C}(\hat{\lambda}^{\alpha}, \hat{\lambda}^{\beta}) = \hat{\bm{\lambda}}[(0,0)]$.
This reveals an important property in our mechanism: 
whenever the same cumulative marginal probabilities are produced across distinct preference profiles, the same overall cumulative probability is generated.
We generalize this property to an axiom, called \textit{invariance}, for a random social choice function (or RSCF) that selects a lottery over alternatives for each profile of voters' reported preferences,
which requires the RSCF to prescribe for two profiles of preferences the same joint probability over two subsets of alternatives if the corresponding cumulative marginal probabilities are the same at each component.\footnote{Voting via copulas in the first two heuristic examples indeed satisfy invariance vacuously. We add a third board member Cain into voting so that an explicit instance demonstrating invariance can be clearly presented.}
Our principal finding is a characterization result for RSCFs defined on multidimensional single-peaked preferences - a generalization of the aforementioned preference structure: every RSCF that satisfies the standard axioms of strategy-proofness and unanimity  
and the new additional axiom of invariance, must be a voting via a copula. 
While invariance exogenously imposes a constraint on an RSCF's selection of lotteries, 
it substantially adds tractability to an RSCF, as no extra information other than the marginal distributions is evoked to differentiate the overall social outcomes.
Apart from tractability, the axiom of invariance has some appeal in terms of fairness: coalitions composed of possibly different sets of agents that exercise identical power over the choice of the marginal decision for all components, have equal say in determining the overall probability over outcomes (see Remark \ref{rem:fairness} of Section \ref{sec:results}-\ref{sec:invariance}). Additional characterization results for the case of separable preferences follow from these results.

The remainder of the paper is organized as follows.
In Section \ref{sec:preliminaries}, we specify the model.
In Section \ref{sec:results}, we introduce the device of copula w.r.t.~marginal voting schemes and the mechanism of voting via a copula, and establish the characterization result,
while Section \ref{sec:application} extends the result to the multidimensional model with separable preferences. 
Section \ref{sec:conclusion} contains a literature review and final remarks. All proofs and verifications are gathered in the Appendix.

\section{Preliminaries}
\label{sec:preliminaries}

Let $A = \times_{s \in \mathcal{M}}A^{s}$ be the set of alternatives represented as a \textbf{Cartesian product}
of multiple sets, 
where $\mathcal{M} \coloneqq \{1, \dots, m\} \subseteq \mathbb{Z}_+$ with $m \geq 2$ is a set of finitely many components,
$A^s$ called a component set contains at least two and finitely many elements for each $s \in \mathcal{M}$, and
an element in $A^{s}$ is denoted by $a^{s}$.
Hence, an alternative is represented by an $m$-tuple,
\emph{i.e.}, $a \coloneqq (a^1, \dots, a^{m})= (a^{s}, a^{-s})$.
Given two alternatives $a, b \in A$, let $\mathcal{M}(a,b) \coloneqq \{s \in \mathcal{M}: a^s \neq b^s\}$
denote the set of components where $a$ and $b$ disagree with.
%Given two alternatives $a, b\in A$ and a nonempty subset $M \subseteq \mathcal{M}$,
%let $a \mathrel{M} b \coloneqq \big(a^M, b^{-M}\big)$ denote the alternative that agrees with $a$ on every component of $M$ and
%agrees with $b$ on every component out of $M$.
%Given $s \in M$ and $x^{-s}\in A^{-s}$,
%let $(A^s, x^{-s}) \coloneqq \{a \in A: a^{-s} = x^{-s}\}$.
%Given two alternatives $a,b\in A$, let $M(a,b) \coloneqq \{s \in M: a^s \neq b^s\}$ denote the set of components on which $a$ and $b$ disagree.
%In particular, $a$ and $b$ are said \textbf{similar}
%if $|M(a,b)| = 1$.
%
Throughout the paper, for each $s \in \mathcal{M}$, we further fix a underlying linear order $<^s$ over $A^s$ (\textit{i.e.}, a complete, antisymmetric and transitive binary relation), and
highlight the left-extreme element $\underline{a}^s \coloneqq \min\nolimits^<A^s$ and
the right-extreme element $\overline{a}^s \coloneqq \max\nolimits^{<^s}A^s$.
%and let $X \coloneqq \times_{s \in \mathcal{M}} \big\{\underline{a}^s, \overline{a}^s\big\}$ denote the subset of alternatives assembled by the extreme elements.
Thus, we have a \textbf{grid} $< \,\coloneqq \times_{s \in \mathcal{M}}<^s$, and two particular alternatives $\underline{a} \coloneqq (\underline{a}^1, \dots, \underline{a}^m)$ and 
$\overline{a} \coloneqq (\overline{a}^1, \dots, \overline{a}^m)$.
Given $s \in \mathcal{M}$ and $a^s, b^s \in A^s$, let $\langle a^s, b^s\rangle \coloneqq \{x^s \in A^s: a^s \leqslant^s x^s \leqslant^s b^s\; \textrm{or}\; b^s \leqslant^s x^s \leqslant^s a^s\}$ denote the set of elements located between $a^s$ and $b^s$ on $<^s$,\footnote{The notation $a^s \leqslant^s b^s$ denotes either $a^s <^s b$ or $a^s = b^s$.} called the \textbf{interval} between $a^s$ and $b^s$.
In particular, two distinct elements $a^s$ and $b^s$ are called \textbf{neighbors} on $<^s$ if
$\langle a^s, b^s\rangle = \{a^s, b^s\}$.
Given $a^s \in A^s$ with $\underline{a}^s < a^s$, 
let $\mathring{a}^s$ denote the \textit{left neighbor} of $a^s$ on $<^s$, \textit{i.e.}, $\mathring{a}^s <^s a^s$ and $\langle \mathring{a}^s, a^s\rangle = \{\mathring{a}^s, a^s\}$.
Analogously, given $a,b \in A$,
let $\langle a, b\rangle \coloneqq \{x \in A: x^s \in \langle a^s, b^s\rangle\; \textrm{for all}\;s \in \mathcal{M}\}$ denote the set of alternatives located between $a$ and $b$ on the grid $<$, called the \textbf{minimum box} between $a$ and $b$.

Let $N \coloneqq \{1, \dots, n\}$ be a finite set of voters with $n \geq 2$.
Each voter $i$ has a private preference ordering $P_{i}$ over $A$ which is a linear order.
For any $a, b \in A$,
$a\mathrel{P_{i}}b$ is interpreted as ``$a$ is strictly preferred to $b$
according to $P_{i}$''.
Let $r_{k}(P_{i})$, where $1 \leq k \leq |A|$, denote the $k$th ranked
alternative in $P_{i}$.
%Given two preferences $P_i$ and $P_i'$,
%let $\Gamma(P_i, P_i') = \{(a,b)\in A^2: a\mathrel{P_i}b\; \textrm{and}\; b\mathrel{P_i'}a\}$ collect each pair of alternatives that are oppositely ranked across $P_i$ and $P_i'$,
%where the first alternative in a pair outranks the second in the preference $P_i$.
For ease of presentation, let $r_1(P_i)^s$ and $r_1(P_i)^{-s}$ respectively denote the element at the component $s$ and the elements elsewhere in the top-ranked alternative (or the preference peak) of $P_i$, \textit{i.e.}, $[r_1(P_i) = a] \Rightarrow [r_1(P_i)^s = a^s\; \textrm{and}\; r_1(P_i)^{-s} = a^{-s}]$.
Let $\mathbb{P}$ denote the set of \emph{all} linear orders over $A$.
The set of admissible preferences is a set $\mathbb{D} \subseteq \mathbb{P}$, referred
to as a \textbf{preference domain}.\footnote{Throughout this paper, $\subseteq$ and $\subset$ denote the weak and strict inclusion relations respectively.}
Throughout the paper, we assume a preference domain $\mathbb{D}$ in question to be \textbf{minimally rich}, \textit{that is}, for each $a \in A$, there exists $P_i \in \mathbb{D}$ such that $r_1(P_i) = a$. 
A \textbf{preference profile} is an $n$-tuple $P \coloneqq (P_{1}, \dots, P_{n})
= (P_{i}, P_{-i}) \in \mathbb{D}^{n}$.
Let $A^n \coloneqq \underset{n}{\underbrace{A \times \dots \times A}}$ denote a Cartesian product of the alternative set $A$.
An $n$-tuple $\bm{x} \coloneqq (x_1, \dots, x_n) \in A^n$ is called a \textbf{voting profile} of all $n$ voters, where for each $i \in N$, $x_i$ represents a preference peak of voter $i$.
In particular, two voting profiles $\bm{x} \coloneqq (x_1, \dots, x_n) \in A^n \coloneqq $ and $\bm{x}' \coloneqq (x_1', \dots, x_n') \in A^n$ are called \textbf{neighbor voting profiles} if there exist $i \in N$ and $s \in \mathcal{M}$ such that $x_i^s$ and $x_i^{s\,\prime}$ are neighbors on $<^s$, $x_i^{-s} = x_i^{-s\, \prime}$ and $x_j = x_j'$ for all $j \in N \backslash \{i\}$.
Analogously, given $s \in \mathcal{M}$, let $P_i^s$ be a linear order over $A^s$, called a \textbf{marginal preference}, $\mathbb{P}^s$ contain all marginal preferences, and
$\mathbb{D}^s \subseteq \mathbb{P}^s$ denote a \textbf{marginal domain}. 
Clearly, $r_k(P_i^s)$ denotes the $k$th ranked elements in the marginal preference $P_i^s$, where $k \in \{1, \dots, |A^s|\}$.
Let $[A^s]^n \coloneqq \underset{n}{\underbrace{A^s \times \dots \times A^s}}$ denote a Cartesian product of $A^s$, and $\bm{x}^s \coloneqq (x_1^s, \dots, x_n^s) \in [A^s]^n$ be a marginal voting profile of all $n$ voters.

A \textbf{lottery} over $A$ is a vector $\bm{\lambda} \in \mathbb{R}_+^{|A|}$ such that $\sum\nolimits_{a \in A}\bm{\lambda} [a]= 1$, where $\bm{\lambda} [a]$ is the probability assigned to the alternative $a \in A$. 
Let $\Delta(A)$ denote the set of all lotteries over $A$.
Clearly, an alternative $a \in A$ represents a \textit{degenerate} lottery that $a$ receives probability 1.
Fixing a lottery $\bm{\lambda} \in \Delta(A)$, given $a,b \in A$ with $a^s <^s b^s$ for each $s \in \mathcal{M}(a, b)$, 
let $\bm{\lambda}\big|_{a}^{b} \coloneqq \sum\nolimits_{x \in \langle a,\, b\rangle}\bm{\lambda}[x]$
denote the total probability cumulated in the minimum box $\langle a,b \rangle$.
Similarly, for each $s \in \mathcal{M}$, let $\Delta(A^s)$ denote the set of all lotteries over $A^s$; 
we simply call $\lambda^s \in \Delta(A^s)$ a \textbf{marginal lottery}; an element $a^s \in A^s$ also represents a \textit{degenerate} marginal lottery.
Given $s \in \mathcal{M}$, $\lambda^s \in \Delta(A^s)$ and $a^s,b^s\in A^s$ with $a^s \leq^s b^s$, 
let $\lambda^s\big|_{a^s}^{b^s} \coloneqq \sum\nolimits_{x^s \in \langle a^s,\, b^s\rangle}\lambda^s[x^s]$
denote the probability cumulated in the interval $\langle a^s, b^s\rangle$.
Moreover, let $\textrm{CR}(\lambda^s) \coloneqq \left\{\alpha^s \in [0,1]: \alpha^s = \lambda^s\big|_{\underline{a}^s}^{a^s}~\textrm{for some}~a^s \in A^s\right\}$ denote the \textbf{cumulative range} of $\lambda^s$. 
It is clear that $1 \in \textrm{CR}(\lambda^s)$, and $0 \in \textrm{CR}(\lambda^s)$ if and only if $\lambda^s[\underline{a}^s] = 0$.
Given $\bm{\lambda} \in \Delta(A^s)$, 
for each $s \in \mathcal{M}$ and $a^s \in A^s$, let 
$\bm{\lambda}^s[a^s] \coloneqq \sum\nolimits_{x^{-s} \in A^{-s}} \bm{\lambda}[(a^s, x^{-s})]$.
It is clear that $\bm{\lambda}^s[a^s] \geq 0$ for all $a^s \in A^s$ and $\sum\nolimits_{a^s \in A^s}\bm{\lambda}^s[a^s] = 1$,
which indicate that $\bm{\lambda}^s$ is a marginal lottery.
Henceforth, we call $\bm{\lambda}^s$ the \textbf{induced marginal lottery} of $\bm{\lambda}$ at the component $s$. 

We adopt the notion of first-order stochastic dominance to compare lotteries or marginal lotteries.
Formally,
a lottery $\bm{\lambda} \in \Delta(A)$ first-order stochastically dominates a lottery $\bm{\lambda}' \in \Delta(A)$ according to a preference $P_i$, denoted $\bm{\lambda} \mathrel{[P_i]^{\textrm{sd}}} \bm{\lambda}'$, if
we have 
$\sum\nolimits_{k = 1}^{t}\bm{\lambda} [r_k(P_i)] \geq \sum\nolimits_{k = 1}^{t}\bm{\lambda}' [r_k(P_i)]$ for all $t = 1, \dots, |A|$.
Similarly, 
given $s \in \mathcal{M}$,
a marginal lottery $\lambda^s \in \Delta(A^s)$ first-order stochastically dominates a marginal lottery $\lambda^{s\,\prime} \in \Delta(A^s)$ according to a marginal preference $P_i^s$, denoted $\lambda^s \mathrel{[P_i^s]^{\textrm{sd}}} \lambda^{s\, \prime}$ if
we have 
$\sum\nolimits_{k = 1}^{t}\lambda^s [r_k(P_i^s)] \geq \sum\nolimits_{k = 1}^{t}\lambda^{s\,\prime} [r_k(P_i^s)]$ for all $t = 1, \dots, |A^s|$.
It is important to mention that the first-order stochastic dominance is a transitive binary relation, \textit{that is}, 
$\big[\bm{\lambda}\mathrel{[P_i]^{\textrm{sd}}}\bm{\lambda}'~\textrm{and}~\bm{\lambda}'\mathrel{[P_i]^{\textrm{sd}}}\bm{\lambda}''\big]
\Rightarrow \big[\bm{\lambda}\mathrel{[P_i]^{\textrm{sd}}}\bm{\lambda}''\big]$.

%Given $s \in \mathcal{M}$ and a marginal lottery $\mu^s \in \Delta(A^s)$, according to $<^s$, let $F^{\mu^s}(a^s) \coloneqq \mu^s [\langle \underline{a}^s, a^s\rangle]$ denote the \textbf{cumulative probability} on elements from the left extreme $\underline{a}^s$ up to $a^s$.
%Analogously, given a lottery $\lambda \in \Delta(A)$, according to the grid $<$,
%let $F^{\lambda}(a) \coloneqq \lambda[\langle \underline{a}, a\rangle]$ denote the cumulative probability on $\langle \underline{a}, a\rangle$. 

\subsection{Random social choice functions}

A \textbf{Random Social Choice Function} (or \textbf{RSCF}) is a mapping $\varphi: \mathbb{D}^{n} \rightarrow \Delta(A)$, which associates to each preference profile $P \in \mathbb{D}^{n}$, a ``socially desirable'' lottery $\varphi(P) \in \Delta(A)$, where
 $\varphi(P)[a]$ represents the probability with which $a$ is selected as the social outcome at $P$.
In particular, a \textbf{Deterministic Social Choice Function} (or \textbf{DSCF}) $f: \mathbb{D}^{n} \rightarrow A$ is an RSCF that chooses a degenerate lottery (equivalently, an alternative) at each preference profile.
%For ease of presentation, without creating any notational confusion, we henceforth write a DSCF as $f: \mathbb{D}^{n} \rightarrow A$, where $f(P)$ represents the alternative (equivalently, the degenerate lottery) selected by $f$ at the preference profile $P$.
We require an RSCF $\varphi: \mathbb{D}^{n}
\rightarrow \Delta(A)$  to be \textbf{unanimous}, \emph{i.e.},
for all $a \in A$ and $P \in \mathbb{D}^n$,
we have
$\big[r_{1}(P_{i}) = a\; \textrm{for all}\; i \in N\big] \Rightarrow \big[\varphi(P)[a] = 1\big]$.
We also require an RSCF to provide each voter incentives to  report sincere preference, regardless of others' reports.
Formally, an RSCF $\varphi: \mathbb{D}^n \rightarrow \Delta(A)$ is \textbf{%
strategy-proof} if for all $i \in N$, $P_{i}, P_{i}^{\prime } \in \mathbb{D}$
and $P_{-i} \in \mathbb{D}^{n-1}$, we have $\varphi(P_i, P_{-i}) \mathrel{[P_i]^{\textrm{sd}}} \varphi(P_i', P_{-i})$.
%Correspondingly, a DSCF $f: \mathbb{D}^{n} \rightarrow A$ is strategy-proof if for all $i \in N$, $P_{i}, P_{i}^{\prime } \in \mathbb{D}$
%and $P_{-i} \in \mathbb{D}^{n-1}$, we have $[f(P_i, P_{-i}) \neq f(P_i', P_{-i})] \Rightarrow [f(P_i, P_{-i}) \mathrel{P_i} f(P_i', P_{-i})]$.
%Furthermore, anonymity and the tops-only property are two desirable properties for designing an RSCF.
Next, we consider the property that ensures that the social outcome at each preference profile is completely determined by the preference peaks. 
Formally, an RSCF $\varphi: \mathbb{D}^n \rightarrow \Delta(A)$ satisfies \textbf{the tops-only property} if 
for all $(P_1, \dots, P_n),(P_1', \dots, P_n') \in \mathbb{D}^n$, we have
$\big[r_1(P_i) = r_1(P_i')\; \textrm{for all}\;\, i \in N \big]\Rightarrow \big[\varphi(P_1, \dots, P_n) = \varphi(P_1', \dots, P_n')\big]$.
Clearly, a tops-only RSCF $\varphi: \mathbb{D}^n \rightarrow \Delta(A)$ degenerates to a \textbf{voting scheme} $\phi: A^n \rightarrow \Delta(A)$ (\textit{i.e.}, a function that assigns to each voting profile $\bm{x} \in A^n$ a lottery $\phi(\bm{x}) \in \Delta(A)$) such that for all $(x_1, \dots, x_n) \in A^n$ and $(P_1, \dots, P_n) \in \mathbb{D}^n$,
$\left[x_i=r_1(P_i)~\textrm{for all}~i \in N\right] \Rightarrow \big[\phi(x_1, \dots, x_n) = \varphi(P_1, \dots, P_n)\big]$.
Analogously, given $s \in \mathcal{M}$,
a \textbf{marginal voting scheme} is a function $\phi^s: [A^s]^n \rightarrow \Delta(A^s)$ that assigns to each  $\bm{x}^s \in [A^s]^n$, a marginal lottery $\phi^s(\bm{x}^s) \in \Delta(A^s)$.
A marginal voting scheme $\phi^s: [A^s]^n \rightarrow \Delta(A^s)$ is \textbf{deterministic} if it selects a degenerate marginal lottery at each marginal voting profile, and hence is simply rewritten as $\phi^s: [A^s]^n \rightarrow A^s$.
Throughout the paper, each marginal voting scheme $\phi^s: [A^s]^n \rightarrow \Delta(A^s)$ in question is assumed to satisfy unanimity, \textit{that is}, $\phi^s(a^s, \dots, a^s)[a^s] = 1$ for all $a^s \in A^s$.
Given a marginal domain $\mathbb{D}^s$,
a marginal voting scheme $\phi^s: [A^s]^n \rightarrow \Delta(A^s)$ is  strategy-proof on $\mathbb{D}^s$ if for all $i \in N$, $P_i^s, P_i^{s\,\prime} \in \mathbb{D}^s$ and $P_j^s \in \mathbb{D}^s$ for all $j \in N\backslash \{i\}$, 
given $r_1(P_i^s) \coloneqq x_i^s$, $r_1(P_i^{s\, \prime}) \coloneqq x_i^{s\, \prime}$ and
$r_1(P_j^s) \coloneqq x_j^s$ for each $j \in N\backslash \{i\}$,
we have $\phi^s(x_i^s, x_{-i}^s) \mathrel{[P_i^s]^{\textrm{sd}}} \phi^s(x_i^{s\,\prime}, x_{-i}^s)$.
Given the marginal voting scheme $\phi^s: [A^s]^n \rightarrow \Delta(A^s)$,
we collect the cumulative ranges of all marginal lotteries selected by $\phi^s$ to define 
$\textrm{CR}(\phi^s) \coloneqq \mathop{\cup}\limits_{\bm{x}^s \in [A^s]^n} \textrm{CR}\big(\phi^s(\bm{x}^s)\big)$, called the cumulative range of $\phi^s$.

Finally, an anonymous RSCF makes the social outcomes immune to the identities of voters.
Formally, an RSCF $\varphi: \mathbb{D}^n \rightarrow \Delta(A)$ is \textbf{anonymous} if 
for all $(P_1, \dots, P_n) \in \mathbb{D}^n$ and permutations $\sigma: N \rightarrow N$,
we have $\varphi(P_1, \dots, P_n) = \varphi(P_{\sigma(1)}, \dots, P_{\sigma(n)})$. Of course, the property of anonymity also applies for marginal voting schemes.

\subsection{Multidimensional single-peaked preferences}

Following the preference restriction of multidimensional single-peakedness introduced by \citet{BGS1993},  
a preference $P_i$ is \textbf{multidimensional single-peaked} w.r.t.~the grid $<$
if for all distinct $a, b \in A$, we have $\big[a \in \langle r_1(P_i), b\rangle\big] \Rightarrow \big[a \mathrel{P_i}b \big]$.
Let $\mathbb{D}_<$ be \textbf{the multidimensional single-peaked domain} that contains all multidimensional single-peaked preferences w.r.t.~$<$.
Given $s \in \mathcal{M} $, a marginal preference $P_i^s$ is \textbf{single-peaked} w.r.t.~the underlying linear order $<^s$
if for all distinct $a^s, b^s \in A^s$, we have $\big[a^s \in \langle r_1(P_i^s), b^s\rangle\big] \Rightarrow \big[a^s \mathrel{P_i^s}b^s \big]$.
Let $\mathbb{D}_{<^s}$ be \textbf{the marginal single-peaked domain} that contains all marginal single-peaked preferences w.r.t.~$<^s$.

\subsection{Random dictatorships and generalized random dictatorships}\label{sec:rdgrd}

We introduce two well-studied classes of RSCFs, random dictatorships and generalized random dictatorships.
Formally, an RSCF $\varphi: \mathbb{D}^{n} \rightarrow \Delta(A)$ is a \textbf{random dictatorship} if 
there exists a \textit{dictatorial-coefficient function} $\varepsilon: N \rightarrow [0,1]$ with
$\sum\nolimits_{i \in N}\varepsilon(i) = 1$ such that for all $(P_1, \dots, P_n) \in \mathbb{D}^n$ and $a \in A$, we have
$\varphi(P_1, \dots, P_n)[a] = \sum\nolimits_{i \in N} \varepsilon (i) \bm{1}\big(r_1(P_i) = a\big)$.
For ease of presentation, we henceforth  abuse notation without creating any confusion by letting $\varepsilon(J) \coloneqq \sum\nolimits_{i \in J}\varepsilon(i)$ for each coalition $J \subseteq N$.
It is clear that a random dictatorship is a unanimous, tops-only and strategy-proof RSCF, and further satisfies anonymity if and only if $\varepsilon(i) =1/n$ for all $i \in N$.
Similarly, given $s \in \mathcal{M}$, we call a marginal voting scheme $\phi^s: [A^s]^n \rightarrow \Delta(A^s)$ a (marginal) random dictatorship if there exists a (marginal) dictatorial-coefficient function $\varepsilon^s: N \rightarrow [0,1]$ with
$\sum\nolimits_{i \in N}\varepsilon^s(i) = 1$ such that for all $\bm{x}^s \coloneqq (x_1^s, \dots, x_n^s) \in [A^s]^n$ and $a^s \in A^s$, 
$\phi^s(\bm{x}^s)[a^s] = \sum\nolimits_{i \in N} \varepsilon^s (i) \bm{1}(x_i = a^s)$.
It is easy to show that $\textrm{CR}(\phi^s) = \{\varepsilon^s(J): J \subseteq N\}$.

Let $ (i^1, \dots, i^m) \in N^m$ denote an $m$-tuple of voters, called a \textbf{voter sequence},
which can be reinterpreted as follows: for each $s \in \mathcal{M}$, the voter $i^s$ is fixed as a dictator at the component $s$.
Given a preference profile $P\coloneqq (P_1, \dots, P_n) \in \mathbb{D}$, according to a voter sequence $ (i^1, \dots, i^m) \in N^m$,
we can for each component $s \in \mathcal{M}$ elicit the element $r_1(P_{i^s})^s$ from voter $i^s$'s preference peak $r_1(P_{i^s})$, and assemble the alternative $\big(r_1(P_{i^1})^1, \dots, r_1(P_{i^m})^m\big)$.
An RSCF $\varphi: \mathbb{D}^{n} \rightarrow \Delta(A)$ is a \textbf{generalized random dictatorship} if 
there exists a \textit{generalized dictatorial-coefficient function} 
$\gamma: N^m \rightarrow [0,1]$ with $\sum\nolimits_{(i^1,\, \dots,\, i^m) \in N^m} \gamma(i^1,\, \dots,\, i^m) = 1$ such that for all $P \in \mathbb{D}^n$ and $a  \in A$, we have
$\varphi(P)[a] = \sum\nolimits_{(i^1,\, \dots,\, i^m) \in N^m} \gamma(i^1,\, \dots,\, i^m)\bm{1}
\Big(\big(r_1(P_{i^1})^1, \dots, r_1(P_{i^m})^m\big) = a\Big)$.
In particular, if $\sum\nolimits_{i \in N} \gamma(i, \dots, i) = 1$, then the generalized random dictatorship $\varphi$ degenerates to a random dictatorship;
if $\gamma(i^1, \dots, i^m) = 1/n^{m}$ for all $(i^1, \dots, i^m) \in N^m$, we call $\varphi$ \textbf{the equal generalized random dictatorship}, which is \textit{one} instance satisfying anonymity.\footnote{If $\gamma(i, \dots, i) = 1/n$ for all $i \in N$, $\varphi$ degenerates to an anonymous random dictatorship.}
It is clear that a generalized random dictatorship is unanimous, and satisfies the tops-only property.
The class of generalized random dictatorships is a \textit{proper subclass} of strategy-proof RSCFs defined on the multidimensional single-peaked domain.\footnote{By the Gibbard-Satterthwaite theorem \citep{G1973,S1975} and Theorem 1 of \citet{G1977}, some preference restriction must be imposed to ensure strategy-proofness of generalized random dictatorships. \citet{CZ2019} identified \textit{top-separability} of \citet{LW1999}, which is satisfied by all multidimensional single-peaked preferences, as the minimum preference restriction guaranteeing strategy-proofness of all generalized random dictatorships. The first heuristic example of the Introduction is not a generalized random dictatorship, but satisfies strategy-proofness on the multidimensional single-peaked domain.}
%Moreover, all generalized random dictatorships are strategy-proof on a minimally rich domain $\mathbb{D}$ if and only if .

Given a generalized dictatorial-coefficient function $\gamma: N^m \rightarrow [0,1]$,
we induce a function $\gamma^s: N \rightarrow [0,1]$ for each $s \in \mathcal{M}$ such that for all $i \in N$,
$\gamma^s(i) \coloneqq \sum\nolimits_{(i^1,\, \dots,\,i^m) \in N^{m}:~i^s = i} \,\gamma(i^1, \dots, i^m)$.
It is clear that $\sum \nolimits_{i \in N}\gamma^s(i) = 1$, and hence $\gamma^s$ is a dictatorial-coefficient function,
called \textbf{the induced dictatorial-coefficient function}.
In particular, if $\gamma$ follows from such a product functional form:
$\gamma(i^1, \dots, i^m) = \prod\nolimits_{s \in \mathcal{M}}\, \gamma^s(i^s)$ for all $(i^1, \dots, i^m) \in N^m$,
we call the corresponding generalized random dictatorship a \textbf{product} generalized random dictatorship.
It is evident that the equal generalized random dictatorship is a product generalized random dictatorship.

%\begin{AP}\label{ap:well-definedness}
%Fix a marginal lottery $\lambda^s \in \Delta(A^s)$ for each $s \in \mathcal{M}$. 
%Let $\widehat{\mathcal{C}}: \emph{CR}(\lambda^1) \times \dots \times \emph{CR}(\lambda^m) \rightarrow [0,1]$ be a function satisfying $m$-Monotonicity and $\widehat{\mathcal{C}}(1, \dots, 1) = 1$.\footnote{Given $s \in \mathcal{M}$, it is always the case that $1 \in \textrm{CR}(\lambda^s)$ and it is possible that $0 \notin \textrm{CR}(\lambda^s)$.}
%Let $\lambda: A \rightarrow \mathbb{R}$ be a function such that
%\begin{align*}
%\lambda[a] 
%= \sum_{M \subseteq \mathcal{M}(\underline{a},\, a)}\,
%(-1)^{|M|}\,\widehat{\mathcal{C}}\,\Big(
%\big(\lambda^s\big|_{\underline{a}^s}^{\mathring{a}^s}\big)_{s\in M}, 
%\big(\lambda^t\big|_{\underline{a}^t}^{a^t}\big)_{t \notin M}\Big)~ \textrm{for all}~a \in A.
%\end{align*}
%Then, $\lambda$ is a lottery over $A$, i.e., $\lambda \in \Delta(A)$.
%\end{AP}

\section{Main Results}\label{sec:results}

\subsection{Copula w.r.t.~marginal voting schemes}\label{sec:copulawrtmvs}

%We first introduce some important notation on vectors of real numbers.
Given two vectors of real numbers $\alpha \coloneqq (\alpha^1, \dots, \alpha^m) \in \mathbb{R}^m$ and 
$\beta \coloneqq (\beta^1, \dots, \beta^m) \in \mathbb{R}^m$, 
let $\beta \geq \alpha$ denote $\beta^s \geq \alpha^s$ for all $s \in \mathcal{M}$,
$\beta > \alpha$ denote $\beta \geq \alpha$ and $\beta^s > \alpha^s$ for some $s \in \mathcal{M}$, 
$\mathcal{M}(\alpha,\beta) \coloneqq \{s \in \mathcal{M}: \alpha^s \neq \beta^s\}$ be the set of components at which $\alpha$ and $\beta$ disagree, and
$\alpha \mathrel{M} \beta \coloneqq \big((\alpha^s)_{s \in M}, (\beta^t)_{t \notin M}\big) = (\alpha^M, \beta^{-M})$ for each subset $M \subseteq \mathcal{M}$ be a hybrid of $\alpha$ and $\beta$ that agrees with $\alpha$ at each component of $M$, and agrees with $\beta$ elsewhere.
%Given a function $F: [0,1]^m \rightarrow [0,1]$ and a subset $\Upsilon \subset [0,1]^m$,
%let $F_{\Upsilon}: \Upsilon \rightarrow [0,1]$ be a function such that $F_{\Upsilon}(\alpha) = F(\alpha)$ for all $\alpha \in \Upsilon$, 
%called the \textbf{projection} of $F$ on the sub-domain $\Upsilon$.

For each $s \in \mathcal{M}$, we fix a marginal voting scheme $\phi^s: [A^s]^n \rightarrow \Delta(A^s)$.
%For each marginal voting profile $\bm{x}^s \in [A^s]^n$,
%it is clear that
%$\textrm{CR}\big(\phi^s(\bm{x}^s)\big) \subseteq [0,1]$,
%$1 \in \textrm{CR}\big(\phi^s(\bm{x}^s)\big)$ as $\phi^s(\bm{x}^s)\big|_{\underline{a}^s}^{\overline{a}^s} = 1$;
%$0 \in \textrm{CR}\big(\phi^s(\bm{x}^s)\big)$ if and only if 
%$\phi^s(\bm{x}^s)[\underline{a}^s] = 0$.
Given two distinct marginal voting profiles $\bm{x}, \bm{x}' \in A^n$,
for each $s \in \mathcal{M}$,
we have two marginal lotteries $\phi^s(\bm{x}^s)$ and $\phi^s(\bm{x}^{s\, \prime})$, and their cumulative ranges  $\textrm{CR}\big(\phi^s(\bm{x}^s)\big)$ and $\textrm{CR}\big(\phi^s(\bm{x}^{s\,\prime})\big)$.
Then, let 
\begin{align*}
\Upsilon(\bm{x}) \coloneqq &~ \textrm{CR}\big(\phi^1(\bm{x}^1)\big) \times \dots \times \textrm{CR}\big(\phi^m(\bm{x}^m)\big),\\
\Upsilon(\bm{x}') \coloneqq &~  \textrm{CR}\big(\phi^1(\bm{x}^{1\,\prime})\big) \times \dots \times \textrm{CR}\big(\phi^m(\bm{x}^{m\,\prime})\big),~\textrm{and}\\
\Upsilon(\bm{x}, \bm{x}') \coloneqq &~\big[\textrm{CR}\big(\phi^1(\bm{x}^1)\big)\cup \textrm{CR}\big(\phi^1(\bm{x}^{1\,\prime})\big)\big] \times \dots \times \big[\textrm{CR}\big(\phi^m(\bm{x}^m)\big)\cup \textrm{CR}\big(\phi^m(\bm{x}^{m\,\prime})\big)\big].
\end{align*}
It is clear that $\Upsilon(\bm{x}) \subseteq \Upsilon(\bm{x}, \bm{x}')$, $\Upsilon(\bm{x}') \subseteq \Upsilon(\bm{x}, \bm{x}')$ and $\Upsilon(\bm{x})\cup \Upsilon(\bm{x}') \subseteq \Upsilon(\bm{x}, \bm{x}')$.

\newpage
\begin{definition}\label{def:semiwrtmvs}
Given a marginal voting scheme $\phi^s: [A^s]^n \rightarrow \Delta(A^s)$ for each $s \in \mathcal{M}$,
a function $\mathscr{C}: [0,1]^m \rightarrow [0,1]$ is a \textbf{copula w.r.t.}~$\phi^1, \dots, \phi^m$ if it satisfies the two conditions below:
\begin{description}
\item[\rm \textbf{groundedness}:] for all $\alpha \in [0,1]^m$, 
\begin{itemize}
\item $[\textrm{there exists}~s \in \mathcal{M}~\textrm{such that}~\alpha^s =0]\Rightarrow [\mathscr{C}(\alpha) = 0]$, and

\item $[\textrm{there exists}~ s \in \mathcal{M}~ \textrm{such that}~ \alpha^t = 1~ \textrm{for all} ~t \in \mathcal{M}\backslash \{s\}]\Rightarrow [\mathscr{C}(\alpha) = \alpha^s]$;
\end{itemize}

\item[\rm \textbf{neighbor-$\bm{m}$-monotonicity}:] 
for all $\alpha, \beta \in [0,1]^m$ with $\alpha< \beta$,
\begin{align*}
\left[
\begin{array}{l}
\textrm{there exist some \underline{neighbor voting profiles}}\\
\bm{x}, \bm{x}' \in A^n~\textrm{such that}~ \alpha, \beta \in \Upsilon(\bm{x}, \bm{x}')
\end{array}
\right]
\Rightarrow 
\left[\sum_{M \subseteq \mathcal{M}(\alpha,\, \beta)}\, (-1)^{|M|}\mathscr{C}(\alpha \mathrel{M} \beta) \geq 0\right].
\end{align*}
\end{description}
\end{definition}
\medskip

\begin{remark}\rm
Consider the following strengthening of neighbor-$m$-monotonicity,
\begin{description}
\item[\rm \textbf{$\bm{m}$-monotonicity}:] for all $\alpha, \beta \in [0,1]^m$ with $\alpha< \beta$,
$\sum\nolimits_{M \subseteq \mathcal{M}(\alpha,\, \beta)}\, (-1)^{|M|}\mathscr{C}(\alpha \mathrel{M} \beta) \geq 0$,
\end{description}
which is independent of any given marginal voting schemes. 
Under this condition, the function $\mathscr{C}$ of Definition \ref{def:semiwrtmvs} becomes a conventional \textbf{copula} used in statistics.
For instance, the function 
$\mathcal{C}^{\textrm{Prod}}(\alpha^1, \dots, \alpha^m) = \prod\nolimits_{s=1}\nolimits^{m} \alpha^s$ for all 
$(\alpha^1, \dots, \alpha^m) \in [0,1]^m$ is called the \textbf{product copula}; the function $\underline{\mathcal{C}}(\alpha^1, \dots, \alpha^m) = \max\Big(\sum\nolimits_{s =1}\nolimits^m \alpha^s-(m-1), 0\Big)$ for all $(\alpha^1, \dots, \alpha^m) \in [0,1]^m$, which is adopted in the first heuristic example of the Introduction, is called the \textbf{Fr\'{e}chet-Hoeffding lower-bound copula} if $m = 2$,
while $\overline{\mathcal{C}}(\alpha^1, \dots, \alpha^m) = \min(\alpha^1, \dots, \alpha^m)$ for all $(\alpha^1, \dots, \alpha^m) \in [0,1]^m$ is called the \textbf{Fr\'{e}chet-Hoeffding upper-bound copula}.\footnote{Note that the function $\underline{\mathcal{C}}$ satisfies $m$-monotonicity if and only if $m = 2$.
Given a copula $\mathcal{C}: [0,1]^m \rightarrow [0,1]$, the Fr\'{e}chet-Hoeffding bound implies $\underline{\mathcal{C}}(\alpha) \leq \mathcal{C}(\alpha) \leq \overline{\mathcal{C}}(\alpha)$ for all $\alpha \in [0,1]^m$.}
In Appendix \ref{app:copula}, we formally introduce the definition of a sub-copula/copula in statistics, and restate the Sklar's Theorem \citep{S1959} in our discrete setting, which implies the following important fact.
\hfill$\Box$
\end{remark}

\begin{fact}\label{fact:semicopula-copula}
Given a marginal voting scheme $\phi^s: [A^s]^n \rightarrow \Delta(A^s)$ for each $s \in \mathcal{M}$, 
let $\mathscr{C}: [0,1]^m \rightarrow [0,1]$ be a copula w.r.t.~$\phi^1, \dots, \phi^m$.
Given a voting profile $\bm{x}  \in A^n$,
according to the marginal lotteries $\lambda^1 \coloneqq \phi^1(\bm{x}^1), \dots, \lambda^m \coloneqq \phi^m(\bm{x}^m)$, a lottery $\bm{\lambda}$ over $A$ can be generated as follows:
\begin{align*}
\bm{\lambda}[a] = \sum_{M \subseteq \mathcal{M}(\underline{a},\, a)} (-1)^{|M|} \mathscr{C}\Big(\big(\lambda^s\big|_{\underline{a}^s}^{\mathring{a}^s}\big)_{s \in M}, \big(\lambda^t\big|_{\underline{a}^t}^{a^t}\big)_{t \notin M}\Big) ~~\textrm{for all}~a \in A.
\end{align*}
\end{fact}

The proof of Fact \ref{fact:semicopula-copula} is in Appendix \ref{app:semicopula-copula}.

Recall the second heuristic example of the Introduction.
For notational consistency, we refer to Projects $\alpha$ and $\beta$ as components 1 and 2 respectively.
Let $\phi^1$ and $\phi^2$ be the two the marginal voting schemes of random dictatorships associated to the
dictatorial-coefficient functions $\big(\varepsilon^1(\textrm{Adam}), \varepsilon^1(\textrm{Beth})\big) =(2/3,1/3)$ and
$\big(\varepsilon^2(\textrm{Adam}), \varepsilon^2(\textrm{Beth})\big) =(1/3,2/3)$ respectively.\vspace{0.5em}
We verify that the function 
\begin{align*}
\mathscr{C}(\alpha^1, \alpha^2) = 
\left\{
\begin{array}{ll}
1/3 & \textrm{if}~\alpha^1 = \alpha^2 = 1/3;\\
2/3 & \textrm{if}~\alpha^1 = \alpha^2 = 2/3;\\
\max(\alpha^1+ \alpha^2-1, 0) & \textrm{otherwise.}
\end{array}
\right.
\end{align*}
\vspace{0.5em} is a copula w.r.t.~$\phi^1$ and $\phi^2$.
It is clear that $\mathscr{C}$ satisfies groundedness.
Next, given a pair of neighbor voting profiles $\bm{x} \coloneqq (x_{\textrm{Adam}}, x_{\textrm{Beth}})\in \{0,1\}^2 \times \{0,1\}^2$ and $\bm{x}' \coloneqq (x_{\textrm{Adam}}',x_{\textrm{Beth}}') \in \{0,1\}^2 \times \{0,1\}^2$, 
it is easy to check that one of the following four situations must hold:
(1) $\Upsilon(\bm{x}, \bm{x}')\subseteq \{0,1/3,1\} \times \{0,1/3,1\}$,
(2) $\Upsilon(\bm{x}, \bm{x}')\subseteq \{0,2/3,1\} \times \{0,2/3,1\}$,
(3) $\Upsilon(\bm{x}, \bm{x}')\subseteq \{0,1/3,1\} \times \{0,2/3,1\}$, or
(4) $\Upsilon(\bm{x}, \bm{x}')\subseteq \{0,2/3,1\} \times \{0,1/3,1\}$.
More importantly, we observe 
\begin{itemize}
\item $\mathscr{C}(\alpha^1, \alpha^2) = \min(\alpha^1, \alpha^2)$ for all $(\alpha^1, \alpha^2) \in \{0,1/3,1\} \times \{0,1/3,1\}$ and $(\alpha^1, \alpha^2) \in \{0,2/3,1\} \times \{0,2/3,1\}$,
    following the Fr\'{e}chet-Hoeffding upper-bound copula;
    
\item $\mathscr{C}(\alpha^1, \alpha^2) = \max(\alpha^1+\alpha^2-1,0)$ for all $(\alpha^1, \alpha^2) \in \{0,1/3,1\} \times \{0,2/3,1\}$ and $(\alpha^1, \alpha^2) \in \{0,2/3,1\} \times \{0,1/3,1\}$,
following the Fr\'{e}chet-Hoeffding lower-bound copula.
\end{itemize}
This implies that for all $\alpha, \beta \in [0,1]^2$ with $\alpha< \beta$, 
if $\alpha, \beta \in \Upsilon(\bm{x},\bm{x}')$ for some neighbor voting profiles 
$\bm{x},\bm{x}'\in A^2$, then $\sum\nolimits_{M \subseteq \mathcal{M}(\alpha,\, \beta)}\, (-1)^{|M|}\mathscr{C}(\alpha \mathrel{M} \beta) \geq 0$.
Therefore, $\mathscr{C}$ satisfies neighbor-$m$-monotonicity.
%However, according to the three-voter random dictatorships adopted in the heuristic example of the Introduction,
%$\mathscr{C}$ violates the requirement of neighbor-$m$-monotonicity.

Notice $\mathscr{C}(2/3, 1/3) - \mathscr{C}(1/3,1/3) = -1/3<0$ - a violation of $m$-monotonicity.
More importantly, observe that although the cumulative probabilities $2/3$ and $1/3$ are both included in the cumulative range $\textrm{CR}(\phi^1) = \{0,1/3,2/3,1\}$,
they are never simultaneously contained in $\textrm{CR}\big(\phi^1(x_{\textrm{BAdam}}^1, x_{\textrm{Beth}}^1)\big)$ for any voting profile $\big((x_{\textrm{Adam}}^1, x_{\textrm{Adam}}^2), (x_{\textrm{Beth}}^1, x_{\textrm{Beth}}^2)\big) \in \{0,1\}^2 \times \{0,1\}^2$.
Consequently, such a violation of $m$-monotonicity does not result in a failure of generating a lottery over outcomes $\{0,1\}^2$ at the corresponding voting profile.
This demonstrates the freedom afforded to us in our discrete setting that allows us to weaken the requirement of $m$-monotonicity.

\subsection{Voting via copulas}

Now, given marginal voting schemes, 
we construct an RSCF, called a \textit{voting via a copula}, 
that adopts a copula w.r.t.~the given marginal voting schemes at each preference profile to aggregate the selected marginal lotteries into a social lottery over alternatives.

\begin{definition}
An RSCF $\varphi: \mathbb{D}^n \rightarrow \Delta(A)$ is a \textbf{voting via a copula}
if there exist a marginal voting scheme $\phi^s: [A^s]^n \rightarrow \Delta(A^s)$ for each $s \in \mathcal{M}$ and a copula $\mathscr{C}: [0,1]^m \rightarrow [0,1]$ w.r.t.~$\phi^1, \dots, \phi^m$ such that for all $P \coloneqq (P_1, \dots, P_n)\in \mathbb{D}^n$ and $a \in A$, given $r_1(P_i) \coloneqq x_i$ for each $i \in N$,
we have 
\begin{align}
\varphi(P)[a] 
= \sum_{M \subseteq \mathcal{M}(\underline{a},\, a)}\,
(-1)^{|M|}\,\mathscr{C}\Big(
\big(\phi^s(x_1^s, \dots, x_n^s)\big|_{\underline{a}^s}^{\mathring{a}^s}\big)_{s\in M}, 
\big(\phi^t(x_1^t, \dots, x_n^t)\big|_{\underline{a}^t}^{a^t}\big)_{t \notin M}\Big).
\label{eqn:construction}
\end{align}
\end{definition}

It is evident that a product generalized random dictatorship is a voting via the product copula $\mathcal{C}^{\textrm{Prod}}$, where all marginal voting schemes are random dictatorships (see the detailed explanation in Appendix \ref{app:sm}-\ref{app:productgrd}).
More importantly, by Fact \ref{fact:semicopula-copula}, we know that a voting via a copula is a well-defined RSCF.

\begin{fact}[\textbf{Well-definedness and Uniqueness}]\label{fact:well-definedness}
Given a marginal voting scheme $\phi^s: [A^s]^n \rightarrow \Delta(A^s)$ for each $s \in \mathcal{M}$ and 
a copula $\mathscr{C}: [0,1]^m \rightarrow [0,1]$ w.r.t.~$\phi^1, \dots, \phi^m$, 
let $\varphi: \mathbb{D}^n \rightarrow \mathbb{R}^{|A|}$ be a function constructed according to Eqn.~(\ref{eqn:construction}).
Then, $\varphi$ is an RSCF, i.e., $\varphi(P)\in \Delta(A)$ for each $P \in \mathbb{D}^n$, that is uniquely determined by the uniqueness of $\mathscr{C}$ on $\emph{CR}(\phi^1) \times \dots \times \emph{CR}(\phi^m)$.\footnote{By applying the uniqueness argument established in statement (i) of Sklar's Theorem specified in Appendix \ref{app:copula} and Fact \ref{fact:semicopula-copula}, it is clear that once marginal voting schemes $\phi^1, \dots, \phi^m$ are fixed, the uniqueness of $\varphi$ is up to the uniqueness of $\mathscr{C}$ on $\textrm{CR}(\phi^1) \times \dots \times \textrm{CR}(\phi^m)$.}
\end{fact}

\begin{remark}\label{rem:decomposability}\rm
If all marginal voting schemes $\phi^1, \dots, \phi^m$ adopted in a voting via a copula $\varphi$ are deterministic, 
their cumulative ranges degenerate to $\textrm{CR}(\phi^s) = \{0,1\}$ for all $s \in \mathcal{M}$.
Consequently, the copula $\mathscr{C}$ w.r.t.~$\phi^1, \dots, \phi^m$ adopted by $\varphi$ and the product copula $\mathcal{C}^{\textrm{Prod}}$ coincide on $\textrm{CR}(\phi^1) \times \dots \times \textrm{CR}(\phi^m)$.
Hence, by Fact \ref{fact:well-definedness},
$\mathscr{C}$ can be equivalently replaced by $\mathcal{C}^{\textrm{Prod}}$,
which immediately forces $\varphi$ to be a DSCF that is \textit{decomposable} w.r.t.~$\phi^1, \dots, \phi^m$, \textit{i.e.}, 
for all $(P_1, \dots, P_n) \in \mathbb{D}^n$, 
$\varphi(P_1, \dots, P_n) = \Big(\phi^1\big(r_1(P_1)^1, \dots, r_1(P_n)^1\big), \dots, 
\phi^m\big(r_1(P_1)^m, \dots, r_1(P_n)^m\big)\Big)$.
\hfill$\Box$
\end{remark}

By definition, a voting via a copula is a tops-only RSCF, and satisfies anonymity if and only if anonymous marginal voting schemes are adopted (see the verification in Appendix \ref{app:sm}-\ref{app:anonymity}).
More importantly, 
once strategy-proof marginal voting schemes on the corresponding marginal single-peaked domains are selected,
a voting via a copula turns out to be a unanimous and strategy-proof RSCF on the multidimensional single-peaked domain.

\begin{proposition}[\textbf{Unanimity and Strategy-proofness}]\label{prop:strategy-proofness}
Let $\varphi: \mathbb{D}_<^n \rightarrow \Delta(A)$ be a voting via a copula.
If the marginal voting scheme $\phi^s: [A^s]^n \rightarrow 
\Delta(A^s)$ for each $s \in \mathcal{M}$ is strategy-proof on the marginal single-peaked domain $\mathbb{D}_{<^s}$, then $\varphi$ is unanimous and strategy-proof.
\end{proposition}

The formal proof of Proposition \ref{prop:strategy-proofness} is put in Appendix \ref{app:strategy-proofness}.
Here, we briefly explain strategy-proofness of a voting via a copula $\varphi: \mathbb{D}_<^n \rightarrow \Delta(A)$, where $\phi^1, \dots, \phi^m$ are marginal voting schemes, and $\mathscr{C}$ is the copula w.r.t.~$\phi^1, \dots, \phi^m$.
Consider two preference profiles $P \coloneqq (P_i, P_{-i}) \in \mathbb{D}_<^n$ and $P' \coloneqq (P_i', P_{-i})$ such that
$P_i$ - the sincere preference of voter $i$ is ``local'' to $P_i'$ - a possible misrepresentation in the following sense: $r_1(P_i)^s \coloneqq a^s$ and $r_1(P_i')^s \coloneqq b^s$ are neighbors on $<^s$ for some $s \in \mathcal{M}$ and $r_1(P_i)^{-s} = r_1(P_i')^{-s}$. 
Clearly, the voting profiles corresponding to $P$ and $P'$ are neighbors, and
multidimensional single-peakedness implies $(a^s, z^{-s})\mathrel{P_i} (b^s,z^{-s})$ for all $z^{-s} \in A^{-s}$.
By strategy-proofness of $\phi^s$ and neighbor-$m$-monotonicity of $\mathscr{C}$,
we find that from $\varphi(P)$ to $\varphi(P')$,
(i) the probability of each alternative $z \in A$ with $z^s \notin \{a^s, b^s\}$ does not change, and
(ii) for each $z^{-s} \in A^{-s}$, some probability of $(a^s, z^{-s})$ - a preferred alternative may be transferred to $(b^s, z^{-s})$ - a less preferred alternative, while their total probability is fixed.
This immediately reveals non-profitability of such a misrepresentation, 
Hence, $\varphi$ is immune to such ``local misrepresentations'', which 
 by the nature of multidimensional single-peaked preferences, makes
$\varphi$  immune to any misrepresentation.

Recall that by adapting copula theory to our discrete setting, 
we have room for weakening the requirement of $m$-monotonicity.
According to Proposition \ref{prop:strategy-proofness},
in order to retain strategy-proofness of voting via copulas under multidimensional single-peaked preferences, such a weakening is limited to neighbor-$m$-monotonicity.

\subsection{Invariance and a characterization}\label{sec:invariance}
We begin with an example illustrating that not all strategy-proof RSCFs defined on the multidimensional single-peaked domain
are voting via copulas.

\begin{example}\rm\label{exm:violateinvariance}
Let $\mathcal{M} = \{1, 2\}$, $A^1 = A^2 = \{0,1\}$, $A = A^1 \times A^2$ and $N = \{i, j\}$.
Fixing a generalized dictatorial-coefficient function $\gamma: N^2 \rightarrow [0,1]$ such that
$\gamma(i,i) = \gamma(j,j) = \frac{1}{3}$ and $\gamma(i,j)=\gamma(j,i) = \frac{1}{6}$,
let $\varphi: \mathbb{D}_<^2 \rightarrow \Delta(A)$ be a generalized random dictatorship associated to $\gamma$.
Correspondingly, the induced marginal dictatorial-coefficient functions are 
$\gamma^1(i) = \gamma^1(j) = \frac{1}{2}$ and
$\gamma^2(i) = \gamma^2(j) = \frac{1}{2}$.
Clearly, $\varphi$ is a unanimous and strategy-proof RSCF.

Suppose that $\varphi$ is a voting via a copula.
Thus, we have a marginal voting scheme $\phi^s:[A^s]^2 \rightarrow \Delta(A^s)$ for each $s \in \{1,2\}$ and a copula $\mathscr{C}:[0,1]^2 \rightarrow [0,1]$ w.r.t.~$\phi^1$ and $\phi^2$ such that for all $(P_i, P_j) \in \mathbb{D}_<^2$ and $a \in A$, $\varphi(P_i, P_j)[a]$ is specified according to Eqn.~(\ref{eqn:construction}).
Indeed, it is easy to show that $\phi^1$ and $\phi^2$ are random dictatorships respectively associated to the marginal dictatorial-coefficient functions $\gamma^1$ and $\gamma^2$.

We consider two preference profiles $(P_i, P_j)\in \mathbb{D}_<^2$ and $(P_i', P_j') \in \mathbb{D}_<^2$ such that
$r_1(P_i) = (0,0)$, $r_1(P_j) = (1,1)$, $r_1(P_i') = (1,0)$ and $r_1(P_j') = (0,1)$.
Clearly, the alternative $(0,0)$ at the two preference profiles is uniquely assembled by the voter sequences 
$(i,i)$ and $(j,i)$ respectively.
Hence, as a generalized random dictatorship, we calculate
$\varphi(P_i, P_j)[(0,0)] = \gamma(i,i) = 1/3 \neq 1/6 = \gamma(j,i) = \varphi(P_i', P_j')[(0,0)]$.
However, as a voting via a copula,
we calculate and induce the following contradiction:
$\varphi(P_i, P_j)[(0,0)] =\mathscr{C}\Big(\phi^1(0, 1)\big|_{0}^{0}, \phi^2(0, 1)\big|_{0}^{0}\Big)
= \mathscr{C}\big(1/2, 1/2\big)
= \mathscr{C}\Big(\phi^1(1, 0)\big|_{0}^{0}, \phi^2(0, 1)\big|_{0}^{0}\Big)
=\varphi(P_i', P_j')[(0,0)]$.
Therefore, the generalized random dictatorship $\varphi$ is not a voting via a copula.
\hfill$\Box$
\end{example}

Note that the two social lotteries $\bm{\lambda} \coloneqq \varphi(P_i, P_j)$ and $\bm{\lambda}' \coloneqq \varphi(P_i', P_j')$ generated in Example \ref{exm:violateinvariance} share the same induced marginal probability at each component:
\begin{align*}
\bm{\lambda}^1[0] = &~ \bm{\lambda}[(0,0)]+\bm{\lambda}[(0,1)] = 1/2 = \bm{\lambda}'[(0,0)]+\bm{\lambda}'[(0,1)] = \bm{\lambda}^{\prime\, 1}[0]~ \textrm{and}\\ 
\bm{\lambda}^2[0] = &~ \bm{\lambda}[(0,0)]+\bm{\lambda}[(1,0)] = 1/2 = \bm{\lambda}'[(0,0)]+\bm{\lambda}'[(1,0)] = \bm{\lambda}^{\prime\,2}[0],
\end{align*}
but assign distinct probabilities to the alternative $(0,0)$.
This indicates that some information beyond the marginal distributions, like identity of voter sequences, is evoked to obtain the distinction between $\varphi(P_i, P_j)$ and $\varphi(P_i', P_j')$.
In contrast, in a voting via a copula, across any two preference profiles, if the same marginal probability is selected for the element $0$ at each component, an identical probability must be assigned to the alternative $(0,0)$.
This is in fact a distinctive feature of simplicity inherent in a voting via a copula:
nothing but the distributive information of marginal lotteries is put into the generation of the social lotteries.
We generalize this property of a voting via a copula to an axiom on RSCFs, called \textit{invariance},
which in principle says that distinct social lotteries are selected for two preference profiles only if they are distinguishable in marginal distributions.

\begin{definition}
An RSCF $\varphi: \mathbb{D}^n \rightarrow \Delta(A)$ is \textbf{invariant} to marginal cumulations if 
for all $P, P' \in \mathbb{D}^n$ and $a, b \in A$, 
given $\bm{\lambda} \coloneqq \varphi(P)$ and $\bm{\lambda}' \coloneqq \varphi(P')$,
we have 
\begin{align*}
\left[\bm{\lambda}^s\big|_{\underline{a}^s}^{a^s} = 
\bm{\lambda}^{\prime\, s}\big|_{\underline{a}^s}^{b^s}~\,\textrm{for all}~s \in \mathcal{M}\right]
\Rightarrow \Big[\bm{\lambda}\big|_{\underline{a}}^{a} = \bm{\lambda}'\big|_{\underline{a}}^{b}\,\Big].
\end{align*}
\end{definition}

\begin{remark}\label{rem:fairness}\rm
The axiom of invariance also embodies a spirit of fairness.
Let $\varphi: \mathbb{D}^n \rightarrow \Delta(A)$ be an invariant RSCF.
Fixing a preference profile $P \in \mathbb{D}^n$, let $\bm{\lambda} \coloneqq \varphi(P)$. 
Given an alternative $a\in A$,
for each $s \in \mathcal{M}$, we have the set of alternatives that are ``\textit{to the left of $a^s$}'':
$\mathcal{L}_{a^s} \coloneqq \{x \in A: x^s \leq^s a^s\}$, and
the coalition of voters whose preference peaks are to the left of $a^s$:
$J_{a^s} \coloneqq \{i \in N: r_1(P_i)^s\leq^s a^s\}$.
The induced marginal probability 
\begin{align*}
\bm{\lambda}^s\big|_{\underline{a}^s}^{a^s}
= &~ \sum_{x^s \in \langle \underline{a}^s,\, a^s\rangle}\sum_{x^{-s} \in A^{-s}} \varphi(P)[(x^s, x^{-s})]\\
= &~ \sum_{x \in \mathcal{L}_{a^s}}\varphi(P_{J_{a^s}}, P_{-J_{a^s}})[x]  
= \textrm{Prob}\big(\textrm{the ex post social outcome at} ~P~ \textrm{lies to the left of} ~a^s\big)
\end{align*} 
can be interpreted as the influence of the coalition $J_{a^s}$ at $P$ in pushing the ex post social outcome to the left of $a^s$.
Thus, we have a sequence of coalitions $J_{a^1}, \dots, J_{a^m}$ and  their respective influences $\bm{\lambda}^1\big|_{\underline{a}^1}^{a^1}, \dots, \bm{\lambda}^m\big|_{\underline{a}^m}^{a^m}$,
which are combined into a cumulative probability $\bm{\lambda}\big|_{\underline{a}}^{a}$ on the minimum box $\langle \underline{a}, a\rangle$.
Symmetrically, given $P' \in \mathbb{D}$, $\bm{\lambda}' \coloneqq \varphi(P')$ and $b \in A$,
we have the sequence of coalitions $J_{b^1}', \dots, J_{b^m}'$ and their influences 
$\bm{\lambda}^{\prime\, 1}\big|_{\underline{a}^1}^{b^1}, \dots, \bm{\lambda}^{\prime\, m}\big|_{\underline{a}^m}^{b^m}$.
If $\bm{\lambda}^s\big|_{\underline{a}^s}^{a^s} = \bm{\lambda}^{\prime\, s}\big|_{\underline{a}^s}^{b^s}$ holds for each $s \in \mathcal{M}$,
we infer that at each component $s\in \mathcal{M}$, the two coalitions $J_{a^s}$ and $J_{b^s}'$ (possibly distinct) share the same influence.
Invariance then requires that $\varphi$ must ignore the distinction of identities in the two sequences of coalitions, and incorporate their component-wise common influence equally by delivering an identical cumulative probability on the minimum boxes $\langle \underline{a},a\rangle$ and $\langle \underline{a}, b\rangle$, \textit{i.e.},  $\bm{\lambda}\big|_{\underline{a}}^{a} = \bm{\lambda}'\big|_{\underline{a}}^{b}$.\hfill$\Box$
\end{remark}

The Theorem below shows that voting via copulas are the unique RSCFs defined on the multidimensional single-peaked domain that satisfy unanimity, invariance and strategy-proofness.

\begin{theorem*}\label{thm:msp}
An RSCF $\varphi: \mathbb{D}_<^n \rightarrow \Delta(A)$ is unanimous, invariant and strategy-proof if and only if it is a voting via a copula, where 
the marginal voting scheme $\phi^s: [A^s]^n \rightarrow \Delta(A^s)$ for each $s \in \mathcal{M}$ is strategy-proof on the marginal single-peaked domain $\mathbb{D}_{<^s}$.
\end{theorem*}

The proof of the Theorem is  in Appendix \ref{app:msp}.

A DSCF is naturally invariant (see the elaboration in Appendix \ref{app:sm}-\ref{app:DSCF}).
Therefore, the Theorem, together with Remark \ref{rem:decomposability}, implies that a unanimous DSCF is strategy-proof on the multidimensional single-peaked domain if and only if it can be decomposed as a simple combination of strategy-proof deterministic marginal voting schemes, and hence covers the separation theorem of \citet{BGS1993} as a special case.

\begin{corollary}[\textbf{Theorem 2} of \citealp{BGS1993}]
A DSCF $f: \mathbb{D}_<^n \rightarrow A$ is unanimous and strategy-proof if and only if 
there exists a deterministic marginal voting scheme $f^s: [A^s]^n \rightarrow A^s$ for each $s \in \mathcal{M}$
that is strategy-proof on the marginal single-peaked domain $\mathbb{D}_{<^s}$, such that for all $(P_1, \dots, P_n) \in \mathbb{D}^n$, given $r_1(P_i) \coloneqq x_i$ for each $i \in N$, we have
\begin{align*}
f(P_1, \dots, P_n) = \Big(f^1\big(x_1^1, \dots, x_n^1\big), \dots, 
f^m\big(x_1^m, \dots, x_n^m\big)\Big).
\end{align*}
\end{corollary}

\section{Invariant Generalized Random Dictatorships}\label{sec:application}

In this section, we turn to another important preference restriction considered in the multidimensional model - separable preferences.
Formally, a preference $P_i$ is \textbf{separable}
if for all $s \in \mathcal{M}$, $a^s, b^s \in A^s$ and $x^{-s}, y^{-s} \in A^{-s}$, we have 
$\big[(a^s, x^{-s}) \mathrel{P_i} (b^s, x^{-s})\big] \Rightarrow \big[(a^s, y^{-s}) \mathrel{P_i} (b^s, y^{-s})\big]$.
This guarantees that an independent marginal preference $P_i^s$ over $A^s$ can be elicited from $P_i$ for each $s \in \mathcal{M}$.
Let $\mathbb{D}_{\textrm{S}}$ be \textbf{the separable domain} that contains all separable preferences.
%It is worth noticing that the grid $<$ is irrelevant to the preference restriction of separability.
In particular, if each component set contains exactly two elements, \textit{i.e.}, 
$|A^s| = 2$ for each $s \in \mathcal{M}$,
the multidimensional single-peaked domain $\mathbb{D}_<$ and the separable domain $\mathbb{D}_{\textrm{S}}$ coincide; otherwise some multidimensional single-peaked preferences are allowed to be non-separable.
Given $|A^s| \geq 3$ for each $s \in \mathcal{M}$,
by Theorem 3 \citet{CRS2012} and Corollary 2 of \citet{CZ2019}, we know that all unanimous and strategy-proof RSCFs on the separable domain are generalized random dictatorships.

We in this section first show by applying the Theorem that an invariant generalized random dictatorship\footnote{For instance, 
product generalized random dictatorships, \textit{generic} generalized random dictatorships (see the introduction in Appendix \ref{app:sm}-\ref{app:invariantgrd}) and \textit{generic} random dictatorships (see Appendix \ref{app:sm}-\ref{app:genericrd}) are invariant.} can be reframed as a voting via a copula,
where the marginal voting schemes are random dictatorships, and the copula w.r.t.~the marginal voting schemes of random dictatorships satisfies an additional condition, called \textit{disjoint additivity}.

\begin{proposition}\label{prop:grd}
An RSCF $\varphi: \mathbb{D}^n \rightarrow \Delta(A)$ is an invariant generalized random dictatorship
if and only if it is a voting via a copula, where 
the marginal voting scheme $\phi^s: [A^s]^n \rightarrow \Delta(A^s)$ for each $s \in \mathcal{M}$ is a random dictatorship, 
and the copula $\mathscr{C}: [0,1]^m \rightarrow [0,1]$ w.r.t.~$\phi^1, \dots, \phi^m$ satisfies \textbf{disjoint additivity}:
given 
$s \in \mathcal{M}$, non-empty $J, J' \subseteq N$, $\alpha^s \coloneqq \varepsilon^s(J) \in \emph{CR}(\phi^s)$,
$\beta^s \coloneqq \varepsilon^s(J')\in \emph{CR}(\phi^s)$, and
$\alpha^t \in \emph{CR}(\phi^t)$ for each $t \in \mathcal{M}\backslash \{s\}$,
we have
\begin{align*}
\big[J \cap J' = \emptyset\big] \Rightarrow
\big[\mathscr{C}(\alpha^s+\beta^s, \alpha^{-s})
= \mathscr{C}(\alpha^s, \alpha^{-s})
+\mathscr{C}(\beta^s, \alpha^{-s})\big].
\end{align*}
\end{proposition}

The proof of Proposition \ref{prop:grd} is in Appendix \ref{app:grd}.

Recall the second heuristic example of the Introduction. 
Clearly, the marginal voting schemes $\phi^1$ and $\phi^2$ are random dictatorships respectively associated to 
the dictatorial-coefficient functions $\big(\varepsilon^1(\textrm{Adam}), \varepsilon^1(\textrm{Beth})\big) =(2/3,1/3)$ and
$\big(\varepsilon^2(\textrm{Adam}), \varepsilon^2(\textrm{Beth})\big) =(1/3,2/3)$, and share the same cumulative range
$\textrm{CR}(\phi^1) = \textrm{CR}(\phi^2) = \{0,1/3,2/3,1\}$.
Given a component $s \in \{1,2\}$ and non-empty $J, J' \subseteq N$ such that $J \cap J' = \emptyset$,
it must be the case that either $J=\{\textrm{Adam}\}$ and $J'=\{\textrm{Beth}\}$, or $J=\{\textrm{Beth}\}$ and $J'=\{\textrm{Adam}\}$.
Assume w.l.o.g.~that $s = 1$, $J=\{\textrm{Adam}\}$ and $J'=\{\textrm{Beth}\}$.
Thus, $\alpha^1 \coloneqq \varepsilon^1(\textrm{Adam}) = 2/3$, $\beta^1\coloneqq \varepsilon^1(\textrm{Beth}) = 1/3$ and
$\alpha^1+\beta^1 = 1$. 
Now, given $\alpha^2 \in \textrm{CR}(\phi^2)$, according to the copula $\mathscr{C}$ w.r.t.~$\phi^1$ and $\phi^2$,  
we calculate
\begin{align*}
\mathscr{C}(\alpha^1, \alpha^2)
+\mathscr{C}(\beta^1, \alpha^2)
= &~\left\{
\begin{array}{ll}
0+0 =0 & \textrm{if}~ \alpha^2 = 0;\\
0+1/3=1/3 & \textrm{if}~ \alpha^2 = 1/3;\\
2/3+0=2/3 & \textrm{if}~ \alpha^2 = 2/3;\\
2/3+1/3 = 1 & \textrm{if}~ \alpha^2 = 1
\end{array}
\right.\\
= &~ \alpha^2\\
= &~ \mathscr{C}(\alpha^1+\beta^1, \alpha^2) \quad \textrm{by groundedness of $\mathscr{C}$.}
\end{align*}
Therefore, $\mathscr{C}$ satisfies disjoint additivity.
Moreover, following the proof of Proposition \ref{prop:grd},
we can construct the following generalized dictatorial-coefficient function:
\begin{align*}
&~ \gamma(\textrm{Adam},\textrm{Adam}) = \mathscr{C}\big(\varepsilon^1(\textrm{Adam}), \varepsilon^2(\textrm{Adam})\big) = 0, ~~~
\gamma(\textrm{Adam},\textrm{Beth}) = \mathscr{C}\big(\varepsilon^1(\textrm{Adam}), \varepsilon^2(\textrm{Beth})\big) = 2/3,\\
&~ \gamma(\textrm{Beth},\textrm{Adam}) = \mathscr{C}\big(\varepsilon^1(\textrm{Beth}), \varepsilon^2(\textrm{Adam})\big) = 1/3,~~~~
\gamma(\textrm{Beth},\textrm{Beth}) = \mathscr{C}\big(\varepsilon^1(\textrm{Beth}), \varepsilon^2(\textrm{Beth})\big) = 0,
\end{align*}
and reframe the mechanism of voting via the copula $\mathscr{C}$ w.r.t.~$\phi^1$ and $\phi^2$ as a generalized random dictatorship associated to $\gamma$.

It is worth mentioning that disjoint additivity is weaker than the conventional notion of additivity,
as the two numbers $\alpha^s = \varepsilon^s(J)$ and $\beta^s =\varepsilon^s(J')$ examined in the definition are required to be generated by two disjoint non-empty coalitions $J$ and $J'$.\footnote{A function $\mathscr{C}: [0,1]^m \rightarrow [0,1]$ satisfies \textit{additivity} if given $s \in \mathcal{M}$, $\alpha^s, \beta^s \in \textrm{CR}(\phi^s)$ and $\alpha^t \in \textrm{CR}(\phi^t)$ for each $t \in \mathcal{M}\backslash \{s\}$, we have
$\big[\alpha^s+\beta^s \in \textrm{CR}(\phi^s)\big]
\Rightarrow \big[\mathscr{C}(\alpha^s+\beta^s, \alpha^{-s}) = \mathscr{C}(\alpha^s, \alpha^{-s})+ \mathscr{C}(\beta^s, \alpha^{-s})\big]$.
The function $\mathscr{C}$ adopted in the second heuristic example of the Introduction indeed violates additivity, \textit{e.g.}, given $\alpha^1 = 1/3 \in \textrm{CR}(\phi^1)$, $\beta^1 = 1/3 \in \textrm{CR}(\phi^1)$ and $\alpha^2 = 1/3 \in \textrm{CR}(\phi^2)$, we have $\alpha^1+\beta^1 = 2/3 \in \textrm{CR}(\phi^1)$, but
$\mathscr{C}(\alpha^1+\beta^1, \alpha^2) = 0 \neq 1/3+1/3 = \mathscr{C}(\alpha^1, \alpha^2)+\mathscr{C}(\beta^1, \alpha^2)$.}

By applying Proposition \ref{prop:grd}, it is immediate that when each component set contains at least three elements, all unanimous, invariant and strategy-proof RSCFs defined on the separable domain are voting via disjoint-additive copulas.

\begin{corollary}\label{cor:grd}
Let $|A^s| \geq 3$ for each $s \in \mathcal{M}$.
An RSCF $\varphi: \mathbb{D}_{\emph{S}}^n \rightarrow \Delta(A)$ is unanimous, invariant and strategy-proof
if and only if it is a voting via a copula, where the marginal voting scheme $\phi^s: [A^s]^n \rightarrow \Delta(A^s)$ for each $s \in \mathcal{M}$ is a random dictatorship, and the copula $\mathscr{C}: [0,1]^m \rightarrow [0,1]$ w.r.t.~$\phi^1, \dots, \phi^m$ satisfies disjoint additivity.
\end{corollary}

Furthermore, by Proposition \ref{prop:grd} and Corollary \ref{cor:grd}, it follows that
the equal generalized random dictatorship is the unique RSCF that simultaneously satisfies unanimity, anonymity, invariance and strategy-proofness.

\begin{corollary}\label{cor:equalgrd}
Let $|A^s| \geq 3$ for each $s \in \mathcal{M}$.
An RSCF $\varphi: \mathbb{D}_{\emph{S}}^n \rightarrow \Delta(A)$ is unanimous, anonymous, invariant and strategy-proof
if and only if it is the equal generalized random dictatorship.
\end{corollary}

The proof of Corollary \ref{cor:equalgrd} is  in Appendix \ref{app:equalgrd}.

\section{Literature Review and Final Remarks}\label{sec:conclusion}

\subsection{Literature review}

In the deterministic setting, strategy-proof social choice functions have been extensively explored in multidimensional models.
The early literature \citep[\textit{e.g.},][]{BJ1983,Z1991} focused on the case where the set of alternatives is a convex subset of $\mathbb{R}^{m}$ and preferences are convex, and established a dictatorial result.
Later, preference restrictions of separability \citep[\textit{e.g.},][]{BJ1983,BSZ1991,LS1999,LW1999,RS2012}, additivity \citep[\textit{e.g.},][]{BMN2005,BS2021}, and multidimensional single-peakedness \citep[\textit{e.g.},][]{BGS1993,BMN1997,GMS2020} were introduced, and positive characterization results were established.
These positive characterization results establish that the tops-only property and a decomposition property are endogenously embedded in each strategy-proof DSCF, \textit{that is}, the social outcome at each preference profile is not only entirely determined by the preference peaks, but must be formulated as a simple combination of the marginal social outcomes selected by strategy-proof marginal voting schemes (more details can be found in two important survey papers: Section II.5 of \citet{S1995} and Section 6 of \citet{B2011}). Such a decomposability result suggests that once marginal voting schemes are fixed, the social planner exerts no influence on the final collective decision.

For the case where the social choice function is random in multidimensional models, \citet{DPS2002} showed that when preferences are convex and continuous on a convex subset of $\mathbb{R}^{m}$, all unanimous and strategy-proof RSCFs are random dictatorships.
Subsequently, on the domain of separable preferences, all unanimous and strategy-proof RSCFs are generalized random dictatorships\footnote{See Theorem 3 of \citet{CRS2012} and Corollary 2 of \citet{CZ2019}}, and degenerate to random dictatorships when some non-vacuous restriction \citep{RS2023} is imposed on the range.
In particular,  \citet{CRS2012} observed that a generalized random dictatorship can deviate from the decomposability property of its deterministic counterpart by delivering social lotteries beyond the independent product of corresponding marginal social lotteries, which is suggestive of dependence across components in the collective decision.
The literature on the characterization of strategy-proof RSCFs under multidimensional single-peaked preferences is however not as complete.\footnote{\citet{CZ2019} established a domain characterization result for multidimensional single-peaked preferences without providing a characterization of RSCFs, which is the concern of this paper.} 
\citet{CZ2018} showed that all unanimous and strategy-proof RSCFs under multidimensional single-peaked preferences endogenously satisfy the tops-only property, and inevitably degenerate to random dictatorships when they are further required to be ex post efficient.
In the case that each component set contains binary elements,
\citet{RSS2019} provided an axiomatic characterization of unanimous and strategy-proof RSCFs via an notion of monotonicity and an axiom of marginal decomposability which is a comprehensive generalization of the decomposability property of DSCFs.
Their characterization however does not reveal the functional form of strategy-proof RSCFs which indeed is crucial from the design point of view.
The present paper provides an explicit functional form - voting via copulas, for the characterization of unanimous and strategy-proof RSCFs that in addition satisfy the tractability and fairness property of invariance. This reveals two main messages:
first, any dependency relation summarized in a joint probability distribution on the cube $[0,1]^m$ can be adopted to aggregate marginal voting schemes into a tractable, strategy-proof RSCF,
and that it immediately degenerates to an independent relation once the marginal voting schemes are fixed to be deterministic, which eventually results in a decomposable DSCF;
second, once randomness is allowed, after selecting marginal voting schemes, the social planner can further influence the final collective decision by choosing a dependency relation for the aggregation.

The present paper applies copula theory, mainly Sklar's Theorem \citep{S1959} and results contained in the seminal textbook by \citet{N2006}, to tackle mechanism design problems in multidimensional models.
As a powerful statistical equipment modeling dependence relation of multiple random variables,
copulas are widely explored and applied in econometrics and finance \citep[\textit{e.g.},][]{FP2014} and also in economic theory.
In auction theory, \citet{G2011} adopted a parameterized copula to quantify the statistical dependence relation between the seller and the buyer, and exemplified the corresponding change of their equilibrium bidding strategies.
In behavioral game theory, \citet{FII2022} used a copula to re-model the random matching of individuals so that assortativity of societies can be compared via the dominance relation between copulas, and then analyzed the individuals' equilibrium actions accordingly. Copulas have been used to characterize bargaining solutions at a fixed profile of preferences as outcomes that maximize the probability of successful bargaining  \citep{BL2019}, or minimize the probability of bargaining failure \citep{JS2025}.
%In the Nash bargaining model, \citet{BL2019} introduced a mediator to assess each one bargainer's probability of accepting a settlement proposal, and axiomatically characterized that the mediator's preference over all combinations of assessments is uniquely represented by a copula, which in turn justifies a bargaining solution, like Nash, egalitarian and utilitarian solutions, as an outcome that the mediator maximizes the probability of successful bargaining. \citet{JS2025} investigate the dual Nash bargaining problem and explain via the application of copulas a bargaining solution as an outcome minimizing the probability of bargaining failure.
In decision theory, \citet{CMY2025} connect the fields of ordered probabilistic choice and the copula theory, and characterize probabilistic choice models that can be uniquely identified by the Fr\'{e}chet-Hoeffding lower-bound copula. 

\subsection{Final remarks}

By adapting copula theory to a discrete setting, 
this paper proposes a new device that weakens the $m$-monotonicity requirement of a copula in statistics, and
introduces a new family of voting rules - voting via copulas, that at each preference profile aggregates via the new device the marginal distributions chosen by given marginal voting schemes into a joint distribution over alternatives.
The main result of this paper characterizes that under multidimensional single-peaked preferences, all unanimous, invariant and strategy-proof RSCFs are voting via copulas.
Our characterization results not only shows the desirable properties of tractability, fairness and incentive compatibility of voting via copulas, but provides an explanation on decomposability of strategy-proof RSCFs in multidimensional models which covers the existing decomposability results in the deterministic setting as special cases.
Moreover, our investigation reveals a deep connection between the first-order stochastic dominance relation inherent in the notion of strategy-proofness and the $m$-monotonicity condition of a copula, suggesting an alternative avenue for investigating the incentive property of voting rules, which we believe is worth exploring, in particular to issues like optimal voting\footnote{By Lemma \ref{lem:PFBR} in Appendix \ref{app:msp}, we know that a unique strategy-proof marginal voting scheme at each component can be induced from a unanimous and strategy-proof RSCF defined on the multidimensional single-peaked domain. Recalling the heuristic examples of the Introduction, 
following the Fr\'{e}chet-Hoffding bound, it is easy to show that among all unanimous and strategy-proof RSCFs that induce the two given marginal voting schemes of random dictatorships,  voting via the Fr\'{e}chet-Hoeffding lower-bound copula $\underline{\mathcal{C}}$ is an optimal voting rule in maximizing the probability of investing in at least one project, no matter what prior belief the designer holds on the two board members' preferences.} \citep[\textit{e.g.},][]{GMS2017}, voting with monetary transfers \citep{MNR2018} and robust voting \citep{KNT2026}.

\setlength{\bibsep}{0ex}

\newpage

\appendix

\section*{Appendix}

\section{Sub-copula, copula and Sklar's Theorem}\label{app:copula}

For each $s \in \mathcal{M}$, let $I^s \subseteq [0,1]$ be a subset such that $1 \in I^s$.
A function $\mathcal{C}: I^1\times \dots \times I^m \rightarrow [0,1]$ is called a \textbf{sub-copula}  if it satisfies the following two conditions: 
\begin{description}
\item[\rm \textbf{groundedness}:] for all $\alpha \in I^1\times \dots \times I^m$,
    \begin{itemize}
\item $\big[\textrm{there exists}~s \in \mathcal{M}~\textrm{such that}~\alpha^s =0\big]\Rightarrow [\mathcal{C}(\alpha) = 0]$, and

\item $\big[\textrm{there exists}~s \in \mathcal{M}~\textrm{such that}~\alpha^t = 1~\textrm{for all}~t \in \mathcal{M}\backslash \{s\}\big]\Rightarrow [\mathcal{C}(\alpha) = \alpha^s]$;
\end{itemize}

\item[\rm \textbf{$\bm{m}$-monotonicity}:] for all $\alpha, \beta \in I^1\times \dots \times I^m$ with $\alpha < \beta$,
$\sum\nolimits_{M \subseteq \mathcal{M}(\alpha,\, \beta)}\, (-1)^{|M|}\mathcal{C}(\alpha \mathrel{M} \beta) \geq 0$.
\end{description}
In particular, if $I^s = [0,1]$ for each $s \in \mathcal{M}$, $\mathcal{C}$ is called a \textbf{copula}.\footnote{The definition of a sub-copula introduced here is slightly weaker than Definition 2.2.1 of \citet{N2006}, as we do not require that $I^s$ for each $s \in \mathcal{M}$ must contain $0$. 
Such a weakening is trivial, but better fits our discrete model setting.}
Alternatively, a copula $\mathcal{C}: [0,1]^m \rightarrow [0,1]$ can be reinterpreted as a joint cumulative distribution function of $m$ random variables, each of which is uniformly distributed on the interval $[0,1]$.
\medskip

\noindent
\textbf{Sklar's Theorem} in our discrete setting.
{\it
~The following two statements hold: 
\begin{itemize}
\item[\rm (i)] 
Given a lottery $\bm{\lambda} \in \Delta(A)$, there exists a copula $\mathcal{C}: [0,1]^m \rightarrow [0,1]$ such that $\bm{\lambda}\big|_{\underline{a}}^{a} = \mathcal{C}\Big(\bm{\lambda}^1\big|_{\underline{a}^1}^{a^1}, \dots, \bm{\lambda}^m\big|_{\underline{a}^m}^{a^m}\Big)$ for all $a \coloneqq (a^1, \dots, a^m) \in A$,
which implies 
\begin{align*}
\bm{\lambda}[a] 
= \sum_{M \subseteq \mathcal{M}(\underline{a},\, a)} (-1)^{|M|} \mathcal{C}\Big(\big(\bm{\lambda}^s\big|_{\underline{a}^s}^{\mathring{a}^s}\big)_{s \in M}, \big(\bm{\lambda}^t\big|_{\underline{a}^t}^{a^t}\big)_{t \notin M}\Big)~~\textrm{for all}~a \in A.
\end{align*}
Moreover, the copula $\mathcal{C}$ is uniquely determined on $\emph{CR}(\bm{\lambda}^1) \times \dots \times \emph{CR}(\bm{\lambda}^m)$.

\item[\rm (ii)] 
Conversely, given a marginal lottery $\lambda^s \in \Delta(A^s)$ for each $s \in \mathcal{M}$ and a copula $\mathcal{C}: [0,1]^m \rightarrow [0,1]$, let $\bm{\lambda}: A \rightarrow \mathbb{R}$ be a function such that
\begin{align*}
\bm{\lambda}[a] = \sum_{M \subseteq \mathcal{M}(\underline{a},\, a)} (-1)^{|M|} \mathcal{C}\Big(\big(\lambda^s\big|_{\underline{a}^s}^{\mathring{a}^s}\big)_{s \in M}, \big(\lambda^t\big|_{\underline{a}^t}^{a^t}\big)_{t \notin M}\Big) ~~\textrm{for all}~a \in A.
\end{align*}
Then, $\bm{\lambda}$ is a lottery over $A$ and
$\bm{\lambda}^s = \lambda^s$ for all $s \in \mathcal{M}$.
\end{itemize}
}

Fixing a sub-copula $\mathcal{C}: I^1\times \dots \times I^m \rightarrow [0,1]$, 
given $\hat{I}^s \coloneqq I^s \cup \{0\}$ for each $s \in \mathcal{M}$, let the function $\widehat{\mathcal{C}}: \hat{I}^1 \times \dots \times \hat{I}^m \rightarrow [0,1]$ be such that 
$\widehat{\mathcal{C}}(\alpha) =
\left\{
\begin{array}{ll}
\mathcal{C}(\alpha) & \textrm{if}~\alpha \in I^1\times \dots \times I^m,~\textrm{and}\\
0 & \textrm{otherwise.}
\end{array}
\right.$.
It is easy to show that $\widehat{\mathcal{C}}$ is well-defined, and is also a sub-copula, satisfying Definition 2.2.1 of \citet{N2006}.
Immediately, by Lemma 2.3.5 of \citet{N2006}, we have a copula $\mathcal{C}^{\ast}: [0,1]^m \rightarrow [0,1]$ such that $\mathcal{C}^{\ast}(\alpha) = \widehat{\mathcal{C}}(\alpha)$ for all $\alpha \in \hat{I}^1\times \dots \times \hat{I}^m$.
This hence implies that the sub-copula $\mathcal{C}$ can be expanded to the copula $\mathcal{C}^{\ast}$, where $\mathcal{C}(\alpha) = \mathcal{C}^{\ast}(\alpha)$ for all $\alpha \in I^1\times \dots \times I^m$.

\begin{remark}\label{rem:copulawrtmvs}\rm
Given a marginal voting scheme $\phi^s: [A^s]^n \rightarrow \Delta(A^s)$ for each $s \in \mathcal{M}$, 
let $\mathscr{C}: [0,1]^m \rightarrow [0,1]$ be a copula w.r.t.~$\phi^1, \dots, \phi^m$ (Definition \ref{def:semiwrtmvs}).
Given a voting profile $\bm{x} \in A^n$, it is clear that $1 \in \textrm{CR}\big(\phi^s(\bm{x}^s)\big)$ for each $s \in \mathcal{M}$. More importantly, notice that $\mathscr{C}$ satisfies the requirements of groundedness and $m$-monotonicity on the subdomain $\Upsilon(\bm{x}) = \textrm{CR}\big(\phi^1(\bm{x}^1)\big)\times \dots \times \textrm{CR}\big(\phi^m(\bm{x}^m)\big) \subseteq [0,1]^m$:
\begin{itemize}
\item[\rm (i)] for all $\alpha \in \Upsilon(\bm{x})$, 
$[\textrm{there exists}~s \in \mathcal{M}~\textrm{such that}~\alpha^s =0]\Rightarrow [\mathscr{C}(\alpha) = 0]$, and\\
$[\textrm{there exists}~ s \in \mathcal{M}~ \textrm{such that}~ \alpha^t = 1~ \textrm{for all} ~t \in \mathcal{M}\backslash \{s\}]\Rightarrow [\mathscr{C}(\alpha) = \alpha^s]$;

\item[\rm (ii)] for all $\alpha, \beta \in \Upsilon(\bm{x})$ with $\alpha< \beta$,
$\sum\nolimits_{M \subseteq \mathcal{M}(\alpha,\, \beta)}\, (-1)^{|M|}\mathscr{C}(\alpha \mathrel{M} \beta) \geq 0$.\footnote{We can find another voting profile $\bm{x}' \in A^n$ that is neighbor to $\bm{x}$. Then, by $\Upsilon(\bm{x}) \subseteq \Upsilon(\bm{x}, \bm{x}')$ and neighbor-$m$-monotonicity of $\mathscr{C}$ at $\Upsilon(\bm{x}, \bm{x}')$, we have 
$\sum\nolimits_{M \subseteq \mathcal{M}(\alpha,\, \beta)}\, (-1)^{|M|}\widehat{\mathcal{C}}(\alpha \mathrel{M} \beta) \geq 0$ for all $\alpha, \beta \in \Upsilon(\bm{x})$ with $\alpha < \beta$.}
\end{itemize}
Hence, the restriction of $\mathscr{C}$ on the subdomain $\Upsilon(\bm{x})$ is a sub-copula.
Thus, $\mathscr{C}$ induces a sub-copula for each voting profile, which can be further expanded to a copula, that varies across voting profiles (recall the second heuristic example of the Introduction elaborated in Section \ref{sec:results}-\ref{sec:copulawrtmvs}). Therefore, $\mathscr{C}$ can be alternatively viewed as one possible merging of multiple copulas that keeps the requirement of groundedness, and preserves the property of $m$-monotonicity at those vectors of $[0,1]^m$ that are selected by the given marginal voting schemes.
Hence, we call $\mathscr{C}$ a copula w.r.t.~$\phi^1, \dots, \phi^m$.
\hfill$\Box$
\end{remark}

\section{Proof of Fact \ref{fact:semicopula-copula}}\label{app:semicopula-copula}

According to the argument made in Appendix \ref{app:copula},
on the subdomain $\Upsilon(\bm{x}) = \textrm{CR}\big(\phi^1(\bm{x}^1)\big)\times \dots \times \textrm{CR}\big(\phi^m(\bm{x}^m)\big)$, we induce a sub-copula
$\widehat{\mathcal{C}}: \Upsilon(\bm{x}) \rightarrow [0,1]$, where $\widehat{\mathcal{C}}(\alpha) = \mathscr{C}(\alpha)$ for all $\alpha \in \Upsilon(\bm{x})$.
Furthermore, $\widehat{\mathcal{C}}$ can be expanded to a copula $\mathcal{C}: [0,1]^m \rightarrow [0,1]$, where $\mathcal{C}(\alpha)= \widehat{\mathcal{C}}(\alpha) = \mathscr{C}(\alpha) $ for all $\alpha \in \Upsilon(\bm{x})$.
Then, according to the marginal lotteries $\lambda^1 \coloneqq \phi^1(\bm{x}^1), \dots, \lambda^m \coloneqq \phi^m(\bm{x}^m)$, by statement (ii) of Sklar's Theorem specified in Appendix \ref{app:copula},
we can generate a lottery $\bm{\lambda}: A \rightarrow [0,1]$ such that for all $a \in A$,
$\bm{\lambda}[a] = \sum\nolimits_{M \subseteq \mathcal{M}(\underline{a},\, a)} (-1)^{|M|} \mathcal{C}\Big(\big(\lambda^s\big|_{\underline{a}^s}^{\mathring{a}^s}\big)_{s \in M}, \big(\lambda^t\big|_{\underline{a}^t}^{a^t}\big)_{t \notin M}\Big)
= \sum\nolimits_{M \subseteq \mathcal{M}(\underline{a},\, a)} (-1)^{|M|} \mathscr{C}\Big(\big(\lambda^s\big|_{\underline{a}^s}^{\mathring{a}^s}\big)_{s \in M}, \big(\lambda^t\big|_{\underline{a}^t}^{a^t}\big)_{t \notin M}\Big)$.

\section{Proof of Proposition \ref{prop:strategy-proofness}}\label{app:strategy-proofness}

Let RSCF $\varphi: \mathbb{D}_<^n \rightarrow \Delta(A)$ be a voting via a copula, 
where the marginal voting schemes are $\phi^1, \dots, \phi^m$, and the copula w.r.t.~$\phi^1, \dots, \phi^m$ is $\mathscr{C}: [0,1]^m \rightarrow [0,1]$.
Moreover, for each $s \in \mathcal{M}$, let $\phi^s$ be strategy-proof on the marginal single-peaked domain $\mathbb{D}_{<^s}$.

We first show that $\varphi$ satisfies unanimity.
Given $P \in \mathbb{D}_<^n$, 
let $r_1(P_1) = \dots = r_1(P_n) \coloneqq a$.
We show $\varphi(P)[a] = 1$.
For each $s \in \mathcal{M}$,
given $\bm{a}^s \coloneqq (a^s, \dots, a^s) \in [A^s]^n$, 
we by unanimity of $\phi^s$ know 
$\phi^s(\bm{a}^s)\big|_{\underline{a}^s}^{a^s} =  1$ and
$\phi^s(\bm{a}^s)\big|_{\underline{a}^s}^{\mathring{a}^s}  = 0$ if $\underline{a}^s<^s a^s$.
Then, we by Eqn.~(\ref{eqn:construction}) calculate
$\varphi(P)[a]
= \mathscr{C}\big(\phi^1(\bm{a}^1)\big|_{\underline{a}^1}^{a^1}, \dots, 
\phi^m(\bm{a}^m)\big|_{\underline{a}^m}^{a^m}\big)
+\sum\nolimits_{M\in \mathcal{M}(\underline{a},\, a):~ M\neq \emptyset}\,(-1)^{|M|}\mathscr{C}\Big(\big(\phi^s(\bm{a}^s)\big|_{\underline{a}^s}^{\mathring{a}^s}\big)_{s \in M}, \big(\phi^t(\bm{a}^t)\big|_{\underline{a}^t}^{a^t}\big)_{t \notin M}\Big)
=\mathscr{C}(1, \dots, 1) 
+\sum\nolimits_{M\in \mathcal{M}(\underline{a},\, a):~ M\neq \emptyset}
\,(-1)^{|M|}\mathscr{C}\big(\,\underset{M}{\underbrace{0,\dots, 0}}\,, 1, \dots, 1\,\big)
=1$, where the last equality follows from groundedness of $\mathscr{C}$, as required.
Henceforth, we show strategy-proofness of $\varphi$.
We first introduce two general facts and three lemmas on $\varphi$ as the preparation for the proof.

\begin{fact}\label{fact:setcombination}
Given a function $\bm{\lambda}: A \rightarrow \mathbb{R}$, 
let $\bm{\lambda}\big|_{\underline{a}}^{x} \coloneqq \sum\nolimits_{z \in \langle \underline{a},\, x\rangle}\bm{\lambda}[z]$ for all $x \in A$.
Given $a,b \in A$ with $a^s \leq^s b^s$ for all $s \in \mathcal{M}$, 
we have 
$\bm{\lambda}\big|_a^b = \sum\nolimits_{M \subseteq \mathcal{M}(\underline{a},\, a)} ~(-1)^{|M|} \bm{\lambda}\big|_{\underline{a}}^{(\mathring{a}^M,\, b^{-M})}$.
\end{fact}

\begin{proof}
We first consider the case $|\mathcal{M}(\underline{a}, a)| = 0$, which implies $a = \underline{a}$ and $\mathcal{M}(\underline{a}, a) = \emptyset$.
Immediately, we have $\bm{\lambda}\big|_{a}^{b}
= \sum\nolimits_{M \subseteq \mathcal{M}(\underline{a},\, a)} ~(-1)^{|M|} \bm{\lambda}\big|_{\underline{a}}^{(\mathring{a}^M,\, b^{-M})}$, as required.
Next, we establish an induction hypothesis:
Given $k \in \{1, \dots, m\}$, for all $a, b \in A$ with $a^s \leq^s b^s$ for all $s \in \mathcal{M}$, 
if $|\mathcal{M}(\underline{a}, a)|< k$, then
$\bm{\lambda}\big|_a^b = \sum\nolimits_{M \subseteq \mathcal{M}(\underline{a},\, a)} ~(-1)^{|M|} \bm{\lambda}\big|_{\underline{a}}^{(\mathring{a}^M,\, b^{-M})}$.
To complete the verification, given $a, b \in A$ with $a^s \leq^s b^s$ for all $s \in \mathcal{M}$ and $|\mathcal{M}(\underline{a}, a)|= k$, we show
$\bm{\lambda}\big|_a^b = \sum\nolimits_{M \subseteq \mathcal{M}(\underline{a},\, a)} ~(-1)^{|M|} \bm{\lambda}\big|_{\underline{a}}^{(\mathring{a}^M,\, b^{-M})}$.

Given $s \in \mathcal{M}(\underline{a}, a)$, let $\hat{a} \coloneqq (\underline{a}^s, a^{-s})$ and $\hat{b} \coloneqq (\mathring{a}^s, b^{-s})$.
Note that $|\mathcal{M}(\underline{a}, \hat{a})|=|\mathcal{M}(\underline{a}, a)|-1 =k-1$, 
$\hat{a}^t \leq^t \hat{b}^t \leq^t b^t$ for all $t \in \mathcal{M}$,
and
$\langle a, b\rangle = 
\langle a^s, b^s\rangle \times \big[\times_{t \neq s}\langle a^t, b^t\rangle\big]
= \big[\langle \underline{a}^s, b^s\rangle \backslash \langle \underline{a}^s, \mathring{a}^s\rangle\big]
\times \big[\times_{t \neq s}\langle a^t, b^t\rangle\big]
= \big\langle (\underline{a}^s, a^{-s}), (b^s, b^{-s})\big\rangle\big\backslash
\big\langle (\underline{a}^s, a^{-s}), (\mathring{a}^s, b^{-s})\big\rangle
= \langle \hat{a}, b\rangle\backslash \langle \hat{a}, \hat{b}\rangle$.
Then, we calculate
\begin{align*}
\bm{\lambda}\big|_a^b 
= &~ \bm{\lambda}\big|_{\hat{a}}^b -\bm{\lambda}\big|_{\hat{a}}^{\hat{b}} \\
= &~ \sum_{M \subseteq \mathcal{M}(\underline{a},\, \hat{a})} ~(-1)^{|M|} \bm{\lambda}\big|_{\underline{a}}^{(\mathring{\hat{a}}^M,\, b^{-M})}
-\sum_{M \subseteq \mathcal{M}(\underline{a},\, \hat{a})} ~(-1)^{|M|} \bm{\lambda}\big|_{\underline{a}}^{(\mathring{\hat{a}}^M,\,\hat{b}^{-M})}\quad \textrm{by induction hypothesis}\\
=&~ \sum_{M \subseteq \mathcal{M}(\underline{a},\, a):~s \notin M} ~(-1)^{|M|} \bm{\lambda}\big|_{\underline{a}}^{(\mathring{\hat{a}}^M,\, b^{-M})}
-\sum_{M \subseteq \mathcal{M}(\underline{a},\, a):~s \notin M} ~(-1)^{|M|} \bm{\lambda}\big|_{\underline{a}}^{(\mathring{\hat{a}}^M,\,\hat{b}^{-M})}\\
=&~ \sum_{M \subseteq \mathcal{M}(\underline{a},\, a):~s \notin M} ~(-1)^{|M|} \bm{\lambda}\big|_{\underline{a}}^{(\mathring{a}^M,\, b^s, \,b^{-M\cup \{s\}})}
+\sum_{M \subseteq \mathcal{M}(\underline{a},\, a):~s \notin M} ~(-1)^{|M|+1} \bm{\lambda}\big|_{\underline{a}}^{(\mathring{a}^M,\,\mathring{a}^s,\,b^{-M\cup \{s\}})}\\
=&~ \sum_{M \subseteq \mathcal{M}(\underline{a},\, a):~s \notin M} ~(-1)^{|M|} \bm{\lambda}\big|_{\underline{a}}^{(\mathring{a}^M,\, b^{-M})}
+\sum_{M \subseteq \mathcal{M}(\underline{a},\, a):~s \in M} ~(-1)^{|M|} \bm{\lambda}\big|_{\underline{a}}^{(\mathring{a}^M,\,b^{-M})}\\
=&~ \sum_{M \subseteq \mathcal{M}(\underline{a},\, a)} ~(-1)^{|M|} \bm{\lambda}\big|_{\underline{a}}^{(\mathring{a}^M,\, b^{-M})},\quad \textrm{as required.}
\end{align*}
This completes the verification of the induction hypothesis, and hence proves the fact.
\end{proof}

\begin{fact}\label{fact:superset}
Given a nonempty subset $I^s \subseteq [0,1]$ for each $s \in \mathcal{M}$,
a function $\mathcal{C}:I^1 \times \dots \times I^m \rightarrow [0,1]$, 
two vectors $\alpha, \beta \in I^1 \times \dots \times I^m$ with $\alpha < \beta$ and a superset $\mathcal{M}' \supset \mathcal{M}(\alpha, \beta)$, we have 
$\mathop{\sum}\nolimits_{M \subseteq \mathcal{M}'}\, (-1)^{|M|}\mathcal{C}(\alpha \mathrel{M} \beta) =  0$.
\end{fact}

\begin{proof}
Note that there must exist $s \in \mathcal{M}'$ such that $\alpha^s = \beta^s$.
This implies that for each $M \subseteq \mathcal{M}'$ with $s \notin M$, 
$\alpha \mathrel{M} \beta = \alpha \mathrel{(M+\{s\})} \beta$.
Then, we have
\begin{align*}
\mathop{\sum}_{M \subseteq \mathcal{M}'}\, (-1)^{|M|}\mathcal{C}(\alpha \mathrel{M} \beta)
= &~ \mathop{\sum}_{M \subseteq \mathcal{M}':\, s \notin M}\, (-1)^{|M|}\mathcal{C}(\alpha \mathrel{M} \beta)+ \mathop{\sum}_{M \subseteq \mathcal{M}':\, s \in M}\, (-1)^{|M|}\mathcal{C}(\alpha \mathrel{M} \beta)\\
= &~ \mathop{\sum}_{M \subseteq \mathcal{M}':\, s \notin M}\, (-1)^{|M|}\mathcal{C}(\alpha \mathrel{M} \beta)+ \mathop{\sum}_{M \subseteq \mathcal{M}':\, s \notin M}\, (-1)^{|M+\{s\}|}\mathcal{C}(\alpha \mathrel{(M+\{s\})} \beta)\\
= &~ \mathop{\sum}_{M \subseteq \mathcal{M}':\, s \notin M}\, (-1)^{|M|}\mathcal{C}(\alpha \mathrel{M} \beta)- \mathop{\sum}_{M \subseteq \mathcal{M}':\, s \notin M}\, (-1)^{|M|}\mathcal{C}(\alpha \mathrel{M} \beta)\\
=&~0.
\end{align*}
This completes the verification of the Fact.
\end{proof}

\begin{lemma}\label{lem:cumulation}
Given $P \coloneqq (P_1, \dots, P_n)\in \mathbb{D}_<^n$, let $r_1(P_i) \coloneqq x_i$ for each $i \in N$ and $\bm{x}^s \coloneqq (x_1^s, \dots, x_n^s)$ for each $s \in \mathcal{M}$.
We have 
$\varphi(P)\big|_{\underline{a}}^{a} 
= \mathscr{C}\Big(\phi^1(\bm{x}^1)\big|_{\underline{a}^1}^{a^1}, \dots, 
\phi^m(\bm{x}^m)\big|_{\underline{a}^m}^{a^m}\Big)$ for all $a \in A$.
\end{lemma}

\begin{proof}
By Eqn.~(\ref{eqn:construction}), the fact holds evidently if $a = \underline{a}$.
Next, fixing an arbitrary $a \in A \backslash\{\underline{a}\}$, we establish an induction hypothesis: for all $b \in \langle \underline{a}, a\rangle \backslash \{a\}$,
$\varphi(P)\big|_{\underline{a}}^{b} = 
\mathscr{C}\Big(\phi^1(\bm{x}^1)\big|_{\underline{a}^1}^{b^1}, \dots, \phi^m(\bm{x}^m)\big|_{\underline{a}^m}^{b^m}\Big)$.
To complete the verification, we show
$\varphi(P)\big|_{\underline{a}}^{a}
=\mathscr{C}\Big(\phi^1(\bm{x}^1)\big|_{\underline{a}^1}^{a^1}, \dots, 
\phi^m(\bm{x}^m)\big|_{\underline{a}^m}^{a^m}\Big)$.
For each non-empty subset $M \subseteq \mathcal{M}(\underline{a},a)$,
note that $(\mathring{a}^{M}, a^{-M}) \in \langle \underline{a}, a\rangle\backslash \{a\}$, and the induction hypothesis implies
$\varphi(P)\big|_{\underline{a}}^{(\mathring{a}^M,\, a^{-M})}
= \mathscr{C}\Big(\big(\phi^s(\bm{x}^s)\big|_{\underline{a}^s}^{\mathring{a}^s}\big)_{s\in M}, 
\big(\phi^t(\bm{x}^t)\big|_{\underline{a}^t}^{a^t}\big)_{t \notin M}\Big)$.
Then, we have
\begin{align*}
\varphi(P)\big|_{\underline{a}}^{a}
= &~ \sum_{M \subseteq \mathcal{M}(\underline{a},\, a)}\,
(-1)^{|M|}\varphi(P)\big|_{\underline{a}}^{(\mathring{a}^M,\, a^{-M})}
-\sum_{M \subseteq \mathcal{M}(\underline{a},\, a):~M \neq \emptyset}\,
(-1)^{|M|}\varphi(P)\big|_{\underline{a}}^{(\mathring{a}^M,\, a^{-M})}\\
= &~ \varphi(P)[a]- \sum_{M \subseteq \mathcal{M}(\underline{a},\, a):~M \neq \emptyset}\,
(-1)^{|M|}\varphi(P)\big|_{\underline{a}}^{(\mathring{a}^M,\, a^{-M})} \quad \textrm{by Fact \ref{fact:setcombination}}\\
= &~ ~~~\,~~~~\sum_{M \subseteq \mathcal{M}(\underline{a},\, a)}\,
(-1)^{|M|}\mathscr{C}\Big(\big(\phi^s(\bm{x}^s)\big|_{\underline{a}^s}^{\mathring{a}^s}\big)_{s \in M}, 
\big(\phi^t(\bm{x}^t)\big|_{\underline{a}^t}^{a^t}\big)_{t \notin M}\Big)\quad \textrm{by Eqn.~(\ref{eqn:construction})}\\
&~ - \sum_{M \subseteq \mathcal{M}(\underline{a},\, a):~M \neq \emptyset}\,
(-1)^{|M|}\mathscr{C}\Big(\big(\phi^s(\bm{x}^s)\big|_{\underline{a}^s}^{\mathring{a}^s}\big)_{s \in M}, 
\big(\phi^t(\bm{x}^t)\big|_{\underline{a}^t}^{a^t}\big)_{t \notin M}\Big) \quad \textrm{by induction hypothesis}\\
= &~ \mathscr{C}\Big(\phi^1(\bm{x}^1)\big|_{\underline{a}^1}^{a^1}, \dots,
\phi^m(\bm{x}^m)\big|_{\underline{a}^m}^{a^m}\Big), \quad \textrm{as required.}
\end{align*}
This completes the verification.
\end{proof}

\begin{lemma}\label{lem:neighbor}
Given $s \in \mathcal{M}$, neighbor elements $a^s, b^s \in A^s$ on $<^s$, $i \in N$ and
$x_{-i}^s \in [A^s]^{n-1}$, we have
\emph{(i)} $\phi^s(a^s, x_{-i}^s)\big|_{\underline{a}^s}^{z^s} = \phi^s(b^s, x_{-i}^s)\big|_{\underline{a}^s}^{z^s}~
\textrm{for all}~z^s \in A^s\backslash \{a^s\}$, and
\emph{(ii)} $\phi^s(a^s, x_{-i}^s)\big|_{\underline{a}^s}^{a^s} \geq \phi^s(b^s, x_{-i}^s)\big|_{\underline{a}^s}^{a^s}$.
\end{lemma}

\begin{proof}
Since $a^s$ and $b^s$ are neighbors on $<^s$,
there exist two marginal single-peaked preferences $P_i^s, P_i^{s\, \prime} \in \mathbb{D}_{<^s}$ such that $r_1(P_i^s) = r_2(P_i^{s\, \prime}) = a^s$, 
$r_1(P_i^{s\, \prime}) = r_2(P_i^s) = b^s$ and $r_k(P_i^s) = r_k(P_i^{s\, \prime})$ for all $k \in \{3, \dots, |A^s|\}$.
Then, strategy-proofness of $\phi^s$ implies
$\phi^s(a^s, x_{-i}^s) \mathrel{[P_i^s]} \phi^s(b^s, x_{-i}^s)$ and $\phi^s(b^s, x_{-i}^s) \mathrel{[P_i^{s\, \prime}]} \phi^s(a^s, x_{-i}^s)$.
Consequently, we have
$\phi^s(a^s, x_{-i}^s)[a^s] \geq \phi^s(b^s, x_{-i}^s)[a^s]$ and 
$\phi^s(a^s, x_{-i}^s)[z^s] = \phi^s(b^s, x_{-i}^s)[z^s]$ for all $z^s \in A^s \backslash \{a^s, b^s\}$,
which imply $\phi^s(a^s, x_{-i}^s)\big|_{\underline{a}^s}^{z^s} = \phi^s(b^s, x_{-i}^s)\big|_{\underline{a}^s}^{z^s}~
\textrm{for all}~z^s \in A^s\backslash \{a^s\}$, and $\phi^s(a^s, x_{-i}^s)\big|_{\underline{a}^s}^{a^s} \geq \phi^s(b^s, x_{-i}^s)\big|_{\underline{a}^s}^{a^s}$, as required.
\end{proof}

\begin{lemma}\label{lem:neighbor2}
Given $i \in N$, $P_i, P_i' \in \mathbb{D}_<$ and $P_{-i} \in \mathbb{D}_<^{n-1}$, 
let $\varphi(P_i, P_{-i}) \coloneqq \bm{\lambda}$ and
$\varphi(P_i', P_{-i}) \coloneqq \bm{\omega}$.
If $r_1(P_i)^s \coloneqq a^s$ and $r_1(P_i')^s \coloneqq b^s$ are neighbors on $<^s$, and $r_1(P_i)^{-s} = r_1(P_i')^{-s}$, we have
\begin{itemize}
\item[\rm (i)] 
$\bm{\lambda}[z] = \bm{\omega}[z]$ for all $z \in A$ with $z^s \notin \{a^s, b^s\}$,

\item[\rm (ii)] 
$\bm{\lambda}[(a^s, z^{-s})]+ \bm{\lambda}[(b^s, z^{-s})]
=\bm{\omega}[(a^s, z^{-s})]+\bm{\omega}[(b^s, z^{-s})]$
for all $z^{-s} \in A^{-s}$,
and

\item[\rm (iii)] 
$\bm{\lambda}[(a^s, z^{-s})]
\geq \bm{\omega}[(a^s, z^{-s})]$ for all $z^{-s} \in A^{-s}$,
\end{itemize}
\end{lemma}

\iffalse
Second, we introduce the notion of neighbor preferences.
Two preferences $P_i, P_i' \in \mathbb{D}_<$, given $r_1(P_i) \coloneqq a$ and $r_1(P_i') \coloneqq b$, are called \textbf{neighbor preferences} if
(i) $a^s$ and $b^s$ are neighbors on $<^s$ for some $s \in \mathcal{M}$ and $a^{-s} = b^{-s}$,
(ii) for each $z^{-s} \in A^{-s}$,
there exists $k \in \{1, \dots, |A|-1\}$ such that $r_k(P_i) = r_{k+1}(P_i') = (a^s, z^{-s})$ and
$r_k(P_i') = r_{k+1}(P_i) = (b^s, z^{-s})$, and 
(iii) for each $z \in A$ with $z^s \notin \{a^s, b^s\}$, there exists $k \in \{3, \dots, |A|\}$ such that
$r_k(P_i) = r_k(P_i') = z$.

\fi

\begin{proof}
For notational convenience, let $r_1(P_i)^{-s} = r_1(P_i')^{-s} \coloneqq x_i^{-s}$ and $r_1(P_j) \coloneqq x_j$ for all $j \in N \backslash \{i\}$.
Thus, we have the neighbor voting profiles $\bm{x} \coloneqq \big((a^s, x_i^{-s}), x_{-i}\big)$ and
$\bm{x}' \coloneqq \big((b^s, x_i^{-s}), x_{-i}\big)$.
For ease of presentation, let $\bm{x}^s \coloneqq (a^s, x_{-i}^s)$,
$\bm{x}^{s\, \prime} \coloneqq (b^s, x_{-i}^s)$ and
$\bm{x}^t \coloneqq \bm{x}^{t\, \prime} = (x_1^t, \dots, x_n^t)$ for all $t \in \mathcal{M}\backslash \{s\}$.
We assume w.l.o.g.~that $a^s <^s b^s$, which implies $\mathring{b}^s = a^s$.
By multidimensional single-peakedness, we know $(a^s, z^{-s})\mathrel{P_i} (b^s, z^{-s})$ for all $z^{-s} \in A^{-s}$. We establish three claims that respectively show the three statements.\medskip

\noindent
\textsc{Claim 1}: For all $z \in A$ with $z^s \notin \{a^s, b^s\}$, we have
$\bm{\lambda}[z] = \bm{\omega}[z]$.\medskip

We partition the set $\big\{z \in A: z^s \notin \{a^s, b^s\}\big\}$ into two parts:
$B \coloneqq \{z \in A: z^s <^s a^s\}$ and $B' \coloneqq \{z \in A: b^s<^s z^s\}$ which are disjoint.

Given $z \in B$, notice that $(\mathring{z}^M, z^{-M}) \in B$ for all $M \subseteq \mathcal{M}(\underline{a}, z)$,
$\bm{\lambda}[z] =
\sum\nolimits_{M \subseteq \mathcal{M}(\underline{a},\, z)} ~(-1)^{|M|} \bm{\lambda}\big|_{\underline{a}}^{(\mathring{z}^M,\, z^{-M})}$ and
$\bm{\omega}[z] =\sum\nolimits_{M \subseteq \mathcal{M}(\underline{a},\, z)} ~(-1)^{|M|} \bm{\omega}\big|_{\underline{a}}^{(\mathring{z}^M,\, z^{-M})}$ by Fact \ref{fact:setcombination}.
Hence, to show $\bm{\lambda}[z] = \bm{\omega}[z]$ for all $z \in B$,
it suffices to show $\bm{\lambda}\big|_{\underline{a}}^{z} = \bm{\omega}\big|_{\underline{a}}^{z}$ for all $z \in B$.
Given $z\in B$,
since $z^s <^s a^s$,
we have 
$\phi^s(a^s, x_{-i}^s)\big|_{\underline{a}^s}^{z^s}  
= \phi^s(b^s, x_{-i}^s)\big|_{\underline{a}^s}^{z^s}$ by condition (i) of Lemma \ref{lem:neighbor}, 
which by Lemma \ref{lem:cumulation} implies
$\bm{\lambda}\big|_{\underline{a}}^{z} 
= \mathscr{C}\Big(\phi^s(a^s, x_{-i}^s)\big|_{\underline{a}^s}^{z^s} , \big(\phi^t(\bm{x}^t)\big|_{\underline{a}^t}^{z^t} \big)_{t \neq s}\Big)
= \mathscr{C}\Big(\phi^s(b^s, x_{-i}^s)\big|_{\underline{a}^s}^{z^s} , \big(\phi^t(\bm{x}^t)\big|_{\underline{a}^t}^{z^t} \big)_{t \neq s}\Big)
= \bm{\omega}\big|_{\underline{a}}^{z} $, as required.

Next, given $z \in B'$, 
it is clear that $s \in \mathcal{M}(\underline{a}, z)$ and $a^s <^s b^s \leq^s \mathring{z}^s <^s z^s$.
Then, we by Eqn.~(\ref{eqn:construction}) and condition (i) of Lemma \ref{lem:neighbor} calculate
\begin{align*}
\bm{\lambda}[z]
= &~  ~~~\sum_{M\subseteq \mathcal{M}(\underline{a}, \,z):\,s \notin M}
(-1)^{|M|}\mathscr{C}\Big(
\phi^s(a^s, x_{-i}^s)\big|_{\underline{a}^s}^{z^s},
\big(\phi^{\tau}(\bm{x}^{\tau})\big|_{\underline{a}^{\tau}}^{\mathring{z}^{\tau}}\big)_{\tau \in M}, \big(\phi^t(\bm{x}^t)\big|_{\underline{a}^t}^{z^t}\big)_{t \notin M\cup \{s\}}\Big)\\
&~+  \sum_{M\subseteq \mathcal{M}(\underline{a}, \,z):\, s \in M}
(-1)^{|M|}\mathscr{C}\Big(
\phi^s(a^s, x_{-i}^s)\big|_{\underline{a}^s}^{\mathring{z}^s},
\big(\phi^{\tau}(\bm{x}^{\tau})\big|_{\underline{a}^{\tau}}^{\mathring{z}^{\tau}}\big)_{\tau \in M\backslash \{s\}}, \big(\phi^t(\bm{x}^t)\big|_{\underline{a}^t}^{z^t}\big)_{t \notin M}\Big) \\
=&~  ~~~\sum_{M\subseteq \mathcal{M}(\underline{a}, \,z):\,s \notin M}
(-1)^{|M|}\mathscr{C}\Big(
\phi^s(b^s, x_{-i}^s)\big|_{\underline{a}^s}^{z^s},
\big(\phi^{\tau}(\bm{x}^{\tau})\big|_{\underline{a}^{\tau}}^{\mathring{z}^{\tau}}\big)_{\tau \in M}, \big(\phi^t(\bm{x}^t)\big|_{\underline{a}^t}^{z^t}\big)_{t \notin M\cup \{s\}}\Big) \\
&~+  \sum_{M\subseteq \mathcal{M}(\underline{a}, \,z):\, s \in M}
(-1)^{|M|}\mathscr{C}\Big(
\phi^s(b^s, x_{-i}^s)\big|_{\underline{a}^s}^{\mathring{z}^s},
\big(\phi^{\tau}(\bm{x}^{\tau})\big|_{\underline{a}^{\tau}}^{\mathring{z}^{\tau}}\big)_{\tau \in M\backslash \{s\}}, \big(\phi^t(\bm{x}^t)\big|_{\underline{a}^t}^{z^t}\big)_{t \notin M}\Big) \\
=&~ \bm{\omega}[z],\quad \textrm{as required.}\\[-2.5em]
\end{align*}
This completes the verification of the claim.\medskip

\noindent
\textsc{Claim 2}: Given $z^{-s} \in A^{-s}$, we have
$\bm{\lambda}[(a^s, z^{-s})]+ \bm{\lambda}[(b^s, z^{-s})]
=\bm{\omega}[(a^s, z^{-s})]+\bm{\omega}[(b^s, z^{-s})]$.

\medskip

There are two cases to consider: $\underline{a}^s = a^s$ and $\underline{a}^s <^s a^s$.
First, let $\underline{a}^s = a^s$. Thus, $s \notin \mathcal{M}\big(\underline{a},(a^s, z^{-s})\big)$ and
$\mathcal{M}\big(\underline{a}, (b^s, z^{-s})\big) = \mathcal{M}\big(\underline{a},(a^s, z^{-s})\big) \cup \{s\}$.
Then, we by Eqn.~(\ref{eqn:construction}) calculate
\begin{align}
&~\bm{\lambda}[(a^s, z^{-s})]+ \bm{\lambda}[(b^s, z^{-s})]\notag\\
=&~ ~~~~~~~~~~~\sum_{M\subseteq \mathcal{M}(\underline{a}, \,(a^s,\, z^{-s}))}
(-1)^{|M|}\mathscr{C}\Big(
\phi^s(a^s, x_{-i}^s)\big|_{\underline{a}^s}^{a^s},
\big(\phi^{\tau}(\bm{x}^{\tau})\big|_{\underline{a}^{\tau}}^{\mathring{z}^{\tau}}\big)_{\tau \in M},
\big(\phi^t(\bm{x}^t)\big|_{\underline{a}^t}^{z^t}\big)_{t \in M\cup\{s\}}\Big)\notag\\
&~ +\Bigg[\sum_{M\subseteq \mathcal{M}(\underline{a}, \,(b^s,\, z^{-s})):\, s \notin M}
(-1)^{|M|}\mathscr{C}\Big(
\phi^s(a^s, x_{-i}^s)\big|_{\underline{a}^s}^{b^s},
\big(\phi^{\tau}(\bm{x}^{\tau})\big|_{\underline{a}^{\tau}}^{\mathring{z}^{\tau}}\big)_{\tau \in M},
\big(\phi^t(\bm{x}^t)\big|_{\underline{a}^t}^{z^t}\big)_{t \in M\cup\{s\}}\Big)\notag\\
&~~~~~~ + 
\sum_{M\subseteq \mathcal{M}(\underline{a}, \,(b^s,\, z^{-s})):\, s \in M}
(-1)^{|M|}\mathscr{C}\Big(
\phi^s(a^s, x_{-i}^s)\big|_{\underline{a}^s}^{\mathring{b}^s},
\big(\phi^{\tau}(\bm{x}^{\tau})\big|_{\underline{a}^{\tau}}^{\mathring{z}^{\tau}}\big)_{\tau \in M\backslash\{s\}},
\big(\phi^t(\bm{x}^t)\big|_{\underline{a}^t}^{z^t}\big)_{t \in M}\Big)\Bigg] \notag\\
=&~ \sum_{M\subseteq \mathcal{M}(\underline{a}, \,(a^s,\, z^{-s}))}
(-1)^{|M|}\mathscr{C}\Big(
\phi^s(a^s, x_{-i}^s)\big|_{\underline{a}^s}^{a^s},
\big(\phi^{\tau}(\bm{x}^{\tau})\big|_{\underline{a}^{\tau}}^{\mathring{z}^{\tau}}\big)_{\tau \in M},
\big(\phi^t(\bm{x}^t)\big|_{\underline{a}^t}^{z^t}\big)_{t \in M\cup\{s\}}\Big)\notag\\
&~ +\Bigg[\sum_{M\subseteq \mathcal{M}(\underline{a}, \,(a^s,\, z^{-s}))}
(-1)^{|M|}\mathscr{C}\Big(
\phi^s(a^s, x_{-i}^s)\big|_{\underline{a}^s}^{b^s},
\big(\phi^{\tau}(\bm{x}^{\tau})\big|_{\underline{a}^{\tau}}^{\mathring{z}^{\tau}}\big)_{\tau \in M},
\big(\phi^t(\bm{x}^t)\big|_{\underline{a}^t}^{z^t}\big)_{t \in M\cup\{s\}}\Big)\notag\\
&~~~~~~ + 
\sum_{M\subseteq \mathcal{M}(\underline{a}, \,(a^s,\, z^{-s}))}
(-1)^{|M\cup\{s\}|}\mathscr{C}\Big(
\phi^s(a^s, x_{-i}^s)\big|_{\underline{a}^s}^{a^s},
\big(\phi^{\tau}(\bm{x}^{\tau})\big|_{\underline{a}^{\tau}}^{\mathring{z}^{\tau}}\big)_{\tau \in M},
\big(\phi^t(\bm{x}^t)\big|_{\underline{a}^t}^{z^t}\big)_{t \in M\cup\{s\}}\Big)\Bigg]~~~~~~\notag\\
=&~\sum_{M\subseteq \mathcal{M}(\underline{a}, \,(a^s,\, z^{-s}))}
(-1)^{|M|}\mathscr{C}\Big(
\phi^s(a^s, x_{-i}^s)\big|_{\underline{a}^s}^{b^s},
\big(\phi^{\tau}(\bm{x}^{\tau})\big|_{\underline{a}^{\tau}}^{\mathring{z}^{\tau}}\big)_{\tau \in M},
\big(\phi^t(\bm{x}^t)\big|_{\underline{a}^t}^{z^t}\big)_{t \in M\cup\{s\}}\Big).\label{eqn:middle1}
\end{align}
Analogous to Eqn.~(\ref{eqn:middle1}),
we have
\begin{align}
&~\bm{\omega}[(a^s, z^{-s})]+ \bm{\omega}[(b^s, z^{-s})]\notag\\
=&~ \sum_{M\subseteq \mathcal{M}(\underline{a}, \,(a^s,\, z^{-s}))}
(-1)^{|M|}\mathscr{C}\Big(
\phi^s(b^s, x_{-i}^s)\big|_{\underline{a}^s}^{b^s},
\big(\phi^{\tau}(\bm{x}^{\tau})\big|_{\underline{a}^{\tau}}^{\mathring{z}^{\tau}}\big)_{\tau \in M},
\big(\phi^t(\bm{x}^t)\big|_{\underline{a}^t}^{z^t}\big)_{t \in M\cup\{s\}}\Big). \label{eqn:middle12}
\end{align}
Furthermore, since $\phi^s(a^s, x_{-i}^s)\big|_{\underline{a}^s}^{b^s}=\phi^s(b^s, x_{-i}^s)\big|_{\underline{a}^s}^{b^s}$ by condition (i) of Lemma \ref{lem:neighbor},
it is immediately that Eqn.~(\ref{eqn:middle1}) equals to Eqn.~(\ref{eqn:middle12}), which implies
$\bm{\lambda}[(a^s, z^{-s})]+ \bm{\lambda}[(b^s, z^{-s})]=\bm{\omega}[(a^s, z^{-s})]+ \bm{\omega}[(b^s, z^{-s})]$.

Next, let $\underline{a}^s <^s a^s$.
Thus, $s \in \mathcal{M}\big(\underline{a}, (a^s, z^{-s})\big) = \mathcal{M}\big(\underline{a}, (b^s, z^{-s})\big)$ and  $\mathring{a}^s <^s a^s <^s b^s$.
Then, we by Eqn.~(\ref{eqn:construction}) calculate
\begin{align}
&~\bm{\lambda}[(a^s, z^{-s})]+ \bm{\lambda}[(b^s, z^{-s})]\notag\\
=&~~~~~ \Bigg[~\sum_{M\subseteq \mathcal{M}(\underline{a}, \,(a^s,\, z^{-s})):\, s \notin M}
(-1)^{|M|}\mathscr{C}\Big(
\phi^s(a^s, x_{-i}^s)\big|_{\underline{a}^s}^{a^s},
\big(\phi^{\tau}(\bm{x}^{\tau})\big|_{\underline{a}^{\tau}}^{\mathring{z}^{\tau}}\big)_{\tau \in M},
\big(\phi^t(\bm{x}^t)\big|_{\underline{a}^t}^{z^t}\big)_{t \in M\cup\{s\}}\Big)\notag\\
&~~~~~~ +\sum_{M\subseteq \mathcal{M}(\underline{a}, \,(a^s,\, z^{-s})):\, s \in M}
(-1)^{|M|}\mathscr{C}\Big(
\phi^s(a^s, x_{-i}^s)\big|_{\underline{a}^s}^{\mathring{a}^s},
\big(\phi^{\tau}(\bm{x}^{\tau})\big|_{\underline{a}^{\tau}}^{\mathring{z}^{\tau}}\big)_{\tau \in M \backslash\{s\}},
\big(\phi^t(\bm{x}^t)\big|_{\underline{a}^t}^{z^t}\big)_{t \in M}\Big)\Bigg]\notag\\
&~ + \Bigg[~~\sum_{M\subseteq \mathcal{M}(\underline{a}, \,(b^s,\, z^{-s})): \, s \notin M}
(-1)^{|M|}\mathscr{C}\Big(
\phi^s(a^s, x_{-i}^s)\big|_{\underline{a}^s}^{b^s},
\big(\phi^{\tau}(\bm{x}^{\tau})\big|_{\underline{a}^{\tau}}^{\mathring{z}^{\tau}}\big)_{\tau \in M},
\big(\phi^t(\bm{x}^t)\big|_{\underline{a}^t}^{z^t}\big)_{t \in M\cup\{s\}}\Big)\notag\\
&~~~~~~ +\sum_{M\subseteq \mathcal{M}(\underline{a}, \,(b^s,\, z^{-s})):\, s \in M}
(-1)^{|M|}\mathscr{C}\Big(
\phi^s(a^s, x_{-i}^s)\big|_{\underline{a}^s}^{\mathring{b}^s},
\big(\phi^{\tau}(\bm{x}^{\tau})\big|_{\underline{a}^{\tau}}^{\mathring{z}^{\tau}}\big)_{\tau \in M \backslash\{s\}},
\big(\phi^t(\bm{x}^t)\big|_{\underline{a}^t}^{z^t}\big)_{t \in M}\Big)\Bigg]\notag\\
=&~~~~~ \Bigg[~\sum_{M\subseteq \mathcal{M}(\underline{a}, \,(a^s,\, z^{-s})):\, s \notin M}
(-1)^{|M|}\mathscr{C}\Big(
\phi^s(a^s, x_{-i}^s)\big|_{\underline{a}^s}^{a^s},
\big(\phi^{\tau}(\bm{x}^{\tau})\big|_{\underline{a}^{\tau}}^{\mathring{z}^{\tau}}\big)_{\tau \in M},
\big(\phi^t(\bm{x}^t)\big|_{\underline{a}^t}^{z^t}\big)_{t \in M\cup\{s\}}\Big)\notag\\
&~~~~~~ +\sum_{M\subseteq \mathcal{M}(\underline{a}, \,(a^s,\, z^{-s})):\, s \in M}
(-1)^{|M|}\mathscr{C}\Big(
\phi^s(a^s, x_{-i}^s)\big|_{\underline{a}^s}^{\mathring{a}^s},
\big(\phi^{\tau}(\bm{x}^{\tau})\big|_{\underline{a}^{\tau}}^{\mathring{z}^{\tau}}\big)_{\tau \in M \backslash\{s\}},
\big(\phi^t(\bm{x}^t)\big|_{\underline{a}^t}^{z^t}\big)_{t \in M}\Big)\Bigg]\notag\\
&~ + \Bigg[~~\sum_{M\subseteq \mathcal{M}(\underline{a}, \,(a^s,\, z^{-s})): \, s \notin M}
(-1)^{|M|}\mathscr{C}\Big(
\phi^s(a^s, x_{-i}^s)\big|_{\underline{a}^s}^{b^s},
\big(\phi^{\tau}(\bm{x}^{\tau})\big|_{\underline{a}^{\tau}}^{\mathring{z}^{\tau}}\big)_{\tau \in M},
\big(\phi^t(\bm{x}^t)\big|_{\underline{a}^t}^{z^t}\big)_{t \in M\cup\{s\}}\Big)\notag\\
&~~~~~\, +\sum_{M\subseteq \mathcal{M}(\underline{a}, \,(a^s,\, z^{-s})):\, s \notin M}
(-1)^{|M\cup\{s\}|}\mathscr{C}\Big(
\phi^s(a^s, x_{-i}^s)\big|_{\underline{a}^s}^{a^s},
\big(\phi^{\tau}(\bm{x}^{\tau})\big|_{\underline{a}^{\tau}}^{\mathring{z}^{\tau}}\big)_{\tau \in M},
\big(\phi^t(\bm{x}^t)\big|_{\underline{a}^t}^{z^t}\big)_{t \in M\cup\{s\}}\Big)\Bigg]\notag\\
=&~\sum_{M\subseteq \mathcal{M}(\underline{a}, \,(a^s,\, z^{-s})):\, s \in M}
(-1)^{|M|}\mathscr{C}\Big(
\phi^s(a^s, x_{-i}^s)\big|_{ \underline{a}^s}^{\mathring{a}^s},
\big(\phi^{\tau}(\bm{x}^{\tau})\big|_{\underline{a}^{\tau}}^{\mathring{z}^{\tau}}\big)_{\tau \in M \backslash\{s\}},
\big(\phi^t(\bm{x}^t)\big|_{\underline{a}^t}^{z^t}\big)_{t \in M}\Big)\notag\\
&~ + \sum_{M\subseteq \mathcal{M}(\underline{a}, \,(a^s,\, z^{-s})): \, s \notin M}
(-1)^{|M|}\mathscr{C}\Big(
\phi^s(a^s, x_{-i}^s)\big|_{\underline{a}^s}^{b^s},
\big(\phi^{\tau}(\bm{x}^{\tau})\big|_{\underline{a}^{\tau}}^{\mathring{z}^{\tau}}\big)_{\tau \in M},
\big(\phi^t(\bm{x}^t)\big|_{\underline{a}^t}^{z^t}\big)_{t \in M\cup\{s\}}\Big).\label{eqn:middle2}~~~~~
\end{align} 
Analogous to Eqn.~(\ref{eqn:middle2}), we have 
\begin{align}
&~\bm{\omega}[(a^s, z^{-s})]+ \bm{\omega}[(b^s, z^{-s})]\notag\\
=&~~~~\sum_{M\subseteq \mathcal{M}(\underline{a}, \,(a^s,\, z^{-s})):\, s \in M}
(-1)^{|M|}\mathscr{C}\Big(
\phi^s(b^s, x_{-i}^s)\big|_{ \underline{a}^s}^{\mathring{a}^s},
\big(\phi^{\tau}(\bm{x}^{\tau})\big|_{\underline{a}^{\tau}}^{\mathring{z}^{\tau}}\big)_{\tau \in M\backslash\{s\}},
\big(\phi^t(\bm{x}^t)\big|_{\underline{a}^t}^{z^t}\big)_{t \in M}\Big) \notag\\
&~ + \sum_{M\subseteq \mathcal{M}(\underline{a}, \,(a^s,\, z^{-s})): \, s \notin M}
(-1)^{|M|}\mathscr{C}\Big(
\phi^s(b^s, x_{-i}^s)\big|_{\underline{a}^s}^{b^s},
\big(\phi^{\tau}(\bm{x}^{\tau})\big|_{\underline{a}^{\tau}}^{\mathring{z}^{\tau}}\big)_{\tau \in M},
\big(\phi^t(\bm{x}^t)\big|_{\underline{a}^t}^{z^t}\big)_{t \in M\cup\{s\}}\Big). \label{eqn:middle22}
\end{align}
Furthermore, since $\phi^s(a^s, x_{-i}^s)\big|_{ \underline{a}^s}^{\mathring{a}^s}=\phi^s(b^s, x_{-i}^s)\big|_{ \underline{a}^s}^{\mathring{a}^s}$ and
$\phi^s(a^s, x_{-i}^s)\big|_{ \underline{a}^s}^{b^s}=\phi^s(b^s, x_{-i}^s)\big|_{ \underline{a}^s}^{b^s}$ by condition (i) of Lemma \ref{lem:neighbor}, Eqn.~(\ref{eqn:middle2}) equals to Eqn.~(\ref{eqn:middle22}),
which implies $\bm{\lambda}[(a^s, z^{-s})]+ \bm{\lambda}[(b^s, z^{-s})]=\bm{\omega}[(a^s, z^{-s})]+ \bm{\omega}[(b^s, z^{-s})]$.
This completes the verification of the claim.\medskip

\noindent
\textsc{Claim 3}: Given $z^{-s} \in A^{-s}$, we have
$\bm{\lambda}[(a^s, z^{-s})] \geq \bm{\omega}[(a^s, z^{-s})]$.\medskip

It is clear that $s \in \mathcal{M}(\underline{a}, (b^s, z^{-s}))$.
We first construct two vectors below:
\begin{align*}
\beta = &~\Big(\phi^s(a^s, x_{-i}^s)\big|_{\underline{a}^s}^{a^s}, 
\big(\phi^{\tau}(\bm{x}^{\tau})\big|_{\underline{a}^{\tau}}^{z^{\tau}}\big)_{\tau \in \mathcal{M}(\underline{a},\, (b^s,\, z^{-s}))\backslash\{s\}}, 
\big(\phi^t(\bm{x}^t)\big|_{\underline{a}^t}^{z^t}\big)_{t \notin \mathcal{M}(\underline{a}, \, (b^s,\, z^{-s}))}\Big) \in \Upsilon(\bm{x}) \subseteq \Upsilon(\bm{x},\bm{x}') ~\textrm{and}\\
\alpha =&~ \Big(\phi^s(b^s, x_{-i}^s)\big|_{\underline{a}^s}^{a^s}, \big(\phi^{\tau}(\bm{x}^{\tau})\big|_{\underline{a}^{\tau}}^{\mathring{z}^{\tau}}\big)_{\tau \in \mathcal{M}(\underline{a},\, (b^s,\, z^{-s}))\backslash\{s\}}, 
\big(\phi^t(\bm{x}^t)\big|_{\underline{a}^t}^{z^t}\big)_{t \notin \mathcal{M}(\underline{a}, \, (b^s,\, z^{-s}))}\Big) \in \Upsilon(\bm{x}') \subseteq \Upsilon(\bm{x},\bm{x}').
\end{align*}
Clearly,
$\alpha^s \leq \beta^s$ by condition (ii) of Lemma \ref{lem:neighbor}, and
$\alpha^{\tau}\leq \beta^{\tau}$ for all $\tau \in \mathcal{M}\big(\underline{a},(b^s, z^{-s})\big)\backslash\{s\}$.
Thus, we have $\alpha \leq \beta$, $\mathcal{M}\big(\underline{a}, (b^s, z^{-s})\big) \supseteq \mathcal{M}(\alpha, \beta)$ and  
$\big[\mathcal{M}\big(\underline{a}, (b^s, z^{-s})\big) = \mathcal{M}(\alpha, \beta)\big] \Rightarrow [s \in \mathcal{M}(\alpha, \beta)~\textrm{and}~\alpha < \beta]$.
There are two cases to consider: $\underline{a}^s=a^s$ and $\underline{a}^s <^s a^s$.

First, let $\underline{a}^s=a^s$.
Thus, $s \notin \mathcal{M}\big(\underline{a}, (a^s, z^{-s})\big)$ and 
$\mathcal{M}\big(\underline{a}, (b^s, z^{-s})\big) = \mathcal{M}\big(\underline{a}, (a^s, z^{-s})\big)\cup \{s\}$.
Then, we by Eqn.~(\ref{eqn:construction} calculate
\begin{align*}
&~ \bm{\lambda}[(a^s, z^{-s})]- \bm{\omega}[(a^s, z^{-s})]\\
=&~~~~ \sum_{M\subseteq \mathcal{M}(\underline{a}, \,(a^s,\, z^{-s}))}
(-1)^{|M|}\mathscr{C}\Big(
\phi^s(a^s, x_{-i}^s)\big|_{\underline{a}^s}^{a^s}, 
\big(\phi^{\tau}(\bm{x}^{\tau})\big|_{\underline{a}^{\tau}}^{\mathring{z}^{\tau}}\big)_{\tau \in M}, \big(\phi^t(\bm{x}^t)\big|_{\underline{a}^t}^{z^t}\big)_{t \notin M\cup\{s\}}\Big) \\
&~ - \sum_{M\subseteq \mathcal{M}(\underline{a}, \,(a^s,\, z^{-s}))}
(-1)^{|M|}\mathscr{C}\Big(
\phi^s(b^s, x_{-i}^s)\big|_{\underline{a}^s}^{a^s},
\big(\phi^{\tau}(\bm{x}^{\tau})\big|_{\underline{a}^{\tau}}^{\mathring{z}^{\tau}}\big)_{\tau \in M}, \big(\phi^t(\bm{x}^t)\big|_{\underline{a}^t}^{z^t}\big)_{t \notin M\cup\{s\}}\Big) \\
=&~~~~ \sum_{M\subseteq \mathcal{M}(\underline{a}, \,(b^s,\, z^{-s})):\, s \notin M}
(-1)^{|M|}\mathscr{C}\Big(
\phi^s(a^s, x_{-i}^s)\big|_{\underline{a}^s}^{a^s}, 
\big(\phi^{\tau}(\bm{x}^{\tau})\big|_{\underline{a}^{\tau}}^{\mathring{z}^{\tau}}\big)_{\tau \in M}, \big(\phi^t(\bm{x}^t)\big|_{\underline{a}^t}^{z^t}\big)_{t \notin M\cup\{s\}}\Big)\\
&~ + \sum_{M\subseteq \mathcal{M}(\underline{a}, \,(b^s,\, z^{-s})): \, s \in M}
(-1)^{|M|}\mathscr{C}\Big(
\phi^s(b^s, x_{-i}^s)\big|_{\underline{a}^s}^{a^s}, 
\big(\phi^{\tau}(\bm{x}^{\tau})\big|_{\underline{a}^{\tau}}^{\mathring{z}^{\tau}}\big)_{\tau \in M\backslash\{s\}}, \big(\phi^t(\bm{x}^t)\big|_{\underline{a}^t}^{z^t}\big)_{t \notin M}\Big)\\
=&~ \sum_{M \subseteq \mathcal{M}(\underline{a},\,(b^s,\, z^{-s}))}(-1)^{|M|}\mathscr{C}(\alpha \mathrel{M} \beta)\\
\geq &~ 0.\quad 
\footnotesize{\textrm{by Fact \ref{fact:superset} if 
$\mathcal{M}\big(\underline{a}, (b^s, z^{-s})\big) \supset \mathcal{M}(\alpha, \beta)$,
and by neighbor-$m$-monotonicity if 
$\mathcal{M}(\underline{a}, (b^s, z^{-s})) =\mathcal{M}(\alpha, \beta)$}}
\end{align*}

Next, let $\underline{a}^s <^s a^s$.
Thus, $s \in \mathcal{M}\big(\underline{a}, (a^s, z^{-s})\big)=\mathcal{M}\big(\underline{a}, (b^s, z^{-s})\big)$ and $\underline{a}^s \leq^s \mathring{a}^s <^s a^s < b^s$.
Then, we by Eqn.~(\ref{eqn:construction}) calculate
\begin{align*}
&~ \bm{\lambda}[(a^s, z^{-s})]- \bm{\omega}[(a^s, z^{-s})]\\
=&~ ~~~~\Bigg[~\sum_{M\subseteq \mathcal{M}(\underline{a}, \,(a^s,\, z^{-s})):\, s\notin M}
(-1)^{|M|}\mathscr{C}\Big(
\phi^s(a^s, x_{-i}^s)\big|_{\underline{a}^s}^{a^s}, 
\big(\phi^{\tau}(\bm{x}^{\tau})\big|_{\underline{a}^{\tau}}^{\mathring{z}^{\tau}}\big)_{\tau \in M}, 
\big(\phi^t(\bm{x}^t)\big|_{\underline{a}^t}^{z^t}\big)_{t \notin M\cup\{s\}}\Big)\\
&~~~~~~+ \sum_{M\subseteq \mathcal{M}(\underline{a}, \,(a^s,\, z^{-s})):\, s\in M}
(-1)^{|M|}\mathscr{C}\Big(
\phi^s(a^s, x_{-i}^s)\big|_{\underline{a}^s}^{\mathring{a}^s}, 
\big(\phi^{\tau}(\bm{x}^{\tau})\big|_{\underline{a}^{\tau}}^{\mathring{z}^{\tau}}\big)_{\tau \in M\backslash\{s\}}, \big(\phi^t(\bm{x}^t)\big|_{\underline{a}^t}^{z^t}\big)_{t \notin M}\Big)\Bigg]~~~~~~~~\\
&~ - \Bigg[~ \sum_{M\subseteq \mathcal{M}(\underline{a}, \,(a^s,\, z^{-s})):\, s\notin M}
(-1)^{|M|}\mathscr{C}\Big(
\phi^s(b^s, x_{-i}^s)\big|_{\underline{a}^s}^{a^s},
\big(\phi^{\tau}(\bm{x}^{\tau})\big|_{\underline{a}^{\tau}}^{\mathring{z}^{\tau}}\big)_{\tau \in M}, \big(\phi^t(\bm{x}^t)\big|_{\underline{a}^t}^{z^t}\big)_{t \notin M\cup\{s\}}\Big)\\
&~ ~~~~~ + \sum_{M\subseteq \mathcal{M}(\underline{a}, \,(a^s,\, z^{-s})): \, s \in M}
(-1)^{|M|}\mathscr{C}\Big(
\phi^s(b^s, x_{-i}^s)\big|_{\underline{a}^s}^{\mathring{a}^s},
\big(\phi^{\tau}(\bm{x}^{\tau})\big|_{\underline{a}^{\tau}}^{\mathring{z}^{\tau}}\big)_{\tau \in M\backslash\{s\}}, \big(\phi^t(\bm{x}^t)\big|_{\underline{a}^t}^{z^t}\big)_{t \notin M}\Big)\Bigg]~~~~~~~~ 
\end{align*}
\begin{align*}
=&~~~~\sum_{M\subseteq \mathcal{M}(\underline{a}, \,(a^s,\, z^{-s})):\, s\notin M}
(-1)^{|M|}\mathscr{C}\Big(
\phi^s(a^s, x_{-i}^s)\big|_{\underline{a}^s}^{a^s}, 
\big(\phi^{\tau}(\bm{x}^{\tau})\big|_{\underline{a}^{\tau}}^{\mathring{z}^{\tau}}\big)_{\tau \in M}, \big(\phi^t(\bm{x}^t)\big|_{\underline{a}^t}^{z^t}\big)_{t \notin M\cup\{s\}}\Big)\\
&~-\sum_{M\subseteq \mathcal{M}(\underline{a}, \,(a^s,\, z^{-s})):\, s\notin M}
(-1)^{|M|}\mathscr{C}\Big(
\phi^s(b^s, x_{-i}^s)\big|_{\underline{a}^s}^{a^s},
\big(\phi^{\tau}(\bm{x}^{\tau})\big|_{\underline{a}^{\tau}}^{\mathring{z}^{\tau}}\big)_{\tau \in M}, \big(\phi^t(\bm{x}^t)\big|_{\underline{a}^t}^{z^t}\big)_{t \notin M\cup\{s\}}\Big)  ~~\begin{array}{l}
\footnotesize{\textrm{by condition (i)}}\\[-0.5em]
\footnotesize{\textrm{of Lemma \ref{lem:neighbor}}}
\end{array} \\
=&~~~~~\sum_{M\subseteq \mathcal{M}(\underline{a}, \,(b^s,\, z^{-s})):\, s\notin M}
(-1)^{|M|}\mathscr{C}\Big(
\phi^s(a^s, x_{-i}^s)\big|_{\underline{a}^s}^{a^s}, 
\big(\phi^{\tau}(\bm{x}^{\tau})\big|_{\underline{a}^{\tau}}^{\mathring{z}^{\tau}}\big)_{\tau \in M}, \big(\phi^t(\bm{x}^t)\big|_{\underline{a}^t}^{z^t}\big)_{t \notin M\cup\{s\}}\Big)\\
&~+\sum_{M\subseteq \mathcal{M}(\underline{a}, \,(b^s,\, z^{-s})):\, s\in M}
(-1)^{|M|}\mathscr{C}\Big(
\phi^s(b^s, x_{-i}^s)\big|_{\underline{a}^s}^{a^s},\big(\phi^{\tau}(\bm{x}^{\tau})\big|_{\underline{a}^{\tau}}^{\mathring{z}^{\tau}}\big)_{\tau \in M\backslash\{s\}}, \big(\phi^t(\bm{x}^t)\big|_{\underline{a}^t}^{z^t}\big)_{t \notin M}\Big)\\
=&~ \sum_{M \subseteq \mathcal{M}(\underline{a},\, (b^s,\, z^{-s}))}
(-1)^{|M|}\mathscr{C}(\alpha \mathrel{M} \beta)\\
\geq &~ 0
\quad 
\footnotesize{\textrm{by Fact \ref{fact:superset} if 
$\mathcal{M}\big(\underline{a}, (b^s, z^{-s})\big) \supset \mathcal{M}(\alpha, \beta)$,
and by neighbor-$m$-monotonicity if 
$\mathcal{M}(\underline{a}, (b^s, z^{-s})) =\mathcal{M}(\alpha, \beta)$.}}
\end{align*}
This proves the claim, and hence completes the verification of the Lemma.
\end{proof}

Now, we are ready to prove the Lemma.
Given $i \in N$, distinct $P_i, P_i' \in \mathbb{D}_<$ and $P_{-i} \in \mathbb{D}_<^{n-1}$,
we show $\varphi(P_i, P_{-i}) \mathrel{[P_i]^{\textrm{sd}}}\varphi(P_i', P_{-i})$.
Let $r_1(P_i) \coloneqq x$ and $r_1(P_i) \coloneqq y$ for notational convenience.
If $x = y$, we have
$\varphi(P_i, P_{-i}) = \varphi(P_i', P_{-i})$ by construction, as required.
Henceforth, let $x \neq y$, which implies $\mathcal{M}(x,y) \neq \emptyset$. 
Note that on the grid $<$, there exists a sequence of non-repeated alternatives $\{x_1, \dots, x_q\} \subseteq \langle x, y\rangle$ satisfying the following two conditions: (i) $x_1 = x$ and $x_q = y$, and
(ii) for each $k \in \{1, \dots, q-1\}$, $\mathcal{M}(x_k,x_{k+1}) = \{s\}$ for some $s \in \mathcal{M}(x,y)$, and 
$x_k^s$ and $x_{k+1}^s$ are neighbors on $<^s$ such that either $x^s \leq^s x_k^s <^s x_{k+1}^s \leq^s y^s$
or $y^s \leq^s x_{k+1}^s <^s x_k^s \leq^s x^s$.
For each $k \in \{1, \dots, q\}$, we have a preference $P_i^{(k)} \in \mathbb{D}_<$ such that $r_1(P_i^{(k)}) = x_k$.
Assume w.l.o.g.~that $P_i^{(1)} = P_i$ and $P_i^{(q)} = P_i'$.
By transitivity of the first-order stochastic dominance,
to show $\varphi(P_i, P_{-i}) \mathrel{[P_i]^{\textrm{sd}}} \varphi(P_i', P_{-i})$,
it suffices to show $\varphi(P_i^{(k)}, P_{-i}) \mathrel{[P_i]^{\textrm{sd}}} \varphi(P_i^{(k+1)}, P_{-i})$
for all $k \in \{ 1, \dots, q-1\}$.

Given $k \in \{ 1, \dots, q-1\}$,
for notational convenience, let 
$\mathcal{M}(x_k, x_{k+1}) \coloneqq \{s\}$ for some $s \in \mathcal{M}(x, y)$,
$\varphi(P_i^{(k)}, P_{-i}) \coloneqq \bm{\lambda}$ and
$\varphi(P_i^{(k+1)}, P_{-i}) \coloneqq \bm{\omega}$.
We show $\bm{\lambda} \mathrel{[P_i]^{\textrm{sd}}} \bm{\omega}$.
Recall that $x_k^s$ and $x_{k+1}^s$ are neighbors on $<^s$, and
$r_1(P_i^{(k)})^{-s} = r_1(P_i^{(k+1)})^{-s}$.
Since either $x^s \leq^s x_k^s <^s x_{k+1}^s \leq^s y^s$ or $y^s \leq^s x_{k+1}^s <^s x_k^s \leq^s x^s$ hold,
we know $x_k^s \in \langle x^s, x_{k+1}^s\rangle = \big\langle r_1(P_i)^s, x_{k+1}^s\big\rangle$
which by multidimensional single-peakedness implies 
$(x_k^s, z^{-s}) \mathrel{P_i} (x_{k+1}^s, z^{-s})$ for all $z^{-s} \in A^{-s}$.
To show $\bm{\lambda}\mathrel{[P_i]^{\textrm{sd}}} \bm{\omega}$,
it is equivalent to show that for any utility function $u_i: A \rightarrow \mathbb{R}$ that represents $P_i$
(\textit{i.e.}, $[a \mathrel{P_i} b] \Leftrightarrow [u_i(a)> u_i(b)]$ for all $a,b \in A$),
we have $\sum\nolimits_{z \in A} \bm{\lambda}[z]u_i(z) \geq \sum\nolimits_{z \in A} \bm{\omega}[z]u_i(z)$.
Hence,  we fix an arbitrary utility function $u_i: A \rightarrow \mathbb{R}$ that represents $P_i$, and calculate
\begin{align*}
&~\sum_{z \in A} \bm{\lambda}[z]u_i(z) - \sum_{z \in A} \bm{\omega}[z]u_i(z)\\
=&~~~\,\,\left[\sum_{z^{-s} \in A^{-s}}\Big[\bm{\lambda}[(x_k^s, z^{-s})]u_i\big((x_k^s,z^{-s})\big)+ \bm{\lambda}[(x_{k+1}^s, z^{-s})]u_i\big((x_{k+1}^s,z^{-s})\big)\Big]
+ \sum_{z \in A:~z^s \notin \{x_k^s, \, x_{k+1}^s\}}\bm{\lambda}[z]u_i(z) 
\right]\\
&~ -\left[\sum_{z^{-s} \in A^{-s}}\Big[\bm{\omega}[(x_k^s, z^{-s})]u_i\big((x_k^s,z^{-s})\big)+ \bm{\omega}[(x_{k+1}^s, z^{-s})]u_i\big((x_{k+1}^s,z^{-s})\big)\Big]
+ \sum_{z \in A:~z^s \notin \{x_k^s, \, x_{k+1}^s\}}\bm{\omega}[z]u_i(z) 
\right]\\
= &~ \sum_{z^{-s} \in A^{-s}}
\Big[\bm{\lambda}[(x_k^s, z^{-s})]-\bm{\omega}[(x_{k+1}^s, z^{-s})]\Big]\Big[u_i\big((x_k^s,z^{-s})\big)-u_i\big((x_{k+1}^s,z^{-s})\big)\Big]~~
\begin{array}{l}
\footnotesize{\textrm{by statements (i) and (ii)}}\\[-0.4em]
\footnotesize{\textrm{of Lemma \ref{lem:neighbor2}}}
\end{array}\\
\geq &~ 0 \quad \textrm{by statement (iii) of Lemma \ref{lem:neighbor2} and $(x_k^s,z^{-s})\mathrel{P_i}(x_{k+1}^s, z^{-s})$ for all $z^{-s} \in A^{-s}$, as required.}
\end{align*} 
This proves the Lemma.

\section{Proof of the Theorem}\label{app:msp}

We first show the sufficiency part of the Theorem. 
Let RSCF $\varphi: \mathbb{D}_<^n \rightarrow \Delta(A)$ be a voting via a copula, 
where the marginal voting schemes are $\phi^1, \dots, \phi^m$, and the copula w.r.t.~$\phi^1, \dots, \phi^m$ is $\mathscr{C}: [0,1]^m \rightarrow [0,1]$.
Moreover, for each $s \in \mathcal{M}$, let $\phi^s$ be strategy-proof on the marginal single-peaked domain $\mathbb{D}_{<^s}$.
Immediately, 
$\varphi$ is unanimous and strategy-proof by Proposition \ref{prop:strategy-proofness}. We last show invariance of $\varphi$.
Given $P \coloneqq (P_1, \dots, P_n)\in \mathbb{D}_<^n$, $P' \coloneqq (P_1', \dots, P_n') \in \mathbb{D}_<^n$ and $a, b \in A$, let
$\bm{\lambda} \coloneqq \varphi(P)$,
$\bm{\lambda}' \coloneqq \varphi(P')$, $r_1(P_i) \coloneqq x_i$ and $r_1(P_i') \coloneqq x_i'$ for each $i \in N$.
Given $\bm{\lambda}^s\big|_{\underline{a}^s}^{a^s} = \bm{\lambda}^{\prime\,s}\big|_{\underline{a}^s}^{b^s}$ for all $s \in \mathcal{M}$,
we show $\bm{\lambda}\big|_{\underline{a}}^{a} = \bm{\lambda}'\big|_{\underline{a}}^{b}$.
For each $s \in \mathcal{M}$,
we first notice
\begin{align*}
\phi^s(x_1^s, \dots,x_n^s)\big|_{\underline{a}^s}^{a^s}
= &~ \mathscr{C}\big(\phi^s(x_1^s, \dots,x_n^s)\big|_{\underline{a}^s}^{a^s}, ~1, \dots, 1\big) \quad \textrm{by groundedness}\\
= &~ \mathscr{C}\big(\phi^s(x_1^s, \dots,x_n^s)\big|_{\underline{a}^s}^{a^s}, ~ \big(\phi^t(x_1^t, \dots,x_n^t)\big|_{\underline{a}^t}^{\overline{a}^{\,t}}\big)_{t\neq s}\big) \\
= &~ \varphi(P_1, \dots, P_n)\big|_{\underline{a}}^{(a^s, \, \overline{a}^{\,-s})} \quad \textrm{by Eqn.~(\ref{eqn:construction})}\\
= &~ \sum_{z^s \in \langle \underline{a}^s,\, a^s\rangle}\sum_{z^{-s} \in A^{-s}}\bm{\lambda}[(z^s, z^{-s})]\quad \textrm{by definition}\\
= &~ \bm{\lambda}^s\big|_{\underline{a}^s}^{a^s}\\
= &~ \bm{\lambda}^{\prime\,s}\big|_{\underline{a}^s}^{b^s}\\
= &~ \phi^s(x_1^{\prime\,s}, \dots,x_n^{\prime\, s})\big|_{\underline{a}^s}^{b^s} \quad \textrm{by analogy.} 
\end{align*}
Immediately, we by Lemma \ref{lem:cumulation} have
$\bm{\lambda}\big|_{\underline{a}}^{a} = \mathscr{C}\big(\phi^1(x_1^1, \dots,x_n^1)\big|_{\underline{a}^1}^{a^1}, \dots, \phi^m(x_1^m, \dots,x_n^m)\big|_{\underline{a}^m}^{a^m}\big)
=  \mathscr{C}\big(\phi^1(x_1^{\prime\,1}, \dots,x_n^{\prime\,1})\big|_{\underline{a}^1}^{b^1}, \dots, \phi^m(x_1^{\prime\,m}, \dots,x_n^{\prime\, m})\big|_{\underline{a}^m}^{b^m}\big)
=  \bm{\lambda}'\big|_{\underline{a}}^{b}$, as required.
This completes the verification of the sufficiency part.

Henceforth, we turn to the verification of the necessity part.
Let $\varphi: \mathbb{D}_<^n \rightarrow \Delta(A)$ be a unanimous, invariant and strategy-proof RSCF.
Immediately, $\varphi$ satisfies the tops-only property by Proposition 2 of \citet{CZ2018}.
Then, 
we can induce a voting scheme $\phi: A^n \rightarrow \Delta(A)$:
for all $(x_1, \dots, x_n) \in A^n$ and $(P_1, \dots, P_n) \in \mathbb{D}_<^n$,
$\big[r_1(P_i) = x_i~\textrm{for all}~i \in N\big] \Rightarrow
\big[\phi(x_1, \dots, x_n) = \varphi(P_1, \dots, P_n)\big]$.
The proof consists of three steps.
First, we reveal two important properties of $\phi$ which will be repeatedly applied afterwards (see Lemmas \ref{lem:neighbordominance} and \ref{lem:extremeequivalence}).
Second, we elicit a marginal voting scheme $\phi^s: [A^s]^n \rightarrow \Delta(A^s)$ for each $s \in \mathcal{M}$ and show that it is strategy-proof on the marginal single-peaked domain $\mathbb{D}_{<^s}$ (see Lemmas \ref{lem:marginal} and \ref{lem:PFBR}).
Last, 
we construct a function $\mathscr{C}: [0,1]^m \rightarrow [0,1]$ according to $\phi$, and show that it is adopted to generate the lottery $\phi(\bm{x})$ at each voting profile $\bm{x} \in A^n$ according to Eqn.~(\ref{eqn:construction}) (see Lemma \ref{lem:representation1}), and satisfies groundedness and neighbor-$m$-monotonicity (see Lemmas \ref{lem:groundedness} and \ref{lem:neighbor-m-monotonicity}), which indicate that $\mathscr{C}$ is a copula w.r.t.~$\phi^1, \dots, \phi^m$, and $\varphi$ is a voting via a copula.

\begin{lemma}\label{lem:neighbordominance}
Given neighbor voting profiles $\bm{x} \coloneqq \big((x_i^s, x_i^{-s}), x_{-i}\big) \in A^n$ and $\bm{x}' \coloneqq \big((x_i^{s\,\prime}, x_i^{-s}), x_{-i}\big) \in A^n$, 
where $x_i^s \neq x_i^{s\,\prime}$, let $\bm{\lambda} \coloneqq \phi(\bm{x})$ and
$\bm{\lambda}' \coloneqq \phi(\bm{x}')$.
We have the following three statements:
  \begin{itemize}
  \item[\rm (i)] $\bm{\lambda}[z] = \bm{\lambda}'[z]$ for all $z \in A$ with $z^s \notin \{x_i^s,x_i^{s\,\prime}\}$, 
      
  \item[\rm (ii)] $\bm{\lambda}[(x_i^s, z^{-s})]+ \bm{\lambda}[(x_i^{s\, \prime}, z^{-s})]
  =\bm{\lambda}'[(x_i^s, z^{-s})]+ \bm{\lambda}'[(x_i^{s\, \prime}, z^{-s})]$ for all $z^{-s} \in A^{-s}$, and 
      
  \item[\rm (iii)] $\bm{\lambda}[(x_i^s, z^{-s})] \geq \bm{\lambda}'[(x_i^{s\, \prime}, z^{-s})]$
  for all $z^{-s} \in A^{-s}$.
  \end{itemize}
\end{lemma}

\begin{proof}
First, for each $j \in N\backslash \{i\}$, we fix a preference $P_j \in \mathbb{D}_<$ such that $r_1(P_j) = x_j$.
Second, 
since $x_i^s$ and $x_i^{s\, \prime}$ are neighbors on $<^s$,
according to $(x_i^s, x_i^{-s})$ and $(x_i^{s\,\prime}, x_i^{-s})$, 
we by multidimensional single-peakedness have two preferences $P_i\in \mathbb{D}_<$ with $r_1(P_i) = (x_i^s, x^{-s})$ and $P_i' \in \mathbb{D}_<$ with $r_1(P_i') = (x_i^{s\,\prime}, x^{-s})$ such that $[a\mathrel{P_i}b~\textrm{and}~b \mathrel{P_i'} a] \Leftrightarrow [a^s = x_i^s, b^s = x_i^{s\, \prime}~\textrm{and}~a^{-s} = b^{-s}]$.
More explicitly, this implies
(i) $r_1(P_i) =r_2(P_i') = (x_i^s, x_i^{-s})$ and $r_1(P_i')=r_2(P_i) = (x_i^{s\,\prime}, x_i^{-s})$,
(ii) for each $z^{-s} \in A^{-s}$,
there exists $k \in \{1, \dots, |A|-1\}$ such that $r_k(P_i) = r_{k+1}(P_i') = (x_i^s, z^{-s})$ and
$r_k(P_i') = r_{k+1}(P_i) = (x_i^{s\,\prime}, z^{-s})$, and 
(iii) for each $z \in A$ with $z^s \notin \{x_i^s, x_i^{s\,\prime}\}$, there exists $k \in \{3, \dots, |A|\}$ such that $r_k(P_i) = r_k(P_i') = z$.
Immediately, we have $\bm{\lambda}=\phi(\bm{x}) = \varphi(P_i, P_{-i})$ and $\bm{\lambda}'=\phi(\bm{x}') = \varphi(P_i', P_{-i})$, which by strategy-proofness imply $\bm{\lambda} \mathrel{[P_i]^{\textrm{sd}}} \bm{\lambda}'$ and $\bm{\lambda}' \mathrel{[P_i']^{\textrm{sd}}} \bm{\lambda}$.
This following the relation between $P_i$ and $P_i'$ further imply the three statements of the Lemma.
\end{proof}

Given $i \in N$, $x_i \in A$ and $a \in A$,
let $\textrm{Ex}(x_i, a) \coloneqq \big((\underline{a}^s)_{s \in \mathcal{M}:~ x_i^s \leq^s a^s}, (\overline{a}^t)_{t \in \mathcal{M}:~ a^t <^t x_i^t}\big)$ denote an expansion of $x_i$ according to $a$, 
where for each $s \in \mathcal{M}$,
if $x_i^s$ is to the left of $a^s$, it is switched to the left extreme $\underline{a}^s$, and otherwise switched to the right extreme $\overline{a}^s$.
Given a voting profile $\bm{x} \coloneqq (x_1, \dots, x_n) \in A^n$ and $a \in A$,
let $\textrm{Ex}(\bm{x}, a) \coloneqq \big(\textrm{Ex}(x_1, a), \dots, \textrm{Ex}(x_n, a)\big)$.

\begin{lemma}\label{lem:extremeequivalence}
Given $\bm{x} \coloneqq (x_1, \dots, x_n)\in A^n$ and $a \in A$, 
we have $\phi(\bm{x})\big|_{\underline{a}}^{a} = \phi\big(\emph{Ex}(\bm{x}, a)\big)\big|_{\underline{a}}^{a}$.
\end{lemma}

\begin{proof}
Let $\textrm{Ex}(\bm{x},a) \coloneqq (z_1, \dots, z_n)$ for notational convenience.
We assume w.l.o.g.~that $x_i \neq z_i$ for all $i\in \{1, \dots, \ell\}$ and
$x_j = z_j$ for all $j \in \{\ell+1, \dots, n\}$.
For each integer $k \in \{0,1, \dots, \ell\}$, let $\bm{z}^{(k)} \coloneqq (z_1, \dots, z_k, x_{k+1}, \dots, x_{\ell}, \dots, x_n)$.
Clearly, $\bm{z}^{(0)} = \bm{x}$ and $\bm{z}^{(\ell)} = \textrm{Ex}(\bm{x},a)$.
Thus, to show $\phi(\bm{x})\big|_{\underline{a}}^{a} 
= \phi\big(\textrm{Ex}(\bm{x}, a)\big)\big|_{\underline{a}}^{a}$,
it suffices to show $\phi\big(\bm{z}^{(i-1)}\big)\big|_{\underline{a}}^{a} = \phi\big(\bm{z}^{(i)}\big)\big|_{\underline{a}}^{a}$
for all $i \in \{1, \dots, \ell\}$.
Given $i \in \{1, \dots, \ell\}$,  
notice that $\bm{z}^{(i-1)} $ and $\bm{z}^{(i)} $ differ exactly on voter $i$'s alternatives.
On the grid $<$, we have a sequence of non-repeated alternatives $\{y_1, \dots, y_q\} \subseteq \langle x_i, z_i\rangle$
such that (i) $y_1 = x_i$ and $y_q = z_i$, and
(ii) for each $k \in \{1, \dots, q-1\}$,
$\mathcal{M}(y_k, y_{k+1}) = \{t\}$ for some $t \in \mathcal{M}(x_i,z_i)$, and 
$y_k^t$ and $y_{k+1}^t$ are neighbors on $<^t$ such that 
$x_i^t \leq^t y_k^t <^t y_{k+1}^t \leq^t z_i^t$ or
$z_i^t \leq^t y_{k+1}^t <^t y_k^t \leq^t x_i^t$.
Then, let $\bm{z}^{(i-1, \,k)} \coloneqq (z_1, \dots, z_{i-1}, y_k, x_{i+1}, \dots, x_{\ell}, \dots, x_n)$ for each $k = 1, \dots, q$.
Clearly, $\bm{z}^{(i-1,\, 1)} = \bm{z}^{(i-1)}$ and $\bm{z}^{(i-1,\, q)} =\bm{z}^{(i)}$.
Thus, to show $\phi(\bm{z}^{(i-1)})\big|_{\underline{a}}^{a} = \phi(\bm{z}^{(i)})\big|_{\underline{a}}^{a}$,
it suffices to show $\phi\big(\bm{z}^{(i-1,\, k)}\big)\big|_{\underline{a}}^{a} = \phi\big(\bm{z}^{(i-1, \, k+1)}\big)\big|_{\underline{a}}^{a}$ for all $k \in \{1, \dots, q-1\}$.
Now, given $k \in \{1, \dots, q-1\}$, let $\mathcal{M}(y_k, y_{k+1}) \coloneqq \{t\}$, and
we have the neighbor voting profiles:
\begin{align*}
\bm{z}^{(i-1,\, k)} = &~ \big(z_1, \dots, z_{i-1}, (y_k^t, y_k^{-t}), x_{i+1}, \dots, x_{\ell}, \dots, x_n\big)~ \textrm{and}\\
\bm{z}^{(i-1,\, k+1)} = &~ \big(z_1, \dots, z_{i-1}, (y_{k+1}^t, y_k^{-t}), x_{i+1}, \dots, x_{\ell}, \dots, x_n\big).
\end{align*}
Recall by definition $z_i^t \in \{\underline{a}^t, \overline{a}^t \}$.
If $z_i^t = \overline{a}^t$, then $a^t <^t x_i^t \leq^t y_k^t <^t y_{k+1}^t \leq^t z_i^t$.
Then, we by statement (i) of Lemma \ref{lem:neighbordominance} have
\begin{align*}
\phi\big(\bm{z}^{(i-1,\, k)}\big)\big|_{\underline{a}}^{a}
= &~\sum_{b^{-t} \in \langle \underline{a}^{-t},\,a^{-t}\rangle}\left[\sum_{b^t \in \langle \underline{a}^t, \, a^t\rangle}~\phi\big(\bm{z}^{(i-1,\, k)}\big)[(b^t,b^{-t})]\right]\\
= &~\sum_{b^{-t} \in \langle \underline{a}^{-t},\,a^{-t}\rangle}\left[\sum_{b^t \in \langle \underline{a}^t, \, a^t\rangle}\phi\big(\bm{z}^{(i-1,\, k+1)}\big)[(b^t,b^{-t})]\right]
= \phi\big(\bm{z}^{(i-1,\, k+1)}\big)\big|_{\underline{a}}^{a},\quad \textrm{as required.}
\end{align*}
If $z_i^t = \underline{a}^t$, 
then $z_i^t \leq^t y_{k+1}^t<^t y_k^t \leq^t x_i^t \leq^t a^t$. 
Then, we by statements (i) and (ii) of Lemma \ref{lem:neighbordominance} have
\begin{align*}
&~\phi\big(\bm{z}^{(i-1,\, k)}\big)\big|_{\underline{a}}^{a} \\
= &~ \sum_{b^{-t} \in \langle \underline{a}^{-t},\,
a^{-t}\rangle}\left[\sum_{b^t \in \langle \underline{a}^t, \, a^t\rangle:~ b^t \notin \{y_k^t,\, y_{k+1}^t\}}
\phi\big(\bm{z}^{(i-1,\, k)}\big)[(b^t, b^{-t})]\right]
+\sum_{b^{-t} \in \langle \underline{a}^{-t},\,a^{-t}\rangle}
\left[\sum_{b^t \in \{y_k^t,\, y_{k+1}^t\}}
\phi\big(\bm{z}^{(i-1,\, k)}\big)[(b^t, b^{-t})]\right]\\
= &~ \sum_{b^{-t} \in \langle \underline{a}^{-t},\,a^{-t}\rangle}
\left[\sum_{b^t \in \langle \underline{a}^t, \, a^t\rangle:~ b^t \notin \{y_k^t,\, y_{k+1}^t\}}
\phi\big(\bm{z}^{(i-1,\, k+1)}\big)[(b^t, b^{-t})]\right]
+\sum_{b^{-t} \in \langle \underline{a}^{-t},\,a^{-t}\rangle}\left[\sum_{b^t \in \{y_k^t,\, y_{k+1}^t\}}
\phi\big(\bm{z}^{(i-1,\, k+1)}\big)[(b^t, b^{-t})]\right]\\
=&~ \phi\big(\bm{z}^{(i-1,\, k+1)}\big)\big|_{\underline{a}}^{a}, \quad \textrm{as required.}
\end{align*}
This proves the Lemma, and completes the verification of Step 1.
\end{proof}

Since the RSCF $\varphi$ satisfies invariance,
$\phi$ by construction must satisfy the following condition:
for all $\bm{x}, \bm{x}' \in A^n$ and $a,b \in A$, given $\bm{\lambda} \coloneqq \phi(\bm{x})$ and
$\bm{\lambda}' \coloneqq \phi(\bm{x}')$,
$\left[\bm{\lambda}^s\big|_{\underline{a}^s}^{a^s} = \bm{\lambda}^{\prime\, s}\big|_{\underline{a}^s}^{b^s}~\textrm{for all}~s \in \mathcal{M}\right] \Rightarrow \left[\bm{\lambda}\big|_{\underline{a}}^{a} = \bm{\lambda}'\big|_{\underline{a}}^{b}\right]$,
which we simply call the invariance property of $\phi$.

\begin{lemma}\label{lem:marginal}
Given $\bm{x} \coloneqq (x_1, \dots, x_n)\in A^n$ and $\bm{x}' \coloneqq (x_1', \dots, x_n') \in A^n$, 
let $\bm{\lambda} \coloneqq \phi(\bm{x})$ and $\bm{\lambda}' \coloneqq \phi(\bm{x}')$.
Given $s \in \mathcal{M}$, 
if $x_i^s = x_i^{s\, \prime}$ for all $i \in N$, 
we have 
$\bm{\lambda}^s = \bm{\lambda}^{\prime\, s}$.
\end{lemma}

\begin{proof}
For notational convenience, we assume w.l.o.g.~that $x_i \neq x_i'$ for all $i \in \{ 1, \dots, \ell\}$ and
$x_j = x_j'$ for all $j \in  \{\ell+1, \dots, n\}$.
For each integer $k \in \{0,1, \dots, \ell\}$, let $\bm{x}^{(k)} \coloneqq (x_1', \dots, x_k', x_{k+1}, \dots, x_n)$ and $\bm{\lambda}_{(k)} \coloneqq \phi\big(\bm{x}^{(k)}\big)$.
Clearly, $\bm{x}^{(0)} = \bm{x}$, $\bm{x}^{(\ell)} = \bm{x}'$, $\bm{\lambda} = \bm{\lambda}_{(0)}$ and $\bm{\lambda}' = \bm{\lambda}_{(\ell)}$.
Thus, to show $\bm{\lambda}^s
= \bm{\lambda}^{\prime\,s}$,
it suffices to show $\bm{\lambda}_{(i-1)}^s = \bm{\lambda}_{(i)}^s$
for all $i \in \{1, \dots, \ell\}$.
Given $i \in \{1, \dots, \ell\}$,
notice that $\bm{x}^{(i-1)} $ and $\bm{x}^{(i)} $ differ exactly on voter $i$'s alternatives.
On the grid $<$, we have a sequence of non-repeated alternatives $\{y_1, \dots, y_q\} \subseteq \langle x_i, x_i'\rangle$
such that (i) $y_1 = x_i$ and $y_q = x_i'$, and
(ii) for each $k \in \{1, \dots, q-1\}$,
$\mathcal{M}(y_k, y_{k+1}) = \{t\}$ for some $t \in \mathcal{M}(x_i,x_i') \subseteq \mathcal{M}\backslash \{s\}$, and 
$y_k^t$ and $y_{k+1}^t$ are neighbors on $<^t$ such that 
$x_i^t \leq^t y_k^t <^t y_{k+1}^t \leq^t z_i^t$ or
$z_i^t \leq^t y_{k+1}^t <^t y_k^t \leq^t x_i^t$.
Then, let $\bm{x}^{(i-1, \,k)} \coloneqq (x_1', \dots, x_{i-1}', y_k, x_{i+1}, \dots, x_n)$ and
$\bm{\lambda}_{(i-1,\,k)} \coloneqq \phi\big(\bm{x}^{(i-1, \,k)}\big)$ for each $k = 1, \dots, q$.
Clearly, $\bm{x}^{(i-1,\, 1)} = \bm{x}^{(i-1)}$, $\bm{x}^{(i-1,\, q)} =\bm{x}^{(i)}$,
$\bm{\lambda}_{(i-1,\, 1)} = \bm{\lambda}_{(i-1)}$ and $\bm{\lambda}_{(i-1,\, q)} = \bm{\lambda}_{(i)}$.
Thus, to show $\bm{\lambda}_{(i-1)}^s = \bm{\lambda}_{(i)}^s$,
it suffices to show $\bm{\lambda}_{(i-1,\,k)}^s = \bm{\lambda}_{(i-1,\,k+1)}^s$ for all $k \in \{1, \dots, q-1\}$.
Now, given $k \in \{1, \dots, q-1\}$, let $\mathcal{M}(y_k, y_{k+1}) \coloneqq \{t\}$, and
we have the neighbor voting profiles:
\begin{align*}
\bm{x}^{(i-1,\, k)} = &~ \big(x_1', \dots, x_{i-1}', (y_k^t, y_k^{-t}), x_{i+1}, \dots, x_{\ell}, \dots, x_n\big)~ \textrm{and}\\
\bm{x}^{(i-1,\, k+1)} = &~ \big(x_1', \dots, x_{i-1}', (y_{k+1}^t, y_k^{-t}), x_{i+1}, \dots, x_{\ell}, \dots, x_n\big).
\end{align*}
Clearly, $t \neq s$.
Given $a^s \in A^s$,
by statements (i) and (ii) of Lemma \ref{lem:neighbordominance}, we calculate
\begin{align*}
&~\bm{\lambda}_{(i-1,\,k)}^s[a^s] \\
= &~ \sum_{a^{-s} \in A^{-s}}\phi\big(\bm{x}^{(i-1,\, k)}\big)[(a^s, a^{-s})]\\
= &~ \sum_{a^{-\{s,\,t\}} \in A^{-\{s,\,t\}}}\left[
\sum_{a^t \notin \{y_k^t,\, y_{k+1}^t\}}\phi\big(\bm{x}^{(i-1,\, k)}\big)\big[(a^s,a^{t}, a^{-\{s,\,t\}})\big]+
\sum_{a^t \in \{y_k^t,\, y_{k+1}^t\}}\phi\big(\bm{x}^{(i-1,\, k)}\big)\big[(a^s,a^{t}, a^{-\{s,\,t\}})\big]\right]\\
= &~ \sum_{a^{-\{s,\,t\}} \in A^{-\{s,\,t\}}}\left[
\sum_{a^t \notin \{y_k^t,\, y_{k+1}^t\}}\phi\big(\bm{x}^{(i-1,\, k+1)}\big)\big[(a^s,a^{t}, a^{-\{s,\,t\}})\big]+
\sum_{a^t \in \{y_k^t,\, y_{k+1}^t\}}\phi\big(\bm{x}^{(i-1,\, k+1)}\big)\big[(a^s,a^{t}, a^{-\{s,\,t\}})\big]\right]\\
= &~ \sum_{a^{-s} \in A^{-s}}\phi\big(\bm{x}^{(i-1,\, k+1)}\big)[(a^s, a^{-s})]\\
=&~\bm{\lambda}_{(i-1,\,k+1)}^s[a^s], \quad \textrm{as required.}
\end{align*}
This proves the Lemma.
\end{proof}

Now, by Lemma \ref{lem:marginal},
for each $s \in \mathcal{M}$,
we can construct a function $\phi^s: [A^s]^n \rightarrow \Delta(A^s)$ such that
for all $\bm{x}^s \in [A^s]^n$ and $\bm{z} \in A^n$ with 
$\bm{z}^s = \bm{x}^s$, given $\bm{\lambda} \coloneqq \phi(\bm{z})$,
$\phi^s(\bm{x}^s) = \bm{\lambda}^s$.

\begin{lemma}\label{lem:PFBR}
Given $s \in \mathcal{M}$, $\phi^s$ is a strategy-proof marginal voting scheme on the marginal single-peaked domain $\mathbb{D}_{<^s}$.
\end{lemma}

\begin{proof}
We first show that $\phi^s$ satisfies unanimity.
Given $a^s \in A^s$, we construct the marginal voting profile $\bm{a}^s = (a^s, \dots, a^s) \in [A^s]^n$ and show $\phi^s(\bm{a}^s)[a^s] = 1$.
Fixing arbitrary $a^{-s} \in A^{-s}$,
we assemble the alternative $a \coloneqq (a^s, a^{-s})$ and construct the voting profile $\bm{a} \coloneqq (a, \dots, a) \in A^n$.
Immediately, we know $\phi(\bm{a})[a] =1$ and $\phi(\bm{a})[x] =0$ for all $x \in A\backslash \{a\}$ by unanimity of $\varphi$ and the construction of $\phi$,
which implies $\phi^s(\bm{a}^s)[a^s] 
= \sum\nolimits_{x^{-s} \in A^{-s}}\phi(\bm{a})[(a^s, x^{-s})] = \phi(\bm{a})[a] = 1$, as required.
Thus, $\phi^s$ is a marginal voting scheme.

Next, we show strategy-proofness of $\phi^s$ on $\mathbb{D}_{<^s}$.
We first introduce the notion of adjacency between marginal preferences of $\mathbb{D}_{<^s}$.
Two marginal preferences $P_i^s$ and $P_i^{s\,\prime}$ are \textbf{adjacent} if there exist $a^s,b^s \in A^s$ such that 
$a^s=r_k(P_i^s) = r_{k+1}(P_i^{s\, \prime})$ and $b^s= r_k(P_i^{s\, \prime}) =r_{k+1}(P_i^s)$ for some $k \in \{1, \dots, |A|^s-1\}$, and
$r_v(P_i^s) = r_v(P_i^{s\,\prime})$ for all $v \in \{1, \dots, |A|^s\}\backslash \{k,k+1\}$.
%Given a sequence of non-repeated marginal preferences $\{P_i^s(1), \dots, P_i^s(\ell)\} \subseteq \mathbb{D}_{<^s}$ such that $P_i^s(k)$ and $P_i^s(k+1)$ are adjacent for all $k \in \{1, \dots, \ell-1\}$, and two distinct elements $a^s,b^s \in A^s$,
%we call $\{P_i^s(1), \dots, P_i^s(\ell)\} $ a \textit{path}, and say that $\{P_i^s(1), \dots, P_i^s(\ell)\} $ has \textit{no $\{a^s,b^s\}$-restoration} if
%there exist no $o,p,q \in \{1, \dots, \ell\}$ with $1\leq o < p < q \leq \ell$ such that
%either $a^s\mathrel{P_i^s(o)} b^s$, $b^s \mathrel{P_i^s(p)} a^s$ and $a^s \mathrel{P_i^s(q)} b^s$, 
%or $b^s\mathrel{P_i^s(o)} a^s$, $a^s \mathrel{P_i^s(p)} b^s$ and $b^s \mathrel{P_i^s(q)} a^s$ hold.
%Indeed, the marginal single-peaked domain $\mathbb{D}_{<^s}$ satisfies Property $P$ of \citet{KRSYZ2021b} (or equivalently, the no-restoration condition of \citealp{S2013}),
%\textit{that is}, given distinct $P_i^s,P_i^{s\,\prime} \in \mathbb{D}_{<^s}$ and distinct $a^s, b^s \in A^s$,
%there exists a path $\{P_i^s(1), \dots, P_i^s(q)\} \subseteq \mathbb{D}_{<^s}$ with $P_i^s(1) = P_i^s$ and $P_i^s(q) = P_i^{s\, \prime}$ that has no $\{a^s,b^s\}$-restoration.
By Theorem 1 of \citet{KRSYZ2021b},
to show strategy-proofness of $\phi^s$ on $\mathbb{D}_{<^s}$,
it suffices to show that $\phi^s$ is \textit{adjacently strategy-proof} on $\mathbb{D}_{<^s}$, \textit{i.e.},
for all $i \in N$, adjacent marginal preferences $P_i^s, P_i^{s\,\prime} \in \mathbb{D}_{<^s}$ and $P_{-i}^s \in \mathbb{D}_{<^s}^{n-1}$, $\phi^s\big(r_1(P_i^s), r_1(P_{-i}^s)\big) \mathrel{[P_i^s]^{\textrm{sd}}} \phi^s\big(r_1(P_i^{s\,\prime}), r_1(P_{-i}^s)\big)$,
where $r_1(P_{-i}^s) \coloneqq \big(r_1(P_1^s), \dots, r_1(P_{i-1}^s), r_1(P_{i+1}^s), \dots, r_1(P_n^s)\big)$.
Thus, in the rest of the proof, we show adjacent strategy-proofness of $\phi^s$.

Fixing $i \in N$, adjacent marginal preferences $P_i^s, P_i^{s\,\prime} \in \mathbb{D}_{<^s}$ and $P_{-i}^s \in \mathbb{D}_{<^s}^n$,
let $r_1(P_i^s) \coloneqq x_i^s$, $r_1(P_i^{s\,\prime}) \coloneqq x_i^{s\,\prime}$ and
$r_1(P_j^s) \coloneqq x_j^s$ for each $j \in N\backslash \{i\}$.
We show $\phi^s(x_i^s, x_{-i}^s)\mathrel{[P_i^s]^{\textrm{sd}}}\phi^s(x_i^{s\,\prime}, x_{-i}^s)$.
If $x_i^s = x_i^{s\,\prime}$, we have $\phi^s(x_i^s, x_{-i}^s) = \phi^s(x_i^{s\,\prime}, x_{-i}^s)$, as required.
Next, let $x_i^s \neq x_i^{s\,\prime}$.
Immediately, we know $r_1(P_i^s) = r_2(P_i^{s\,\prime}) = x_i^s$, $r_1(P_i^{s\,\prime}) = r_2(P_i^s) = x_i^{s\,\prime}$ and
$r_k(P_i^s) = r_k(P_i^{s\, \prime})$ for all $k \in \{3, \dots, |A^s|\}$.
Thus, to show $\phi^s(x_i^s, x_{-i}^s)\mathrel{[P_i^s]^{\textrm{sd}}}\phi^s(x_i^{s\,\prime}, x_{-i}^s)$,
it suffices to show $\phi^s(x_i^s, x_{-i}^s)[z^s] = \phi^s(x_i^{s\,\prime}, x_{-i}^s)[z^s]$
for all $z^s \in A^s\backslash \{x_i^s, x_i^{s\,\prime}\}$, and
$\phi^s(x_i^s, x_{-i}^s)[x_i^s] \geq \phi^s(x_i^{s\,\prime}, x_{-i}^s)[x_i^s]$.
Moreover,
since $P_i^s$ and $P_i^{s\,\prime}$ are adjacent and single-peaked, it must be true that $x_i^s$ and $x_i^{s\,\prime}$ are neighbors on $<^s$.
Then, for all $z^s \in A^s \backslash \{x_i^s, x_i^{s\,\prime}\}$, 
we by statements (i) of Lemma \ref{lem:neighbordominance} have 
\begin{align*}
\phi^s(x_i^s, x_{-i}^s)[z^s] 
= &~\sum_{z^{-s} \in A^{-s}} \phi\Big( (x_i^s, \underline{a}^{-s}), \big((x_j^s, \underline{a}^{-s})\big)_{j \neq i} \Big)[(z^s, z^{-s})]\\
= &~\sum_{z^{-s} \in A^{-s}} \phi\Big((x_i^{s\,\prime}, \underline{a}^{-s}), \big((x_j^s, \underline{a}^{-s})\big)_{j \neq i} \Big)[(z^s, z^{-s})]
=\phi^s(x_i^{s\,\prime}, x_{-i}^s)[z^s],\quad \textrm{as required.}
\end{align*}
Moreover, statements (iii) of Lemma \ref{lem:neighbordominance} implies
\begin{align*}
\phi^s(x_i^s, x_{-i}^s)[x_i^s] 
=&~ \sum_{z^{-s} \in A^{-s}} \phi\Big( (x_i^s, \underline{a}^{-s}), \big((x_j^s, \underline{a}^{-s})\big)_{j \neq i} \Big)[(x_i^s, z^{-s})]\\
\geq &~ \sum_{z^{-s} \in A^{-s}} \phi\Big( (x_i^{s\,\prime}, \underline{a}^{-s}), \big((x_j^s, \underline{a}^{-s})\big)_{j \neq i}  \Big)[(x_i^s, z^{-s})]
= \phi^s(x_i^{s\,\prime}, x_{-i}^s)[x_i^s], \quad \textrm{as required.}
\end{align*}
This proves the Lemma, and completes the verification of Step 2.
\end{proof}

Given $s \in \mathcal{M}$,
since the marginal voting scheme $\phi^s$ is strategy-proof on $\mathbb{D}_{<^s}$ by Lemma \ref{lem:PFBR},
we by Theorem 4.1 of \citet{EPS2002} further know that $\phi^s$ is a \textbf{probabilistic fixed ballot rule} (\textbf{PFBR}), \textit{that is}, there exists a marginal lottery $\beta_J^s \in \Delta(A^s)$ for each coalition $J \subseteq N$, called a \textbf{probabilistic ballot}, satisfying the following two conditions:
\textit{Ballot Unanimity}: $\beta_{N}^s [\underline{a}^s]=1$ and $\beta_{\emptyset}^s[\overline{a}^s]=1$, and
\textit{Monotonicity}: $\big[J' \subset J \big]\Rightarrow \Big[\beta_{J'}^s\big|_{\underline{a}^s}^{a^s}
\leq \beta_J^s\big|_{\underline{a}^s}^{a^s}\; \textrm{for all}\;\, a^s \in A^s\Big]$, 
such that for all marginal voting profiles $\bm{x}^s \coloneqq (x_1^s, \dots, x_n^s)\in [A^s]^n$ and $a^s \in A^s$, given the coalition $\mathcal{J}(a^s, \bm{x}^s) \coloneqq \big\{i \in N: x_i^s\leq^s a^s \big\}$,
we have 
\begin{align}
\phi^s(\bm{x}^s)\big|_{\underline{a}^s}^{a^s} = 
\beta^s_{\mathcal{J}(a^s,\, \bm{x}^s)}\big|_{\underline{a}^s}^{a^s}.
\label{eqn:PFBR}
\end{align}
Then, we notice that
\begin{align*}
\textrm{CR}(\phi^s) = &~ \mathop{\cup}_{\bm{x}^s \in [A^s]^n} \textrm{CR}\big(\phi^s(\bm{x}^s)\big)\\
= &~ \mathop{\cup}_{\bm{x}^s \in [A^s]^n} \left\{\alpha^s \in [0,1]: \alpha^s = \phi^s(\bm{x}^s)\big|_{\underline{a}^s}^{a^s}\; \textrm{for some}~a^s \in A^s\right\}\\
= &~ \left\{\alpha^s \in [0,1]: \alpha^s = \phi^s(\bm{x}^s)\big|_{\underline{a}^s}^{a^s}\; \textrm{for some}~\bm{x}^s \in [A^s]^n~\textrm{and}~a^s \in A^s\right\}\\
= &~ \left\{\alpha^s \in [0,1]: \alpha^s = \beta^s_{\mathcal{J}(a^s,\, \bm{x}^s)}\big|_{\underline{a}^s}^{a^s}\; \textrm{for some}~~\bm{x}^s \in [A^s]^n~\textrm{and}~a^s \in A^s\right\}\\
=&~ \left\{\alpha^s \in [0,1]: \alpha^s = \beta^s_J\big|_{\underline{a}^s}^{a^s}\; \textrm{for some}~J \subseteq N~\textrm{and}~a^s \in A^s\right\}.
\end{align*}
Clearly, by ballot unanimity, we know $0 = \beta_{\emptyset}^s\big|_{\underline{a}^s}^{\underline{a}^s} \in \textrm{CR}(\phi^s)$ and $1 = \beta_{N}^s\big|_{\underline{a}^s}^{\underline{a}^s} \in \textrm{CR}(\phi^s)$.
Given $\alpha^s \in \textrm{CR}(\phi^s)$, let
$\mathcal{A}^s(\alpha^s) \coloneqq \min\nolimits^{<^s}
\left\{a^s \in A^s: \alpha^s = \beta^s_J\big|_{\underline{a}^s}^{a^s} ~\textrm{for some}~J \subseteq N\right\}$ and\\
$\mathcal{G}^s(\alpha^s) \coloneqq \left\{J \subseteq N: \alpha^s = \beta_J^s\big|_{\underline{a}^s}^{a^s},~\textrm{where}~a^s = \mathcal{A}^s(\alpha^s) \right\}$.
It is clear that $\mathcal{A}^s(\alpha^s)$ is a unique element, and $\mathcal{G}^s(\alpha^s)$ is a nonempty set that may contain multiple coalitions.
In particular, we claim $\mathcal{A}^s(\alpha^s)<^s\overline{a}^s$.
Suppose by contradiction that $\mathcal{A}^s(\alpha^s) = \overline{a}^s$.
Immediately, by the definition of $\mathcal{A}^s(\alpha^s)$, we have some $J \subseteq N$ such that $\alpha^s = \beta_J^s\big|_{\underline{a}^s}^{\overline{a}^s} = 1$.
However, since $\alpha^s = 1 = \beta_N^s[\underline{a}^s] =\beta_N^s\big|_{\underline{a}^s}^{\underline{a}^s} $ by ballot unanimity, we by the definition of $\mathcal{A}^s(\alpha^s)$ must have $\mathcal{A}^s(\alpha^s) = \underline{a}^s$ - a contradiction.
For each $\alpha^s \in \textrm{CR}(\phi^s)$, we fix one \textit{arbitrary} coalition $J^s(\alpha^s) \in \mathcal{G}^s(\alpha^s)$.

Now, we construct a function $\widehat{\mathcal{C}}: \textrm{CR}(\phi^1) \times \dots \times \textrm{CR}(\phi^m) \rightarrow [0,1]$ as follows:
given $(\alpha^1, \dots, \alpha^m) \in \textrm{CR}(\phi^1) \times \dots \times \textrm{CR}(\phi^m)$, 
\begin{itemize}
\item[\rm (1)] 
identify the element $x^s \coloneqq \mathcal{A}^s(\alpha^s)$ and
the coalition $J^s(\alpha^s)$ for each $s \in \mathcal{M}$;

\item[\rm (2)] 
assemble the alternative $x \coloneqq (x^1, \dots, x^m)$ and 
the alternative 
\begin{align*}
x_i \coloneqq \big((\underline{a}^s)_{s \in \mathcal{M}:~i \in J^s(\alpha^s)}, (\overline{a}^s)_{s \in \mathcal{M}:~i \notin J^s(\alpha^s)}\big)~ \textrm{for each}~i \in N;
\end{align*}

\item[\rm (3)] let $\widehat{\mathcal{C}}(\alpha^1, \dots, \alpha^m) = \phi(x_1, \dots, x_n)\big|_{\underline{a}}^x$.
\end{itemize}
Furthermore, we expand $\widehat{\mathcal{C}}$ to a function $\mathscr{C}: [0,1]^m \rightarrow [0,1]$ as follows:
given $\alpha \in [0,1]^m$, we identify the maximum and the minimum numbers $\underline{\alpha}^s, \overline{\alpha}^s \in \textrm{CR}(\phi^s)$ such that $\underline{\alpha}^s \leq \alpha^s \leq \overline{\alpha}^s$ and
the weight $\theta^s = \left\{\begin{array}{ll}
(\overline{a}^s - \alpha^s)/(\overline{a}^s - \underline{a}^s) & \textrm{if}~ \underline{\alpha}^s < \overline{\alpha}^s,\\
1 & \textrm{otherwise},
\end{array}
\right.$
for each $s \in \mathcal{M}$, 
and let
\begin{align}
\mathscr{C}(\alpha) = \sum_{M \subseteq \mathcal{M}(\underline{\alpha},\, \overline{\alpha})} \left(\prod_{s \in M}(1-\theta^s)\prod_{t \notin M}\theta^t\right)\widehat{\mathcal{C}}\big(\underline{\alpha}^M, \overline{\alpha}^{\,-M}\big).\label{eqn:expansion}
\end{align}
It is clear that $\mathscr{C}(\alpha) =\widehat{\mathcal{C}}(\alpha)$ for all $\alpha \in \textrm{CR}(\phi^1) \times \dots \times \textrm{CR}(\phi^m)$.

\begin{lemma}\label{lem:representation1}
Given $\bm{x} \in A^n$,
we have $\phi(\bm{x})\big|_{\underline{a}}^{a} = \mathscr{C}\Big(\phi^1(\bm{x}^1)\big|_{\underline{a}^1}^{a^1}, \dots, \phi^m(\bm{x}^m)\big|_{\underline{a}^m}^{a^m}\Big)$ for all $a \in A$.
%which by \emph{Eqn.~(\ref{eqn:pmf})} implies 
%$\phi(\bm{x})[a] = \sum\nolimits_{M \subseteq \mathcal{M}(\underline{a},\,a)}(-1)^{|M|} \mathscr{C}\Big(
%\big(\phi^s(\bm{x}^s)\big|_{\underline{a}^s}^{\mathring{a}^s}\big)_{s\in M}, 
%\big(\phi^t(\bm{x}^t)\big|_{\underline{a}^t}^{a^t}\big)_{t \notin M}\Big)$
%for all $a \in A$.
\end{lemma}

\begin{proof}
Let $\bm{\lambda} \coloneqq \phi(\bm{x})$ for notational convenience.
Given $a \in A$,
let $\phi^s(\bm{x}^s)\big|_{\underline{a}^s}^{a^s} \coloneqq \alpha^s$ for each $s \in \mathcal{M}$.
We show $\bm{\lambda}\big|_{\underline{a}}^{a} = \mathscr{C}(\alpha^1, \dots, \alpha^m)$.

First, let $\textrm{Ex}(\bm{x},a) \coloneqq (z_1, \dots, z_n)$ and $\bm{\lambda}' \coloneqq \phi(z_1, \dots, z_n)$.
Immediately, by Lemma \ref{lem:extremeequivalence},
we know $\bm{\lambda}\big|_{\underline{a}}^{a} = \phi(\bm{x})\big|_{\underline{a}}^{a} = \phi(z_1, \dots, z_n)\big|_{\underline{a}}^{a} = \bm{\lambda}'\big|_{\underline{a}}^{a}$.

Second, recall 
$z_i = \big((\underline{a}^s)_{s\in \mathcal{M}:\, x_i^s \leq^s a^s}, (\overline{a}^t)_{t\in \mathcal{M}:\, a^t <^t x_i^t}\big)$ for each $i \in N$.
Thus, for each $s \in \mathcal{M}$, we know
$(z_1^s, \dots, z_n^s)
= \big((\underline{a}^s)_{i\in N:\, x_i^s \leq^s a^s}, (\overline{a}^s)_{i \in N:\, a^s <^s x_i^s}\big)
=
\big(\underline{a}_{\mathcal{J}(a^s, \, \bm{x}^s)}^s, \overline{a}_{-\mathcal{J}(a^s, \, \bm{x}^s)}^s\big)$ and hence $\mathcal{J}\big(a^s, (z_1^s, \dots, z_n^s)\big)
= \mathcal{J}\Big(a^s, \big(\underline{a}_{\mathcal{J}(a^s, \, \bm{x}^s)}^s, \overline{a}_{-\mathcal{J}(a^s, \, \bm{x}^s)}^s\big)\Big) = \mathcal{J}(a^s, \bm{x}^s)$.
Then, by the construction of $\phi^s$ and Eqn.~(\ref{eqn:PFBR}), we have
$\bm{\lambda}^{\prime\, s}\big|_{\underline{a}^s}^{a^s}=  \phi^s(z_1^s, \dots, z_n^s)\big|_{\underline{a}^s}^{a^s}
= \beta_{\mathcal{J}(a^s, \, \bm{x}^s)}^s\big|_{\underline{a}^s}^{a^s}
= \phi^s(\bm{x}^s)\big|_{\underline{a}^s}^{a^s} 
=  \alpha^s$.

Third, we identify the element $x^s \coloneqq \mathcal{A}^s(\alpha^s)$ and
the coalition $J^s(\alpha^s)$ for each $s \in \mathcal{M}$, and assemble the alternatives $x \coloneqq (x^1, \dots, x^m)$ and
$y_i \coloneqq \big((\underline{a}^s)_{s \in \mathcal{M}:~i \in J^s(\alpha^s)}, (\overline{a}^t)_{t \in \mathcal{M}:~i \notin J^t(\alpha^t)}\big)$ for each $i \in N$.
Let $\hat{\bm{\lambda}}\coloneqq \phi(y_1, \dots, y_n)$ for notational convenience.
Clearly, $\widehat{\mathcal{C}}(\alpha^1, \dots, \alpha^m) = \phi(y_1, \dots, y_n)\big|_{\underline{a}}^{x} = \hat{\bm{\lambda}}\big|_{\underline{a}}^{x}$ by construction.
Moreover, for each $s \in \mathcal{M}$, since $x^s <^s \overline{a}^s$,
we know
$\mathcal{J}\big(x^s, (y_1^s, \dots, y_n^s)\big) =\mathcal{J}\big(x^s,\, \big(\underline{a}_{J^s(\alpha^s)}^s, \overline{a}_{-J^s(\alpha^s)}^s\big)\big)
= J^s(\alpha)$,
which then by the construction of $\phi^s$, Eqn.~(\ref{eqn:PFBR}) and the definition of $J^s(\alpha^s)$ implies $\hat{\bm{\lambda}}^s\big|_{\underline{a}^s}^{x^s} = 
\phi^s(y_1^s, \dots, y_n^s)\big|_{\underline{a}^s}^{x^s} =
\beta_{J^s(\alpha^s)}^s\big|_{\underline{a}^s}^{x^s} = \alpha^s$.
Thus, we have 
$\bm{\lambda}^{\prime\,s}\big|_{\underline{a}^s}^{a^s} = \hat{\bm{\lambda}}^s\big|_{\underline{a}^s}^{x^s} $ for all $s \in \mathcal{M}$, which immediately by the invariance property of $\phi$ implies
$\bm{\lambda}'\big|_{\underline{a}}^{a}
= \hat{\bm{\lambda}}\big|_{\underline{a}}^{x}
= \widehat{\mathcal{C}}(\alpha^1, \dots, \alpha^m)
= \mathscr{C}(\alpha^1, \dots, \alpha^m)$.
Recall $\bm{\lambda}\big|_{\underline{a}}^{a} = \bm{\lambda}'\big|_{\underline{a}}^{a}$.
Hence, we have $\bm{\lambda}\big|_{\underline{a}}^{a} =\mathscr{C}(\alpha^1, \dots, \alpha^m)$, as required.
\end{proof}

Now, for all $P \in \mathbb{D}_<^n$ and $a \in A$, given $r_1(P_i) \coloneqq x_i$ for each $i \in N$,
by the construction of $\phi$, Fact \ref{fact:setcombination} and Lemma \ref{lem:representation1},
we have 
\begin{align*}
\varphi(P)[a] 
= &~ \phi(x_1, \dots, x_n)[a] \\
= &~ \sum_{M \subseteq \mathcal{M}(\underline{a},\, a)}(-1)^{|M|}\phi(x_1, \dots, x_n)\big|_{\underline{a}}^{(\mathring{a}^M,\, a^{-M})}\\
=&~ \sum_{M \subseteq \mathcal{M}(\underline{a},\,a)}(-1)^{|M|} \mathscr{C}\Big(
\big(\phi^s(x_1^s, \dots, x_n^s)\big|_{\underline{a}^s}^{\mathring{a}^s}\big)_{s\in M}, 
\big(\phi^t(x_1^t, \dots, x_n^t)\big|_{\underline{a}^t}^{a^t}\big)_{t \notin M}\Big).
\end{align*}
Hence, to show that $\varphi$ is a voting via a copula,
it suffices to show that $\mathscr{C}$ is a copula w.r.t.~$\phi^1, \dots, \phi^m$.

%More importantly, according to such an expansion, by the proof of Lemma 2.3.5 of \citet{N2006},
%to show that $\mathscr{C}$ is a semi-copula w.r.t.~$\phi^1, \dots, \phi^m$,
%it suffices to show that $\widehat{\mathcal{C}}$ satisfies the requirement of groundedness and neighbor-$m$-monotonicity.

\begin{lemma}\label{lem:groundedness}
Function $\mathscr{C}$ satisfies groundedness.
\end{lemma}

\begin{proof}
Since $\mathscr{C}$ is an expansion of $\widehat{\mathcal{C}}$ according to Eqn.~(\ref{eqn:expansion}), to show groundedness of $\mathscr{C}$,
it suffices to show that $\mathscr{C}$ satisfies the requirement of groundedness on $ \textrm{CR}(\phi^1) \times \dots \times \textrm{CR}(\phi^m)$.

Given $\alpha \in \textrm{CR}(\phi^1) \times \dots \times \textrm{CR}(\phi^m)$,
we first identify 
the element $x^s \coloneqq \mathcal{A}^s(\alpha^s)$ and
the coalition $J^s(\alpha^s)$ for each $s \in \mathcal{M}$, and
assemble the alternatives $x \coloneqq (x^1, \dots, x^m)$ and $x_i \coloneqq \big((\underline{a}^s)_{s \in \mathcal{M}:~i \in J^s(\alpha^s)}, (\overline{a}^s)_{s \in \mathcal{M}:~i \notin J^s(\alpha^s)}\big)$ for each $i \in N$.
Immediately, 
we know $\mathscr{C}(\alpha) = \widehat{\mathcal{C}}(\alpha) = \phi(x_1, \dots, x_n)\big|_{\underline{a}}^{x}$ by the construction of $\widehat{\mathcal{C}}$.
Moreover, for each $s \in \mathcal{M}$,
since $x^s<^s \overline{a}^s$, we know
$\mathcal{J}\big(x^s, (x_1^s, \dots, x_n^s)\big) = \mathcal{J}\Big(x^s, \big(\underline{a}^s_{J^s(\alpha^s)}, \overline{a}^s_{-J^s(\alpha^s)}\big)\Big) = J^s(\alpha^s)$,
which then by Eqn.~(\ref{eqn:PFBR}) and the definition of $J^s(\alpha^s)$ implies
$\phi^s(x_1^s, \dots, x_n^s)\big|_{\underline{a}^s}^{x^s} = \beta^s_{J^s(\alpha^s)}\big|_{\underline{a}^s}^{x^s}
=\alpha^s$.

First, given $s \in \mathcal{M}$, let $\alpha^s = 0$. 
We show $\mathscr{C}(\alpha) = 0$.
Since $\beta_{\emptyset}^s\big|_{\underline{a}^s}^{\underline{a}^s}=0 = \alpha^s$ by ballot unanimity,
it is clear that $x^s = \mathcal{A}^s(\alpha^s) = \underline{a}^s$.
Then, by the construction of $\widehat{\mathcal{C}}$ and the construction of $\phi^s$, 
we calculate
$\widehat{\mathcal{C}}(\alpha) 
= \phi(x_1, \dots, x_n)\big|_{\underline{a}}^{x}
= \phi(x_1, \dots, x_n)\big|_{\underline{a}}^{(\underline{a}^s,\,x^{-s})}
\leq \phi(x_1, \dots, x_n)\big|_{\underline{a}}^{(\underline{a}^s,\,\overline{a}^{\,-s})}
=  \sum\nolimits_{z^{-s} \in A^{-s}} \phi(x_1, \dots, x_n)[(\underline{a}^s, z^{-s})] 
= \phi^s(x_1^s, \dots, x_n^s)[\underline{a}^s]
= \alpha^s = 0$,
where the inequality follows from the fact $\big\langle \underline{a}, (\underline{a}^s, x^{-s})\big\rangle \subseteq \big\langle \underline{a}, (\underline{a}^s, \overline{a}^{\,-s})\big\rangle$.
This implies $\mathscr{C}(\alpha) = \widehat{\mathcal{C}}(\alpha) = 0$, as required.

Next, given $s \in \mathcal{M}$, let $\alpha^t = 1$ for all $t \in\mathcal{M}\backslash \{s\}$.
We show $\mathscr{C}(\alpha) = \alpha^s$.
For each $t \in\mathcal{M}\backslash \{s\}$, 
since $\beta_N^t\big|_{\underline{a}^t}^{\underline{a}^t} = 1 = \alpha^t$ by ballot unanimity,
it is clear that $x^t = \mathcal{A}^t(\alpha^t) = \underline{a}^t$.
We construct a voting profile $(z_1, \dots, z_n) \coloneqq \big((x_1^s, \underline{a}^{-s}), \dots, (x_n^s, \underline{a}^{-s})\big)$.
Immediately, Lemma \ref{lem:representation1} implies
$\phi(z_1, \dots, z_n)\big|_{\underline{a}}^{(x^s,\, \underline{a}^{-s})}
=
\mathscr{C}\Big(\phi^s(x_1^s, \dots, x_n^s)\big|_{\underline{a}^s}^{x^s}, \big(\phi^t(\underline{a}^t, \dots, \underline{a}^t)\big|_{\underline{a}^t}^{\underline{a}^t}\big)_{t \neq s}\Big)
= \mathscr{C}(\alpha^s, 1, \dots, 1)
= \mathscr{C}(\alpha)$.
Moreover, for each $t \in\mathcal{M}\backslash \{s\}$, we notice
$\sum\nolimits_{y^{-t} \in A^t} \phi(z_1, \dots, z_n)[(\underline{a}^t, y^{-t})]
=\phi^t(\underline{a}^t, \dots, \underline{a}^t)[\underline{a}^t] 
= 1$ by the construction and unanimity of $\phi^t$,
which implies $\phi(z_1, \dots, z_n)[y] = 0$ for all $y \in A$ with $y^t \neq \underline{a}^t$.
Hence, we know that for all $y^s \in A^s$ and $y^{-s} \in A^{-s}$,
if $y^{-s} \neq \underline{a}^{-s}$, then $\phi(z_1, \dots, z_n)[(y^s, y^{-s})] = 0$.
Then, we calculate
\begin{align*}
\mathscr{C}(\alpha) 
= &~ \phi(z_1, \dots, z_n)\big|_{\underline{a}}^{(x^s,\, \underline{a}^{-s})}\\
= &~ \sum_{y^s \in \langle \underline{a}^s,\, x^s\rangle}\phi(z_1, \dots, z_n)[(y^s, \underline{a}^{-s})]\\
= &~ \sum_{y^s \in \langle \underline{a}^s,\, x^s\rangle}\left[\phi(z_1, \dots, z_n)[(y^s, \underline{a}^{-s})]
+ \sum_{y^{-s} \in A^{-s}:~ y^{-s} \neq \underline{a}^{-s}}\phi(z_1, \dots, z_n)[(y^s, y^{-s})]\right]\\
= &~ \sum_{y^s \in \langle \underline{a}^s,\, x^s\rangle}\left[\sum_{y^{-s} \in A^{-s}}\phi\big((x_1^s, \underline{a}^{-s}), \dots, (x_n^s, \underline{a}^{-s})\big)[(y^s, y^{-s})]\right]\\
= &~ \sum_{y^s \in \langle \underline{a}^s,\, x^s\rangle} \phi^s(x_1^s, \dots, x_n^s)[y^s] \quad \textrm{by the construction of $\phi^s$}\\
= &~ \phi^s(x_1^s, \dots, x_n^s)\big|_{\underline{a}^s}^{x^s}\\
= &~ \alpha^s, ~~\textrm{as required.}
\end{align*}
This proves the Lemma.
\end{proof}

\begin{lemma}\label{lem:neighbor-m-monotonicity}
Function $\mathscr{C}$ satisfies neighbor-$m$-monotonicity.
\end{lemma}

\begin{proof}
We first establish a claim that will be repeatedly applied.\medskip

\noindent
\!\!\!
\makebox{
\textsc{Claim 1}: 
Given $\bm{x} \in A^n$ and $\alpha, \beta \in \Upsilon(\bm{x})$ with $\alpha< \beta$, 
we have $\sum\nolimits_{M \subseteq \mathcal{M}(\alpha,\, \beta)}(-1)^{|M|}\mathscr{C}(\alpha \mathrel{M} \beta) \geq 0$.}

\medskip
For each $s \in \mathcal{M}(\alpha, \beta)$, 
since $\alpha^s<\beta^s$ and $\alpha^s, \beta^s \in \textrm{CR}\big(\phi^s(\bm{x}^s)\big)$,
we have $a^s, b^s \in A^s$ such that
$a^s<^s b^s$, $\alpha^s = \phi^s(\bm{x}^s)\big|_{\underline{a}^s}^{a^s}$ and $\beta^s = \phi^s(\bm{x}^s)\big|_{\underline{a}^s}^{b^s}$.
%Moreover, Eqn.~(\ref{eqn:PFBR}) implies
%$\alpha^s = \phi^s(\bm{x}^s)\big|_{\underline{a}^s}^{a^s} = \beta_{\mathcal{J}(a^s,\, \bm{x}^s)}^s\big|_{\underline{a}^s}^{a^s}$ and $\beta^s = (\bm{x}^s)\big|_{\underline{a}^s}^{b^s}
%= \beta_{\mathcal{J}(b^s,\, \bm{x}^s)}^s\big|_{\underline{a}^s}^{b^s}$.
Since $a^s<^s b^s$, we have some $c^s \in \langle a^s, b^s\rangle$ such that $\mathring{c}^s = a^s$.
Clearly, $\underline{a}^s \leq^s a^s = \mathring{c}^s <^s c^s \leq^s b^s$.
For each $t \in \mathcal{M}\backslash \mathcal{M}(\alpha, \beta)$,
since $\alpha^t \in \textrm{CR}\big(\phi^t(\bm{x}^t)\big)$,
we have $b^t \in A^t$ such that $\alpha^t = \beta^t = \phi^t(\bm{x}^t)\big|_{\underline{a}^t}^{b^t}$.
We assemble the alternatives $c \coloneqq \big((c^s)_{s \in \mathcal{M}(\alpha, \,\beta)}, (\underline{a}^t)_{t \notin \mathcal{M}(\alpha, \,\beta)}\big)$ and
$b \coloneqq \big((b^s)_{s \in \mathcal{M}(\alpha, \,\beta)}, (b^t)_{t \notin \mathcal{M}(\alpha, \,\beta)}\big)$.
Clearly, $c^{\nu} \leq^{\nu} b^{\nu}$ for all $\nu \in \mathcal{M}$ and 
$\mathcal{M}(\underline{a},c) = \mathcal{M}(\alpha, \beta)$.
Now, we calculate
\begin{align*}
\sum_{M \subseteq \mathcal{M}(\alpha,\, \beta)} (-1)^{|M|} 
\mathscr{C}(\alpha \mathrel{M} \beta)
= &~ \sum_{M \subseteq \mathcal{M}(\alpha,\, \beta)} (-1)^{|M|} 
\mathscr{C}\Big(\big(\phi^s(\bm{x}^s)\big|_{\underline{a}^s}^{a^s}\big)_{s \in M},\big(\phi^t(\bm{x}^t)\big|_{\underline{a}^t}^{b^t}\big)_{t \notin M}\Big)\\
= &~ \sum_{M \subseteq \mathcal{M}(\underline{a},\, c)} (-1)^{|M|} 
\mathscr{C}\Big(\big(\phi^s(\bm{x}^s)\big|_{\underline{a}^s}^{\mathring{c}^s}\big)_{s \in M},\big(\phi^t(\bm{x}^t)\big|_{\underline{a}^t}^{b^t}\big)_{t \notin M}\Big)\\
= &~ \sum_{M \subseteq \mathcal{M}(\underline{a},\, c)} (-1)^{|M|}
\phi(\bm{x})\big|_{\underline{a}}^{(\mathring{c}^M,\, b^{-M})} \quad \textrm{by Lemma \ref{lem:representation1}}\\
= &~ \phi(\bm{x})\big|_{c}^{b}\quad \textrm{by Fact \ref{fact:setcombination}}\\
\geq &~ 0, \quad \textrm{as required.}
\end{align*}
This completes the verification of the claim.\medskip

Now, we are ready to show the Lemma.
Given $\alpha, \beta \in [0,1]^m$ with $\alpha< \beta$,
and neighbor voting profiles $\bm{x},\bm{x}' \in A^n$,
let $\alpha, \beta \in \Upsilon(\bm{x}, \bm{x}')$.
We show $\sum\nolimits_{M \subseteq \mathcal{M}(\alpha,\, \beta)}(-1)^{|M|}\mathscr{C}(\alpha \mathrel{M} \beta) \geq 0$.

Since $\bm{x} $ and $\bm{x}'$ are neighbor voting profiles,
we have $i \in N$ and $s\in \mathcal{M}$ such that $x_i^s$ and $x_i^{s\, \prime}$ are neighbors on $<^s$, 
$\bm{x} = \big((x_i^s, x_i^{-s}), x_{-i}\big)$ and $\bm{x}' = \big((x_i^{s\, \prime}, x_i^{-s}), x_{-i}\big)$.
Thus, $\bm{x}^s = (x_i^s, x_{-i}^s)$, $\bm{x}^{s\,\prime} = (x_i^{s\, \prime}, x_{-i}^s)$, and
for all $t \in \mathcal{M}\backslash \{s\}$, $\bm{x}^t = \bm{x}^{t\,\prime} = (x_1^t, \dots, x_n^t) $ 
which implies $\textrm{CR}\big(\phi^t(\bm{x}^t)\big)\cup \textrm{CR}\big(\phi^t(\bm{x}^{t\,\prime})\big)
= \textrm{CR}\big(\phi^t(\bm{x}^t)\big)
= \textrm{CR}\big(\phi^t(\bm{x}^{t\, \prime})\big)$.
We further assume w.l.o.g.~that $x_i^s<^s x_i^{s\, \prime}$.
Note that $\mathcal{J}(a^s, \bm{x}^s) = \mathcal{J}(a^s, \bm{x}^{s\, \prime})$ for all $a^s \in A^s \backslash \{x_i^s\}$ and
$\mathcal{J}(x_i^s, \bm{x}^s) \supset \mathcal{J}(x_i^s,\bm{x}^{s\, \prime})$.
Then by Eqn.~(\ref{eqn:PFBR}) and monotonicity of probabilistic ballots, we know  
$\phi^s(\bm{x}^s)\big|_{\underline{a}^s}^{a^s} 
= \beta^s_{\mathcal{J}(a^s,\, \bm{x}^s)}\big|_{\underline{a}^s}^{a^s}
= \beta^s_{\mathcal{J}(a^s, \,\bm{x}^{s\, \prime})}\big|_{\underline{a}^s}^{a^s}
= \phi^s(\bm{x}^{s\, \prime})\big|_{\underline{a}^s}^{a^s}$
for all $a^s \in A^s \backslash \{x_i^s\}$,
and 
$\phi^s(\bm{x}^s)\big|_{\underline{a}^s}^{x_i^s} 
= \beta^s_{\mathcal{J}(x_i^s,\, \bm{x}^s)}\big|_{\underline{a}^s}^{x_i^s}
\geq 
\beta^s_{\mathcal{J}(x_i^s,\, \bm{x}^{s\,\prime})}\big|_{\underline{a}^s}^{x_i^s}
= \phi^s(\bm{x}^{s\, \prime})\big|_{\underline{a}^s}^{x_i^s}$.
Note that if $\phi^s(\bm{x}^s)\big|_{\underline{a}^s}^{x_i^s} = \phi^s(\bm{x}^{s\, \prime})\big|_{\underline{a}^s}^{x_i^s}$,
then $\textrm{CR}\big(\phi^s(\bm{x}^s)\big)\cup \textrm{CR}\big(\phi^s(\bm{x}^{s\,\prime})\big)
= \textrm{CR}\big(\phi^s(\bm{x}^s)\big)$, which implies 
$\Upsilon(\bm{x}, \bm{x}') = \Upsilon(\bm{x})$.
Consequently, we by Claim 1 have $\sum\nolimits_{M \subseteq \mathcal{M}(\alpha,\, \beta)}(-1)^{|M|}\mathscr{C}(\alpha \mathrel{M} \beta) \geq 0$, as required.
Henceforth, let $\phi^s(\bm{x}^s)\big|_{\underline{a}^s}^{x_i^s} > \phi^s(\bm{x}^{s\, \prime})\big|_{\underline{a}^s}^{x_i^s}$, which implies
$\textrm{CR}\big(\phi^s(\bm{x}^s)\big) \cup \textrm{CR}\big(\phi^s(\bm{x}^{s\, \prime})\big) = 
\textrm{CR}\big(\phi^s(\bm{x}^s)\big) \cup \big\{\phi^s(\bm{x}^{s\, \prime})\big|_{\underline{a}^s}^{x_i^s}\big\}
= \textrm{CR}\big(\phi^s(\bm{x}^{s\,\prime})\big) \cup \big\{\phi^s(\bm{x}^s)\big|_{\underline{a}^s}^{x_i^s}\big\}$.

Since $\alpha^s, \beta^s \in \textrm{CR}\big(\phi^s(\bm{x}^s)\big) \cup \textrm{CR}\big(\phi^s(\bm{x}^{s\, \prime})\big)$,
there are three situations:
(i) $\alpha^s,\beta^s \in \textrm{CR}\big(\phi^s(\bm{x}^s)\big)$, 
(ii) $\alpha^s \in \textrm{CR}\big(\phi^s(\bm{x}^s)\big)$ and $\beta^s \notin \textrm{CR}\big(\phi^s(\bm{x}^s)\big)$, or
(iii) $\alpha^s \notin \textrm{CR}\big(\phi^s(\bm{x}^s)\big)$ and $\beta^s \in \textrm{CR}\big(\phi^s(\bm{x}^s)\big)$.
In each situation, we show $\sum\nolimits_{M \subseteq \mathcal{M}(\alpha,\, \beta)}(-1)^{|M|}\mathscr{C}(\alpha \mathrel{M} \beta) \geq 0$.
Clearly, situation (i) is covered by Claim 1.
In situation (ii), it is clear that $\beta^s \in \textrm{CR}\big(\phi^s(\bm{x}^{s\,\prime})\big)$.
More importantly, since $\textrm{CR}\big(\phi^s(\bm{x}^s)\big) \cup \textrm{CR}\big(\phi^s(\bm{x}^{s\, \prime})\big) = 
\textrm{CR}\big(\phi^s(\bm{x}^s)\big) \cup \big\{\phi^s(\bm{x}^{s\, \prime})\big|_{\underline{a}^s}^{x_i^s}\big\}$,
we know $\alpha^s = \phi^s(\bm{x}^s)\big|_{\underline{a}^s}^{a^s}$ for some $a^s \in A^s$ and
$\beta^s = \phi^s(\bm{x}^{s\, \prime})\big|_{\underline{a}^s}^{x_i^s} \notin \textrm{CR}\big(\phi^s(\bm{x}^s)\big)$,
which by $\alpha^s \leq \beta^s$ imply $\alpha^s < \beta^s$.
Thus, we know $ \phi^s(\bm{x}^s)\big|_{\underline{a}^s}^{a^s}= \alpha^s < \beta^s =\phi^s(\bm{x}^{s\, \prime})\big|_{\underline{a}^s}^{x_i^s} <\phi^s(\bm{x}^s)\big|_{\underline{a}^s}^{x_i^s} $, which implies $a^s <^s x_i^s <^s x_i^{s\,\prime}$ and hence $\mathcal{J}(a^s, \bm{x}^s)= \mathcal{J}(a^s, \bm{x}^{s\,\prime})$.
Consequently, we by Eqn.~(\ref{eqn:PFBR}) have
$\alpha^s = \phi^s(\bm{x}^s)\big|_{\underline{a}^s}^{a^s} 
= \beta^s_{\mathcal{J}(a^s,\, \bm{x}^s)}\big|_{\underline{a}^s}^{a^s} 
= \beta^s_{\mathcal{J}(a^s,\, \bm{x}^{s\,\prime})}\big|_{\underline{a}^s}^{a^s} 
= \phi^s(\bm{x}^{s\, \prime})\big|_{\underline{a}^s}^{a^s} \in \textrm{CR}\big(\phi^s(\bm{x}^{s\, \prime})\big)$.
Thus, 
$\alpha, \beta \in \Upsilon(\bm{x}')$, which by Claim 1 implies
$\sum\nolimits_{M \subseteq \mathcal{M}(\alpha,\, \beta)}(-1)^{|M|}\mathscr{C}(\alpha\mathrel{M}\beta) \geq 0$, as required.

Henceforth, let situation (iii) hold.
Clearly, $\alpha^s \in \textrm{CR}\big(\phi^s(\bm{x}^{s\, \prime})\big)$,
$\alpha^s = \phi^s(\bm{x}^{s\, \prime})\big|_{\underline{a}^s}^{x_i^s} \notin \textrm{CR}\big(\phi^s(\bm{x}^s)\big)$ and 
$\beta^s = \phi^s(\bm{x}^s)\big|_{\underline{a}^s}^{b^s}$ for some $b^s \in A^s$.
There are two cases to consider: $b^s \neq x_i^s$ and $b^s = x_i^s$.
If $b^s \neq x_i^s$,
we know $\mathcal{J}(b^s, \bm{x}^s) = \mathcal{J}(b^s, \bm{x}^{s\,\prime})$ and hence
$\beta^s = \phi^s(\bm{x}^s)\big|_{\underline{a}^s}^{b^s} 
=\beta^s_{\mathcal{J}(b^s,\, \bm{x}^s)}\big|_{\underline{a}^s}^{b^s} 
= \beta^s_{\mathcal{J}(b^s,\, \bm{x}^{s\,\prime})}\big|_{\underline{a}^s}^{b^s} 
= \phi^s(\bm{x}^{s\, \prime})\big|_{\underline{a}^s}^{b^s} \in \textrm{CR}\big(\phi^s(\bm{x}^{s\,\prime})\big)$ by Eqn.~(\ref{eqn:PFBR}).
Thus, $\alpha, \beta \in \Upsilon(\bm{x}')$, and Claim 1 implies
$\sum\nolimits_{M \subseteq \mathcal{M}(\alpha,\, \beta)}(-1)^{|M|}\widehat{\mathcal{C}}(\alpha\mathrel{M}\beta) \geq 0$, as required.
Henceforth, let $b^s = x_i^s$. Thus, $\beta^s = \phi^s(\bm{x}^s)\big|_{\underline{a}^s}^{x_i^s} > \phi^s(\bm{x}^{s\, \prime})\big|_{\underline{a}^s}^{x_i^s} = \alpha^s$.
For each $t \in \mathcal{M}\backslash \{s\}$,
since $\bm{x}^t = \bm{x}^{t\, \prime}$,
$\alpha^t, \beta^t \in \textrm{CR}\big(\phi^t(\bm{x}^t)\big)$ and $\alpha^t \leq \beta^t$,
we have $a^t, b^t \in A^t$ such that
$\alpha^t = \phi^t(\bm{x}^t)\big|_{\underline{a}^t}^{a^t} = \phi^t(\bm{x}^{t\, \prime})\big|_{\underline{a}^t}^{a^t}$,
$\beta^t = \phi^t(\bm{x}^t)\big|_{\underline{a}^t}^{b^t}= \phi^t(\bm{x}^{t\,\prime})\big|_{\underline{a}^t}^{b^t}$,
$[\alpha^t < \beta^t] \Rightarrow [a^t <^t b^t]$ and
$[\alpha^t = \beta^t] \Rightarrow [a^t = b^t]$.
Furthermore, if $\alpha^t< \beta^t$,
we by $a^t<^t b^t$ have $c^t \in \langle a^t, b^t\rangle$ such that $\mathring{c}^t = a^t$, which implies
$\underline{a}^t \leq^t a^t = \mathring{c}^t <^t c^t \leq^t b^t$.
We assemble two alternatives: $c \coloneqq \big(x_i^s, (c^t)_{t \in \mathcal{M}(\alpha,\, \beta)\backslash \{s\}}, (\underline{a}^{\tau})_{\tau \notin \mathcal{M}(\alpha,\, \beta)}\big)$ and
$b \coloneqq \big(x_i^s, (b^t)_{t \in \mathcal{M}(\alpha,\, \beta)\backslash \{s\}}, (b^{\tau})_{\tau \notin \mathcal{M}(\alpha,\, \beta)}\big)$.
Clearly, $c^s = b^s = x_i^s$,
$a^t = \mathring{c}^t <^t c^t$ for all $t \in \mathcal{M}(\alpha,\, \beta)\backslash \{s\}$, and
$c^{\tau} = \underline{a}^{\tau} \leq b^{\tau}$ for all $\tau \in \mathcal{M}\backslash \mathcal{M}(\alpha, \beta)$, which imply $c^{\nu} \leq^{\nu} b^{\nu}$ for all $\nu \in \mathcal{M}$.
Thus, we have
\begin{align*}
\alpha 
= &~ \left(\phi^s(\bm{x}^{s\, \prime})\big|_{\underline{a}^s}^{b^s}, 
\,\big(\phi^t(\bm{x}^{t\, \prime})\big|_{\underline{a}^t}^{\mathring{c}^t}=\phi^t(\bm{x}^t)\big|_{\underline{a}^t}^{\mathring{c}^t} \big)_{t \in \mathcal{M}(\alpha, \, \beta)\backslash \{s\}}, 
~\big(\phi^{\tau}(\bm{x}^{\tau\, \prime})\big|_{\underline{a}^{\tau}}^{b^{\tau}}=\phi^{\tau}(\bm{x}^{\tau})\big|_{\underline{a}^{\tau}}^{b^{\tau}} \big)_{\tau \notin \mathcal{M}(\alpha,\, \beta)}\right)~\textrm{and}\\[0.4em]
\beta = &~ \left(\,\phi^s(\bm{x}^s)\big|_{\underline{a}^s}^{b^s}\,, ~\big(\phi^t(\bm{x}^t)\big|_{\underline{a}^t}^{b^t}=\phi^t(\bm{x}^{t\, \prime})\big|_{\underline{a}^t}^{b^t} \big)_{t \in \mathcal{M}(\alpha, \, \beta)\backslash \{s\}}, ~\big(\phi^{\tau}(\bm{x}^{\tau})\big|_{\underline{a}^{\tau}}^{b^{\tau}}=\phi^{\tau}(\bm{x}^{\tau\, \prime})\big|_{\underline{a}^{\tau}}^{b^{\tau}} \big)_{\tau \notin \mathcal{M}(\alpha,\, \beta)}\right).
\end{align*}

We first make some calculation below:
\begin{align}
&~\sum_{M\subseteq \mathcal{M}(\alpha, \,\beta)}(-1)^{|M|}\mathscr{C}(\alpha\mathrel{M}\beta)\notag\\
= &~ \sum_{M\subseteq \mathcal{M}(\alpha, \,\beta):~s \notin M}(-1)^{|M|}\mathscr{C}(\alpha\mathrel{M}\beta)
+\sum_{M\subseteq \mathcal{M}(\alpha, \,\beta):~s \in M}(-1)^{|M|}\mathscr{C}(\alpha\mathrel{M}\beta)\notag\\
= &~ \sum_{M\subseteq \mathcal{M}(\alpha, \,\beta):~ s \notin M}(-1)^{|M|}\mathscr{C}(\beta^s, \alpha^{-s}\mathrel{M}\beta^{-s})
-\sum_{M\subseteq \mathcal{M}(\alpha, \,\beta):~ s \notin M}(-1)^{|M|}\mathscr{C}(\alpha^s, \alpha^{-s}\mathrel{M}\beta^{-s})\notag\\
= &~ ~\,~~ \sum_{M\subseteq \mathcal{M}(\alpha, \,\beta):~ s \notin M}(-1)^{|M|}
\mathscr{C}\left(\phi^s(\bm{x}^s)\big|_{\underline{a}^s}^{b^s}, 
\big(\phi^t(\bm{x}^t)\big|_{\underline{a}^t}^{\mathring{c}^t} \big)_{t \in M},
\big(\phi^{\tau}(\bm{x}^{\tau})\big|_{\underline{a}^{\tau}}^{b^{\tau}} \big)_{\tau \notin M\cup \{s\}}\right)\notag\\
&~ -\sum_{M\subseteq \mathcal{M}(\alpha, \,\beta):~ s \notin M}(-1)^{|M|}\mathscr{C}\left(\phi^s(\bm{x}^{s\, \prime})\big|_{\underline{a}^s}^{b^s}, 
\big(\phi^t(\bm{x}^{t\, \prime})\big|_{\underline{a}^t}^{\mathring{c}^t} \big)_{t \in M},
\big(\phi^{\tau}(\bm{x}^{\tau\, \prime})\big|_{\underline{a}^{\tau}}^{b^{\tau}} \big)_{\tau \notin M\cup \{s\}}\right) \notag\\
= &~ \sum_{M\subseteq \mathcal{M}(\alpha, \,\beta):~ s \notin M}(-1)^{|M|}\phi(\bm{x})\big|_{\underline{a}}^{(b^s,\, \mathring{c}^M,\, b^{-M\cup \{s\}})}
-\sum_{M\subseteq \mathcal{M}(\alpha, \,\beta):~ s \notin M}(-1)^{|M|}\phi(\bm{x}')\big|_{\underline{a}}^{(b^s,\, \mathring{c}^M,\, b^{-M\cup \{s\}})} \quad \textrm{by Lemma \ref{lem:representation1}}\notag\\
= &~ \sum_{M\subseteq \mathcal{M}(\alpha, \,\beta):~s \notin M}(-1)^{|M|}\phi(\bm{x})\big|_{\underline{a}}^{(\mathring{c}^M,\, b^{-M})}
-\sum_{M\subseteq \mathcal{M}(\alpha, \,\beta):~s \notin M}(-1)^{|M|}\phi(\bm{x}')\big|_{\underline{a}}^{(\mathring{c}^M,\, b^{-M})}. \label{eqn:simplification}
\end{align}

There are two subcases to consider: $c^s = b^s = \underline{a}^s$ and $\underline{a}^s <^s b^s=c^s$.
If $c^s = b^s = \underline{a}^s$, then 
$\mathcal{M}(\underline{a},c) = \mathcal{M}(\alpha,\beta)\backslash \{s\} = \mathcal{M}(\alpha^{-s}, \beta^{-s})$. Then, we by Eqn.~(\ref{eqn:simplification}) have
\begin{align*}
&~\sum_{M\subseteq \mathcal{M}(\alpha, \,\beta)}(-1)^{|M|}\mathscr{C}(\alpha\mathrel{M}\beta)\\
= &~ \sum_{M\subseteq \mathcal{M}(\alpha, \,\beta):~s \notin M}(-1)^{|M|}\phi(\bm{x})\big|_{\underline{a}}^{(\mathring{c}^M,\, b^{-M})}
-\sum_{M\subseteq \mathcal{M}(\alpha, \,\beta):~s \notin M}(-1)^{|M|}\phi(\bm{x}')\big|_{\underline{a}}^{(\mathring{c}^M,\, b^{-M})} \\
= &~ \sum_{M\subseteq \mathcal{M}(\underline{a},\, c)}(-1)^{|M|}\phi(\bm{x})\big|_{\underline{a}}^{(\mathring{c}^M,\, b^{-M})}-\sum_{M\subseteq \mathcal{M}(\underline{a},\, c)}(-1)^{|M|}\phi(\bm{x}')\big|_{\underline{a}}^{( \mathring{c}^M,\, b^{-M})} \\
= &~ \phi(\bm{x})\big|_{c}^{b}-\phi(\bm{x}')\big|_{c}^{b}\qquad \textrm{by Fact \ref{fact:setcombination}}\\
= &~ \sum_{z^{-s} \in \langle c^{-s},\, b^{-s}\rangle}\big[\phi(\bm{x})[(x_i^s, z^{-s})]- \phi(\bm{x}')[(x_i^s, z^{-s})]\big]\qquad \textrm{recall $c^s = b^s = x_i^s$}\\
\geq &~ 0,\qquad \textrm{by statement (iii) of Lemma \ref{lem:neighbordominance}, as required.}
\end{align*}
If $\underline{a}^s<^s b^s=c^s$,
then $\underline{a}^s \leq^s \mathring{c}^s = \mathring{b}^s<^s b^s$ and 
$\mathcal{M}(\underline{a}, c) = \mathcal{M}(\alpha, \beta) = \mathcal{M}(\alpha^{-s}, \beta^{-s}) \cup \{s\}$.
More importantly, since $\underline{a}^s\leq^s \mathring{c}^s<^s b^s = x_i^s <^s x_i^{s\, \prime}$,
we know $\mathcal{J}(\mathring{c}^s, \bm{x}^s) = \mathcal{J}(\mathring{c}^s,\bm{x}^{s\, \prime})$,
which by Eqn.~(\ref{eqn:PFBR}) implies
$\phi^s(\bm{x}^s)\big|_{\underline{a}^s}^{\mathring{c}^s}
= \beta_{\mathcal{J}(\mathring{c}^s, \bm{x}^s)}^s\big|_{\underline{a}^s}^{\mathring{c}^s}
= \beta_{\mathcal{J}(\mathring{c}^s, \bm{x}^{s\,\prime})}^s\big|_{\underline{a}^s}^{\mathring{c}^s}
= \phi^s(\bm{x}^{s\, \prime})\big|_{\underline{a}^s}^{\mathring{c}^s}$
Immediately, we by Lemma \ref{lem:representation1} have that for each $M \subseteq \mathcal{M}(\underline{a},c)$ with $s \in M$,
\begin{align}
\phi(\bm{x})\big|_{\underline{a}}^{(\mathring{c}^{M},\,  b^{-M})}
=&~ \mathscr{C}\left(\phi^s(\bm{x}^s)\big|_{\underline{a}^s}^{\mathring{c}^s}, 
\big(\phi^t(\bm{x}^t)\big|_{\underline{a}^t}^{\mathring{c}^t}\big)_{t \in M\backslash \{s\}}, \big(\phi^{\tau}(\bm{x}^{\tau})\big|_{\underline{a}^{\tau}}^{b^{\tau}}\big)_{\tau \notin M}\right)\notag\\
=&~ \mathscr{C}\left(\phi^s(\bm{x}^{s\,\prime})\big|_{\underline{a}^s}^{\mathring{c}^s}, \big(\phi^t(\bm{x}^{t\, \prime})\big|_{\underline{a}^t}^{\mathring{c}^t}\big)_{t \in M\backslash \{s\}}, \big(\phi^{\tau}(\bm{x}^{\tau\, \prime})\big|_{\underline{a}^{\tau}}^{b^{\tau}}\big)_{\tau \notin M}\right)
= \phi(\bm{x}')\big|_{\underline{a}}^{(\mathring{c}^{M},\,  b^{-M})}.
\label{eqn:adding}
\end{align}
Then, we by Eqn.~(\ref{eqn:simplification}) calculate
\begin{align*}
&~ \sum_{M\subseteq \mathcal{M}(\alpha, \,\beta)}(-1)^{|M|}\mathscr{C}(\alpha\mathrel{M}\beta)\\
= &~ \sum_{M\subseteq \mathcal{M}(\alpha, \,\beta):~ s \notin M}(-1)^{|M|}\phi(\bm{x})\big|_{\underline{a}}^{(\mathring{c}^M,\, b^{-M})}
-\sum_{M\subseteq \mathcal{M}(\alpha, \,\beta):~ s \notin M}(-1)^{|M|}\phi(\bm{x}')\big|_{\underline{a}}^{(\mathring{c}^M,\, b^{-M})} \\
= &~ \sum_{M\subseteq \mathcal{M}(\underline{a},\, c):~ s \notin M}(-1)^{|M|}\phi(\bm{x})\big|_{\underline{a}}^{(c^s,\,\mathring{c}^M,\, b^{-M\cup\{s\}})}
-\sum_{M\subseteq \mathcal{M}(\underline{a},\, c):~ s \notin M}(-1)^{|M|}\phi(\bm{x}')\big|_{\underline{a}}^{(c^s,\,\mathring{c}^M,\, b^{-M\cup \{s\}})} \qquad \textrm{recall $c^s = b^s$}\\
= &~ ~\,~\, \sum_{M\subseteq \mathcal{M}(\underline{a},\, c):~s \notin M}(-1)^{|M|}\phi(\bm{x})\big|_{\underline{a}}^{(c^s,\, \mathring{c}^M,\, b^{-M\cup \{s\}})}-\sum_{M\subseteq \mathcal{M}(\underline{a},\, c):~s \notin M}(-1)^{|M|}\phi(\bm{x}')\big|_{\underline{a}}^{(c^s,\, \mathring{c}^M,\, b^{-M\cup \{s\}})}\\
&~ +\sum_{M \subseteq \mathcal{M}(\underline{a},\, c):~s \in M}(-1)^{|M|}
\left[\phi(\bm{x})\big|_{\underline{a}}^{(\mathring{c}^{M},\,  b^{-M})}
-\phi(\bm{x}')\big|_{\underline{a}}^{(\mathring{c}^{M},\,  b^{-M})}\right]
\qquad \textrm{by Eqn.~(\ref{eqn:adding})}\\
= &~ ~\,~\,\left[\sum_{M\subseteq \mathcal{M}(\underline{a},\, c):~ s\notin M}(-1)^{|M|}\phi(\bm{x})\big|_{\underline{a}}^{(c^s,\, \mathring{c}^M,\, b^{-M\cup \{s\}})}
+\sum_{M \subseteq \mathcal{M}(\underline{a},\, c):~s \in M}(-1)^{|M|}\phi(\bm{x})\big|_{\underline{a}}^{(\mathring{c}^s,\,\mathring{c}^{M\backslash \{s\}},\,  b^{-M})}
\right]\\
&~ -\left[\sum_{M\subseteq \mathcal{M}(\underline{a},\, c):~ s\notin M}(-1)^{|M|}\phi(\bm{x}')\big|_{\underline{a}}^{(c^s,\, \mathring{c}^M,\, b^{-M\cup \{s\}})}
+\sum_{M \subseteq \mathcal{M}(\underline{a},\, c):~s \in M}(-1)^{|M|}\phi(\bm{x}')\big|_{\underline{a}}^{( \mathring{c}^s,\,\mathring{c}^{M\backslash \{s\}},\,  b^{-M})}
\right]\\
= &~ \sum_{M\subseteq \mathcal{M}(\underline{a},\, c)}(-1)^{|M|}\phi(\bm{x})\big|_{\underline{a}}^{(\mathring{c}^M,\, b^{-M})}-\sum_{M\subseteq \mathcal{M}(\underline{a},\, c)}(-1)^{|M|}\phi(\bm{x}')\big|_{\underline{a}}^{( \mathring{c}^M,\, b^{-M})}\\
= &~ \phi(\bm{x})\big|_{c}^{b}-\phi(\bm{x}')\big|_{c}^{b} \qquad \textrm{by Fact \ref{fact:setcombination}}\\
= &~ \sum_{z^{-s} \in \langle c^{-s},\, b^{-s}\rangle}\big[\phi(\bm{x})[(x_i^s, z^{-s})]- \phi(\bm{x}')[(x_i^s, z^{-s})]\big]\qquad \textrm{recall $c^s = b^s = x_i^s$}\\
\geq &~ 0,\qquad \textrm{by statement (iii) of Lemma \ref{lem:neighbordominance}, as required.}
\end{align*}
This proves the Lemma. Hence, $\mathscr{C}$ is a copula w.r.t.~$\phi^1, \dots, \phi^m$. 
We complete the verification of Step 3.
Hence, $\varphi$ is a voting via a copula.
This completes the verification of the necessity part, and hence proves the Theorem.
\end{proof}

\section{Proof of Proposition \ref{prop:grd}}\label{app:grd}

We first show the sufficiency part.
Let $\varphi: \mathbb{D}^n \rightarrow \Delta(A)$ be a voting via a copula, where the marginal voting schemes $\phi^1, \dots, \phi^m$ are random dictatorships, and the copula $\mathscr{C}:[0,1]^m \rightarrow [0,1]$ w.r.t.~$\phi^1, \dots, \phi^m$ satisfies disjoint additivity.
For each $s \in \mathcal{M}$, let $\varepsilon^s: N\rightarrow [0,1]$ be the dictatorial-coefficient function associated to $\phi^s$.
It is clear that $\varphi$ is invariant.
To show that $\varphi$ is a generalized random dictatorship,
we construct a function $\gamma: N^m \rightarrow \mathbb{R}$ as follows:
for each voter sequence $(i^1, \dots, i^m) \in N^m$, let
$\gamma(i^1, \dots, i^m) = \mathscr{C}\big(\varepsilon^1(i^1), \dots, \varepsilon^m(i^m)\big)$.
Clearly, $\gamma(i^1, \dots, i^m) \geq 0$ for all $(i^1, \dots, i^m) \in N^m$.
Next, we calculate 
\begin{align*}
\sum_{(i^1,\, \dots,\, i^m) \in N^m} \gamma(i^1, \dots, i^m) 
= &~ \sum_{(i^1,\, \dots,\, i^{m-1}) \in N^{m-1}} \left[\sum_{i^m \in N}  \mathscr{C}\big(\varepsilon^1(i^1), \dots, \varepsilon^{m-1}(i^{m-1}), \varepsilon^m(i^m)\big)\right]\\
= &~ \sum_{(i^1,\, \dots,\, i^{m-1}) \in N^{m-1}} \mathscr{C}\Big(\varepsilon^1(i^1), \dots, \varepsilon^{m-1}(i^{m-1}), \varepsilon^m(N)\Big)\quad \textrm{by disjoint additivity}\\
= &~ \sum_{(i^1,\, \dots,\, i^{m-1}) \in N^{m-1}} \mathscr{C}\big(\varepsilon^1(i^1), \dots, \varepsilon^{m-1}(i^{m-1}), 1\big)\\
= &~ \mathscr{C}(1, \dots, 1)\qquad \textrm{by repetetion}\\
= &~ 1. \qquad \textrm{by groundedness}
\end{align*}
Hence, $\gamma$ is a generalized dictatorial-coefficient function.

Given $s \in \mathcal{M}$, $a^s \in A^s$ and $\bm{x}^s \coloneqq (x_1^s, \dots, x_n^s) \in [A^s]^n$,
let $\mathcal{N}(a^s, \bm{x}^s) \coloneqq \{i \in N: x_i^s = a^s\}$.
It is clear that $\mathcal{J}(\underline{a}^s, \bm{x}^s) = \mathcal{N}(\underline{a}^s, \bm{x}^s)$ and
$\mathcal{J}(a^s, \bm{x}^s) = \mathcal{J}(\mathring{a}^s, \bm{x}^s)\cup\mathcal{N}(a^s, \bm{x}^s)$ for each $a^s \in A^s\backslash \{\underline{a}^s\}$,
where $\mathcal{J}(\mathring{a}^s, \bm{x}^s)\cap \mathcal{N}(a^s, \bm{x}^s) = \emptyset$.

\begin{lemma}\label{lem:grdcumulation}
Given $P \in \mathbb{D}^n$,
for each $a \in A$,
we have 
\begin{align*}
\varphi(P)[a] = \sum_{(i^1,\, \dots,\, i^m) \in N^m} \gamma(i^1, \dots, i^m)
\bm{1}\Big(\big(r_1(P_{i^1})^1, \dots, r_1(P_{i^m})^m \big) = a\Big).
\end{align*}
\end{lemma}

\begin{proof}
For notational convenience, let $r_1(P_i) \coloneqq x_i$ for each $i \in N$ and
$\bm{x}^s \coloneqq (x_1^s, \dots, x_n^s)$ for each $s \in \mathcal{M}$.
First, by Eqn.~(\ref{eqn:construction}) and random dictatorships of $\phi^1, \dots, \phi^m$, we know
\begin{align*}
\varphi(P)[\underline{a}]
=&~ \mathscr{C}\big(\phi^1(\bm{x}^1)[\underline{a}^1], \dots, \phi^m(\bm{x}^m)[\underline{a}^m]\big)\\
=&~ \mathscr{C}\Big(\varepsilon^1\big(\mathcal{N}(\underline{a}^1, \bm{x}^1)\big), \dots, \varepsilon^m\big(\mathcal{N}(\underline{a}^m, \bm{x}^m)\big)\Big)\\
=&~ \sum_{i^1 \in \mathcal{N}(\underline{a}^1,\, \bm{x}^1)}\mathscr{C}\Big(\varepsilon^1(i^1), \varepsilon^2\big(\mathcal{N}(\underline{a}^2, \bm{x}^2)\big),\dots, \varepsilon^m\big(\mathcal{N}(\underline{a}^m, \bm{x}^m)\big)\Big) \quad \textrm{by disjoint additivity}\\
=&~ \sum_{i^1 \in \mathcal{N}(\underline{a}^1,\, \bm{x}^1)}\dots \sum_{i^m \in \mathcal{N}(\underline{a}^m,\, \bm{x}^m)}\mathscr{C}\big(\varepsilon^1(i^1),\dots, \varepsilon^m(i^m)\big) \quad \textrm{by repetition}\\
= &~ \sum_{(i^1,\,\dots\, i^m) \in \mathcal{N}(\underline{a}^1, \,\bm{x}^1) \times \dots \times \mathcal{N}(\underline{a}^m, \,\bm{x}^m)} \mathscr{C}\big(\varepsilon^1(i^1), \dots, \varepsilon^m(i^m)\big)\\
= &~ \sum_{(i^1,\,\dots\, i^m) \in \mathcal{N}(\underline{a}^1,\, \bm{x}^1) \times \dots \times \mathcal{N}(\underline{a}^m, \,\bm{x}^m)}  \gamma(i^1, \dots, i^m)\\
= &~ \sum_{(i^1,\,\dots\, i^m) \in N^m}  \gamma(i^1, \dots, i^m) \bm{1}\Big(\big(x_{i^1}^1, \dots, x_{i^m}^m\big) = \underline{a}\Big).
\end{align*}
Thus, the Lemma holds for $\varphi(P)[\underline{a}]$.
Henceforth,
we fix an arbitrary $a \in A\backslash \{\underline{a}\}$ and show that the Lemma holds for 
$\varphi(P)[a]$.
It is clear that $\mathcal{M}(\underline{a}, a) \neq \emptyset$.
For notational convenience, let $\mathcal{J}^s \coloneqq \mathcal{J}(a^s, \bm{x}^s)$ and 
$\mathcal{N}^s \coloneqq \mathcal{N}(a^s, \bm{x}^s)$ for each $s \in \mathcal{M}$, and
$\mathring{\mathcal{J}}^s \coloneqq \mathcal{J}(\mathring{a}^s, \bm{x}^s)$ for each $s \in \mathcal{M}(\underline{a}, a)$.
For each $M \subseteq \mathcal{M}(\underline{a}, a)$,
by Eqn.~(\ref{eqn:construction}) and random dictatorships of $\phi^1, \dots, \phi^m$,
we first calculate
\begin{align}
&~ \varphi(P)\big|_{\underline{a}}^{\left(\mathring{a}^{M},\, a^{-M}\right)}\notag\\
= &~ \mathscr{C}
\left(\big(\phi^t(\bm{x}^t)\big|_{\underline{a}^t}^{\mathring{a}^t}\big)_{t \in M},
\big(\phi^{\tau}(\bm{x}^{\tau})\big|_{\underline{a}^{\tau}}^{a^{\tau}}\big)_{\tau \notin M}
\right) \quad \textrm{by Lemma \ref{lem:cumulation}}\notag\\
= &~ \mathscr{C}
\left(\big(\phi^t(\bm{x}^t)\big|_{\underline{a}^t}^{\mathring{a}^t}\big)_{t \in M},
\big(\phi^s(\bm{x}^s)\big|_{\underline{a}^s}^{a^s}\big)_{s \in \mathcal{M}(\underline{a},\, a)\backslash M},
\big(\phi^{\tau}(\bm{x}^{\tau})\big|_{\underline{a}^{\tau}}^{a^{\tau}}\big)_{\tau \notin \mathcal{M}(\underline{a},\, a)}
\right)\notag\\
= &~ \mathscr{C}
\left(\Big(\varepsilon^t\big(\mathcal{J}(\mathring{a}^t,\bm{x}^t)\big)\Big)_{t \in M},
\Big(\varepsilon^s\big(\mathcal{J}(a^s,\bm{x}^s)\big)\Big)_{s \in \mathcal{M}(\underline{a},\, a)\backslash M},
\Big(\varepsilon^{\tau}\big(\mathcal{J}(a^{\tau},\bm{x}^{\tau})\big)\Big)_{\tau \notin \mathcal{M}(\underline{a},\, a)}
\right)\notag\\
= &~ \mathscr{C}
\left(
\big(\varepsilon^t(\mathring{\mathcal{J}}^t)\big)_{t \in M},
\big(\varepsilon^s(\mathring{\mathcal{J}}^s \cup \mathcal{N}^s)\big)_{s \in \mathcal{M}(\underline{a},\, a)\backslash M},
\big(\varepsilon^{\tau}(\mathcal{N}^{\tau})\big)_{\tau \notin \mathcal{M}(\underline{a},\, a)}
\right)~~
\begin{array}{l}
\footnotesize{\textrm{recall $\mathcal{J}^{\tau}(a^{\tau},\bm{x}^{\tau}) = \mathcal{N}^{\tau}(a^{\tau},\bm{x}^{\tau})$}}\\[-0.4em]
\footnotesize{\textrm{for each $\tau \in \mathcal{M}\backslash \mathcal{M}(\underline{a}, a)$}}
\end{array}\notag\\
= &~ 
\sum_{\tilde{M} \subseteq \mathcal{M}(\underline{a},\, a)\backslash M}\mathscr{C}
\left(\big(\varepsilon^t(\mathring{\mathcal{J}}^t)\big)_{t \in M},
\big(\varepsilon^{\nu}(\mathring{\mathcal{J}}^{\nu})\big)_{\nu \in \tilde{M}},
\big(\varepsilon^s(\mathcal{N}^s)\big)_{s \in \mathcal{M}(\underline{a},\, a)\backslash \left[M\cup \tilde{M}\right]},
\big(\varepsilon^{\tau}(\mathcal{N}^{\tau})\big)_{\tau \notin \mathcal{M}(\underline{a},\, a)}
\right) ~
{\footnotesize \left.
\begin{array}{l}
\textrm{by disjoint}\\[-0.4em] 
\textrm{additivity}
\end{array}
\right.}
\notag\\
=&~\sum_{\tilde{M}\subseteq \mathcal{M}(\underline{a}, \, a)\backslash M}
\mathscr{C}\left(
\big(\varepsilon^t(\mathring{\mathcal{J}}^t)\big)_{t \in M\cup \tilde{M}},
\big(\varepsilon^s(\mathcal{N}^s)\big)_{s\notin M\cup \tilde{M}}
\right)\notag\\
=&~\sum_{\widehat{M}\subseteq \mathcal{M}(\underline{a}, \, a): ~M \subseteq \widehat{M}}
\mathscr{C}\left(
\big(\varepsilon^t(\mathring{\mathcal{J}}^t)\big)_{t \in \widehat{M}},
\big(\varepsilon^s(\mathcal{N}^s)\big)_{s\notin \widehat{M}}
\right)\notag\\
=&~\sum_{\widehat{M}\subseteq \mathcal{M}(\underline{a}, \, a)}
\mathscr{C}\left(
\big(\varepsilon^t(\mathring{\mathcal{J}}^t)\big)_{t \in \widehat{M}},
\big(\varepsilon^s(\mathcal{N}^s)\big)_{s\notin \widehat{M}}
\right)\bm{1}\big(M \subseteq \widehat{M}\big)
\end{align} 
Then, by Fact \ref{fact:setcombination}, we have
\begin{align}
\varphi(P)[a] 
= &~ \sum_{M \subseteq \mathcal{M}(\underline{a},\, a)} (-1)^{|M|} \varphi(P)\big|_{\underline{a}}^{\left(\mathring{a}^{M},\, a^{-M}\right)}\notag\\
= &~  \sum_{M \subseteq \mathcal{M}(\underline{a},\, a)}
\sum_{\widehat{M}\subseteq \mathcal{M}(\underline{a}, \, a)}(-1)^{|M|}
\mathscr{C}\left(
\big(\varepsilon^t(\mathring{\mathcal{J}}^t)\big)_{t \in \widehat{M}},
\big(\varepsilon^s(\mathcal{N}^s)\big)_{s\notin \widehat{M}}
\right)\bm{1}\big(M \subseteq \widehat{M}\big)\notag\\
= &~  
\sum_{\widehat{M}\subseteq \mathcal{M}(\underline{a}, \, a)}
\mathscr{C}\left(
\big(\varepsilon^t(\mathring{\mathcal{J}}^t)\big)_{t \in \widehat{M}},
\big(\varepsilon^s(\mathcal{N}^s)\big)_{s\notin \widehat{M}}
\right)\left[\sum_{M \subseteq \widehat{M}}
(-1)^{|M|}\right]\notag\\
= &~ \mathscr{C}\left(
\varepsilon^1(\mathcal{N}^1), \dots, \varepsilon^m(\mathcal{N}^m)
\right)\label{eqn:reduction}\\
=&~ \sum_{(i^1,\, \dots,\, i^m) \in \mathcal{N}^1\times \dots \times \mathcal{N}^m}
\mathscr{C}\big(\varepsilon^1(i^1), \dots, \varepsilon^m(i^m)\big)\quad \textrm{by disjoint additivity}\notag\\
=&~ \sum_{(i^1,\, \dots,\, i^m) \in \mathcal{N}^1\times \dots \times \mathcal{N}^m}
\gamma(i^1, \dots, i^m)\notag\\
=&~ \sum_{(i^1,\, \dots,\, i^m) \in N^m}
\gamma(i^1, \dots, i^m)\bm{1}\Big(\big(x_{i^1}^1, \dots, x_{i^m}^m\big) = a\Big),\quad \textrm{as required,}\notag
\end{align}
where Eqn.~(\ref{eqn:reduction}) follows from the fact $\sum\nolimits_{M \subseteq \widehat{M}} (-1)^{|M|} = 0$
for all non-empty $\widehat{M} \subseteq \mathcal{M}(\underline{a}, a)$.
This proves the Lemma, and hence completes the verification of the sufficiency part.
\end{proof} 

Next, we show the necessity part.
Let $\varphi: \mathbb{D}^n \rightarrow \Delta(A)$ be an invariant generalized random dictatorship,
where the generalized dictatorial-coefficient function is $\gamma: N^m \rightarrow [0,1]$ and the induced dictatorial-coefficient function is $\gamma^s : N \rightarrow [0,1]$ for each $s \in \mathcal{M}$.
For each $s \in \mathcal{M}$, let $\phi^s: [A^s]^n \rightarrow [0,1]$ be the random dictatorship associated to $\gamma^s$.
We first induce a copula $\mathscr{C}: [0,1]^m \rightarrow [0,1]$ w.r.t.~$\phi^1, \dots, \phi^m$.
The, we show that
$\mathscr{C}$ satisfies disjoint additivity, and $\varphi$ is the corresponding voting via a copula.

Note that both the domain $\mathbb{D}$ and the multidimensional single-peaked domain $\mathbb{D}_<$ are minimally rich. 
As a generalized random dictatorship, $\varphi$ satisfies the tops-only property.
Hence, we can construct an RSCF $\psi: \mathbb{D}_<^n \rightarrow \Delta(A)$ as follows:
for all $P \in \mathbb{D}_<^n$ and $\hat{P} \in \mathbb{D}^n$ with $r_1(P_i) = r_1(\hat{P}_i)$ for all $i \in N$, let $\psi(P) = \varphi(\hat{P})$.
By construction, $\psi: \mathbb{D}_<^n \rightarrow \Delta(A)$ is an invariant generalized random dictatorship
associated to the generalized dictatorial-coefficient function $\gamma$, and hence is an unanimous, invariant and strategy-proof RSCF.
Immediately, we by the Theorem know that $\psi$ is a voting via a copula, where the marginal voting schemes are $\psi^1, \dots, \psi^m$ and the copula w.r.t.~$\psi^1, \dots, \psi^m$ is $\mathscr{C}: [0,1]^m \rightarrow [0,1]$.

\begin{lemma}\label{lem:rd}
For each $s \in \mathcal{M}$ and $\bm{x}^s \in [A^s]^n$, $\psi^s(\bm{x}^s) = \phi^s(\bm{x}^s)$.
\end{lemma}

\begin{proof}
Given $s \in \mathcal{M}$ and $\bm{x}^s \coloneqq (x_1^s, \dots, x_n^s) \in [A^s]^n$, we have 
a preference profile $P \coloneqq (P_1, \dots, P_n)\in \mathbb{D}_<^n$ such that $r_1(P_i)^s = x_i^s$ for all $i \in N$.
Given $a^s \in A^s$,
we calculate
\begin{align*}
\psi^s(\bm{x}^s)[a^s]
= &~ \sum_{x^{-s} \in A^{-s}}\psi(P)[(a^s, x^{-s})]\quad 
\textrm{by Lemma \ref{lem:marginal} in the proof of the Theorem}
\\
= &~ \sum_{(i^1, \, \dots,\, i^m) \in N^m: ~x_{i^s}^s = a^s}\gamma(i^1, \dots, i^m)\quad \textrm{by the definition of generalized random dictatorship}\\
= &~ \sum_{i \in N:~x_{i}^s = a^s}\left[\sum_{(i^1, \, \dots,\, i^m) \in N^m:~i^s = i}\gamma(i^1, \, \dots,\, i^m)\right]\\
= &~ \sum_{i \in N:~x_i^s = a^s} \gamma^s(i) \quad \textrm{by the definition of $\gamma^s$}\\
= &~ \phi^s(\bm{x}^s)[a^s]
\end{align*}
This proves the Lemma, and hence $\mathscr{C}$ is also a copula w.r.t.~$\phi^1, \dots, \phi^m$.
\end{proof}

\begin{lemma}
Function $\mathscr{C}$ satisfies disjoint additivity.
\end{lemma}

\begin{proof}
Given $s \in \mathcal{M}$, non-empty $J^s, J^{s\, \prime} \subseteq N$,
let 
$\alpha^s \coloneqq \varepsilon^s(J^s)\in \textrm{CR}(\phi^s)$, $\beta^s \coloneqq \varepsilon^s(J^{s\, \prime}) \in \textrm{CR}(\phi^s)$ and $J^s \cap J^{s\, \prime} = \emptyset$.  
For each $t \in \mathcal{M}\backslash \{s\}$, given $\alpha^t \in \textrm{CR}(\phi^t)$,
we clearly have $J^t \subseteq N$ such that $\gamma^t(J^t) = \alpha^t$.
We show $\mathscr{C}(\alpha^s+\beta^s, \alpha^{-s})= \mathscr{C}(\alpha^s, \alpha^{-s})+\mathscr{C}(\beta^s, \alpha^{-s})$.

We first construct a voting profile $\bm{x} \coloneqq (x_1, \dots, x_n) \in A^n$ such that 
(i) $[i \in J^s] \Rightarrow [x_i^s = \underline{a}^s]$ and $[i \notin J^s] \Rightarrow [x_i^s = \overline{a}^s]$, and 
(ii) for all $t \in \mathcal{M}\backslash \{s\}$,
$[i \in J^t] \Rightarrow [x_i^t = \underline{a}^t]$ and $[i \notin J^t] \Rightarrow [x_i^t = \overline{a}^t]$.
By Lemma \ref{lem:rd}, it is clear that $\psi^s(\bm{x}^s)[\underline{a}^s] = \phi^s(\bm{x}^s)[\underline{a}^s]= \gamma^s(J^s)$ and
$\psi^t(\bm{x}^t)[\underline{a}^t] = \phi^t(\bm{x}^t)[\underline{a}^t] = \gamma^t(J^t)$ for all $t \in \mathcal{M}\backslash \{s\}$.
Then, given a preference profile $P \in \mathbb{D}_<^n$ such that $r_1(P_i) = x_i$ for all $i \in N$, we calculate
$\mathscr{C}(\alpha^s, \alpha^{-s})=
\mathscr{C}\Big(\gamma^s(J^s), \big(\gamma^t(J^t)\big)_{t \neq s}\Big)
=  \mathscr{C}\Big(\psi^s(\bm{x}^s)[\underline{a}^s], \big(\psi^t(\bm{x}^t)[\underline{a}^t]\big)_{t \neq s}\Big)
=  \psi(P)[\underline{a}]
=\sum\nolimits_{(i^1, \, \dots,\, i^m) \in N^m}\gamma(i^1, \dots, i^m)
\bm{1}\big(x_{i^s}^s = \underline{a}^s~\textrm{for all}~s \in \mathcal{M}\big)
=\sum\nolimits_{(i^1, \, \dots,\, i^m) \in J^1 \times \dots \times J^m}\gamma(i^1, \dots, i^m)
=\sum\nolimits_{(i^1, \, \dots,\, i^s,\, \dots,\, i^m) \in J^1 \times \dots \times J^s \times \dots \times J^m}\gamma(i^1, \dots,i^s, \dots, i^m)$.
Symmetrically, we have
$\mathscr{C}(\beta^s, \alpha^{-s})= \sum\nolimits_{(i^1, \, \dots,\, i^s,\, \dots,\, i^m) \in J^1 \times \dots \times J^{s\,\prime} \times \dots \times J^m}\gamma(i^1, \dots,i^s, \dots, i^m)$ and 
$\mathscr{C}(\alpha^s+\beta^s, \alpha^{-s}) = \sum\nolimits_{(i^1, \, \dots,\, i^s,\, \dots,\, i^m) \in J^1 \times \dots \times [J^s \cup J^{s\,\prime}] \times \dots \times J^m}\gamma(i^1, \dots,i^s, \dots, i^m)$.
This clearly implies $\mathscr{C}(\alpha^s+\beta^s, \alpha^{-s})= \mathscr{C}(\alpha^s, \alpha^{-s})+\mathscr{C}(\beta^s, \alpha^{-s})$, as required.
This proves the Lemma, and hence completes the verification of necessity part.
\end{proof}

\section{Proof of Corollary \ref{cor:equalgrd}}\label{app:equalgrd}

The sufficiency part holds evidently. We focus on showing the necessity part.
Let $\varphi: \mathbb{D}_{\textrm{S}}^n \rightarrow \Delta(A)$ be an anonymous, invariant, unanimous and strategy-proof RSCF.
Immediately, by Corollary \ref{cor:grd}, we know that $\varphi$ is a voting via a copula,
where the marginal voting scheme $\phi^s:[A^s]^n \rightarrow \Delta(A^s)$ for each $s \in \mathcal{M}$ is a random dictatorship, and the copula $\mathscr{C}: [0,1]^m \rightarrow [0,1]$ w.r.t.~$\phi^1, \dots, \phi^m$ satisfies disjoint additivity.
For each $s \in \mathcal{M}$, let $\varepsilon^s: N \rightarrow [0,1]$ be the dictatorial-coefficient function associated to $\phi^s$.
Since $\varphi$ is anonymous,
we by Appendix \ref{app:sm}-\ref{app:anonymity} know that $\phi^1, \dots, \phi^m$ are anonymous, which imply $\varepsilon^s(i) = 1/n$ for all $s \in \mathcal{M}$ and $i \in N$.
Moreover, by the proof of the sufficiency part of Proposition \ref{prop:grd},
we can construct a generalized dictatorial-coefficient function $\gamma: N^m \rightarrow [0,1]$ such that
$\gamma(i^1, \dots, i^m) = \mathscr{C}\big(\varepsilon^1(i^1), \dots, \varepsilon^m(i^m))
= \mathscr{C}(1/n, \dots, 1/n)$ for all $(i^1, \dots, i^m) \in N^m$ and reframe $\varphi$ as a generalized random dictatorship associated to $\gamma$.
This immediately implies $\gamma(i^1, \dots, i^m) = 1\big/n^m$ for all $(i^1, \dots, i^m) \in N^m$.
Therefore, $\varphi$ is the equal generalized random dictatorship.

\section{Supplementary Material}\label{app:sm}

\subsection{No generalized random dictatorship satisfies both criteria of the board}
\label{app:nogrd}

For notational consistency, we refer to Projects $\alpha$ and $\beta$ as components 1 and 2 respectively.
Suppose by contradiction that there is a generalized random dictatorship satisfying both criteria of the board. 
Let $\gamma: \{\textrm{Adam}, \textrm{Beth}\}^2 \rightarrow [0,1]$ be the corresponding generalized dictatorial-coefficient function, and $\gamma^1: \{\textrm{Adam}, \textrm{Beth}\} \rightarrow [0,1]$ and $\gamma^2: \{\textrm{Adam}, \textrm{Beth}\} \rightarrow [0,1]$ be the induced dictatorial-coefficient functions.
To meet the first criterion,
it has to be $\gamma^1(\textrm{Adam})> \gamma^1(\textrm{Beth})>0$ and
$\gamma^2(\textrm{Beth})> \gamma^2(\textrm{Adam})>0$.
Meanwhile, consider the following three preference profiles $(P_{\textrm{Adam}}, P_{\textrm{Beth}}), (P_{\textrm{Adam}}', P_{\textrm{Beth}}')$ and $(P_{\textrm{Adam}}'', P_{\textrm{Beth}}'')$ where
$r_1(P_{\textrm{Adam}}) = (0,0)$, $r_1(P_{\textrm{Beth}}) = (1,1)$, $r_1(P_{\textrm{Adam}}') = (1,0)$, $r_1(P_{\textrm{Beth}}') = (0,1)$, $r_1(P_{\textrm{Adam}}'') = (1,1)$ and $r_1(P_{\textrm{Beth}}'') = (0,0)$.
Clearly, Adam and Beth have polar opposite top recommendations at each preference profile.
Moreover, we notice that at these three preference profiles, 
the outcome $(0,0)$ is uniquely assembled by the voter sequences $(\textrm{Adam},\textrm{Adam}), (\textrm{Beth}, \textrm{Adam})$ and $(\textrm{Beth},\textrm{Beth})$ respectively, and hence by definition receives the probabilities $\gamma(\textrm{Adam}, \textrm{Adam})$, $\gamma(\textrm{Beth},\textrm{Adam})$ and $\gamma(\textrm{Beth},\textrm{Beth})$ respectively, which are all pushed to be $0$ according to the second criterion. 
Consequently, we induce a contradiction: $\gamma^1(\textrm{Beth}) = \gamma(\textrm{Beth},\textrm{Adam})+\gamma(\textrm{Beth},\textrm{Beth}) = 0$ and $\gamma^2(\textrm{Adam}) = \gamma(\textrm{Adam},\textrm{Adam})+\gamma(\textrm{Beth},\textrm{Adam}) = 0$.

\subsection{Product generalized random dictatorships}\label{app:productgrd}

Given a product generalized random dictatorship $\varphi: \mathbb{D}^n \rightarrow \Delta(A)$,
let $\gamma: N^m\rightarrow [0,1]$ be the corresponding generalized dictatorial-coefficient function and
$\gamma^s: N \rightarrow [0,1]$ for each $s \in \mathcal{M}$ be the induced dictatorial-coefficient function.
For each $s \in \mathcal{M}$, let $\phi^s:[A^s]^n \rightarrow \Delta(A^s)$ be the random dictatorship associated to $\gamma^s$.
We claim that $\varphi$ is a voting via the product copula $\mathcal{C}^{\textrm{Prod}}$,
where all marginal voting schemes are $\phi^1, \dots, \phi^m$.
Given $P \in \mathbb{D}^n$,
let $r_1(P_i) \coloneqq x_i$ for all $i \in N$ and
$\bm{x}^s \coloneqq (x_1^s, \dots, x_n^s)$ for each $s \in \mathcal{M}$.
For each $a \in A$, we calculate
\begin{align*}
\varphi(P)\big|_{\underline{a}}^{a} 
=&~ \sum_{(i^1,\, \dots,\, i^m) \in N^m} \gamma(i^1, \dots, i^m)\bm{1}\big(x_{i^s}^s \leq^s a^s~\textrm{for all}~s \in \mathcal{M}\big)\\
=&~ \sum_{(i^1,\, \dots,\, i^m) \in N^m} \prod_{s \in \mathcal{M}} \gamma^s(i^s)\bm{1}\big(x_{i^s}^s \leq^s a^s~\textrm{for all}~s \in \mathcal{M}\big)\\
=&~ \sum_{(i^1,\, \dots,\, i^m) \in N^m} \prod_{s \in \mathcal{M}} \Big[\gamma^s(i^s)\bm{1}\big(x_{i^s}^s \leq^s a^s\big)\Big]\\
=&~ \prod_{s \in \mathcal{M}} \left[\sum_{i \in N} \gamma^s(i)\bm{1}\big(x_{i}^s \leq^s a^s\big)\right]\\
=&~ \mathcal{C}^{\textrm{Prod}}\left(\phi^1(\bm{x}^1)\big|_{\underline{a}^1}^{a^1}, \dots, \phi^m(\bm{x}^m)\big|_{\underline{a}^m}^{a^m}\right).
\end{align*}
Then, by Fact \ref{fact:setcombination},
for each $a \in A$, we have 
$\varphi(P)[a] = \sum\nolimits_{M \subseteq \mathcal{M}(\underline{a},\, a)} ~(-1)^{|M|} \varphi(P)\big|_{\underline{a}}^{(\mathring{a}^M,\, a^{-M})}
= \sum\nolimits_{M \subseteq \mathcal{M}(\underline{a},\, a)} ~(-1)^{|M|} \mathcal{C}^{\textrm{Prod}}\left(\big(\phi^s(\bm{x}^s)\big|_{\underline{a}^s}^{\mathring{a}^s}\big)_{s \in M}, \big(\phi^t(\bm{x}^t)\big|_{\underline{a}^t}^{a^t}\big)_{t \notin M}\right)$, as required.

\subsection{A voting via a copula is anonymous if and only if all marginal voting schemes are anonymous}\label{app:anonymity}

Let $\varphi: \mathbb{D}^n \rightarrow \Delta(A)$ be a voting via a copula, 
where marginal voting schemes are $\phi^1, \dots, \phi^m$ and the copula w.r.t.~$\phi^1, \dots, \phi^m$ is $\mathscr{C}: [0,1]^n \rightarrow [0,1]$.
If $\phi^1, \dots, \phi^m$ are all anonymous, it is clear that $\varphi$ satisfies anonymity.
We focus on showing the inverse: if $\varphi$ is anonymous, then $\phi^1, \dots, \phi^m$ all satisfy anonymity.
Suppose by contradiction that $\phi^s:[A^s]^n \rightarrow \Delta(A^s)$ is not anonymous for some $s \in \mathcal{M}$.
Thus, we have a one-to-one function $\sigma: N \rightarrow N$ and 
two marginal voting profiles $\bm{x}^s \coloneqq (x_1^s, \dots, x_n^s)$ and
$\bm{z}^s \coloneqq (x_{\sigma(1)}^s, \dots, x_{\sigma(n)}^s)$ such that $\phi^s(\bm{x}^s) \neq \phi^s(\bm{z}^s)$, which implies
$\phi^s(\bm{x}^s)\big|_{\underline{a}^s}^{a^s} \neq \phi^s(\bm{z}^s)\big|_{\underline{a}^s}^{a^s}$ for some $a^s \in A^s$.
We construct two voting profiles $\bm{x} \coloneqq (x_1, \dots, x_n)$ and $\bm{z}\coloneqq (z_1, \dots, z_n)$ such that $x_i = (x_i^s, \overline{a}^{\,-s})$ and $z_i = (z_i^s, \overline{a}^{\,-s})$ for all $i \in N$.
It is clear that $z_i = x_{\sigma(i)}$ for all $i \in N$.
Given $P, P'\in \mathbb{D}^n$ such that $r_1(P_i) = x_i$ and $P_i' = P_{\sigma(i)}$ for all $i \in N$, it is clear that $r_1(P_i') = r_1(P_{\sigma(i)}) = x_{\sigma(i)} = z_i$ for all $i \in N$.
By anonymity of $\varphi$, we have $\varphi(P) = \varphi(P')$,
which implies $\varphi(P)\big|_{\underline{a}}^{(a^s,\, \overline{a}^{\,-s})} = \varphi(P')\big|_{\underline{a}}^{(a^s,\, \overline{a}^{\,-s})}$.
However, we by Lemma \ref{lem:cumulation} have 
$\varphi(P)\big|_{\underline{a}}^{(a^s, \, \overline{a}^{\,-s})}
= \mathscr{C}\Big(\phi^s(\bm{x}^s)\big|_{\underline{a}^s}^{a^s}, \big(\phi^t(\overline{a}^t, \dots, \overline{a}^t)\big|_{\underline{a}^t}^{\overline{a}^t}\big)_{t\neq s}\Big)
= \mathscr{C}\big(\phi^s(\bm{x}^s)\big|_{\underline{a}^s}^{a^s}, 1, \dots, 1\big)
= \phi^s(\bm{x}^s)\big|_{\underline{a}^s}^{a^s}
\neq \phi^s(\bm{z}^s)\big|_{\underline{a}^s}^{a^s}
= \mathscr{C}\big(\phi^s(\bm{z}^s)\big|_{\underline{a}^s}^{a^s}, 1, \dots, 1\big)
= \mathscr{C}\Big(\phi^s(\bm{z}^s)\big|_{\underline{a}^s}^{a^s}, \big(\phi^t(\overline{a}^t, \dots, \overline{a}^t)\big|_{\underline{a}^t}^{\overline{a}^t}\big)_{t\neq s}\Big)
= \varphi(P')\big|_{\underline{a}}^{(a^s, \, \overline{a}^{\,-s})}$ - a contradiction.
Therefore, all marginal voting schemes $\phi^1, \dots, \phi^m$ must be anonymous.

\subsection{All DSCFs are invariant}\label{app:DSCF}

Fix a DSCF $f: \mathbb{D}^n \rightarrow A$.
Given two preference profiles $P, P' \in \mathbb{D}^n$ and two alternatives $a,b \in A$, 
let $\bm{\lambda} \coloneqq f(P)$, $\bm{\lambda}' \coloneqq f(P')$ and
$\bm{\lambda}^s\big|_{\underline{a}^s}^{a^s} = \bm{\lambda}^{\prime\,s}\big|_{\underline{a}^s}^{b^s}$ for all $s \in \mathcal{M}$.
We show $\bm{\lambda}\big|_{\underline{a}}^{a} = \bm{\lambda}'\big|_{\underline{a}}^{b}$.
Note that both $\bm{\lambda}$ and $\bm{\lambda}'$ are degenerate lotteries. Let $\bm{\lambda}[x] = 1$ and $\bm{\lambda}'[y] =1$ for some $x,y \in A$.
There are two cases: $x \in \langle \underline{a}, a\rangle$ and $x \notin \langle \underline{a}, a\rangle$.
First, let $x \in \langle \underline{a}, a\rangle$, which implies $\bm{\lambda}\big|_{\underline{a}}^{a} = 1$.
Thus, for each $s \in \mathcal{M}$, we have
$\bm{\lambda}^s\big|_{\underline{a}^s}^{a^s} = \sum\nolimits_{z^s \in \langle \underline{a}^s,\, a^s\rangle}\sum\nolimits_{z^{-s} \in A^{-s}} \bm{\lambda}[(z^s, z^{-s})] = \sum\nolimits_{z \in \langle \underline{a},\, (a^s,\, \overline{a}^{\,-s})\rangle}\bm{\lambda}[z] 
=\bm{\lambda}\big|_{\underline{a}}^{(a^s,\, \overline{a}^{\,-s})}
\geq \bm{\lambda}\big|_{\underline{a}}^{a} 
= 1$, which clearly implies
$\bm{\lambda}^s\big|_{\underline{a}^s}^{a^s} = 1$.
Then, we know $\sum\nolimits_{z \in \langle \underline{a},\, (b^s,\, \overline{a}^{\,-s})\rangle}\bm{\lambda}'[z]=\bm{\lambda}^{\prime\,s}\big|_{\underline{a}^s}^{b^s} = \bm{\lambda}^s\big|_{\underline{a}^s}^{a^s} = 1$ for all $s \in \mathcal{M}$, 
which by $\bm{\lambda}'[y] = 1$ implies $y^s \in \langle \underline{a}^s, b^s\rangle$ for all $s \in \mathcal{M}$.
Hence, $y \in \langle \underline{a}, b\rangle$ and $\bm{\lambda}'\big|_{\underline{a}}^{b} =1 =\bm{\lambda}\big|_{\underline{a}}^{a}$, as required.
Next, let $x \notin \langle \underline{a}, a\rangle$. 
Clearly, $\bm{\lambda}\big|_{\underline{a}}^{a} = 0$ and 
$x^s \notin \langle \underline{a}^s, a^s\rangle$ for some $s \in \mathcal{M}$
which implies $x \notin \langle \underline{a}, (a^s, \overline{a}^{\,-s})\rangle$ and hence 
$\bm{\lambda}^s\big|_{\underline{a}^s}^{a^s} = \bm{\lambda}|_{\underline{a}}^{(a^s, \, \overline{a}^{\,-s})}
=0$.
Consequently, we have 
$\sum\nolimits_{z^s \in \langle \underline{a}^s,\, b^s\rangle}\sum\nolimits_{z^{-s} \in A^{-s}}\bm{\lambda}'[(z^s, z^{-s})]=\bm{\lambda}^{\prime\,s}\big|_{\underline{a}^s}^{b^s} = \bm{\lambda}^s \big|_{\underline{a}^s}^{a^s} = 0$, 
which by $\bm{\lambda}'[y] = 1$ implies $y^s \notin \langle \underline{a}^s, b^s\rangle$.
Hence, we have
$y \notin \langle \underline{a}, b\rangle$ and $\bm{\lambda}'\big|_{\underline{a}}^{b} = 0 = \bm{\lambda}\big|_{\underline{a}}^{a}$, as required.

\subsection{Generic generalized random dictatorships are invariant}\label{app:invariantgrd}

A dictatorial-coefficient function $\varepsilon: N \rightarrow [0,1]$ is \textbf{generic}
if given $J, J' \subseteq N$ with $\varepsilon(i)> 0$ for all $i \in J\cup J'$, we have
$[J \neq J']\Rightarrow \big[\varepsilon(J) \neq \varepsilon(J')\big]$.\footnote{For instance, given $N = \{1, 2\}$, let $\varepsilon(1)>0$, $\varepsilon(2)> 0$ and $\varepsilon(1) \neq \varepsilon (2)$.} 
Correspondingly, the random dictatorship associated to a generic dictatorial-coefficient function is called a \textbf{generic random dictatorship}.
Furthermore, a generalized random dictatorship is called a \textbf{generic generalized random dictatorship} if 
for each $s \in \mathcal{M}$, the induced dictatorial-coefficient function is generic.

Let $\varphi: \mathbb{D}^n \rightarrow \Delta(A)$ be a generic generalized random dictatorship,
where the generalized dictatorial-coefficient function is $\gamma: N^m \rightarrow [0,1]$ and
the induced dictatorial-coefficient function is $\gamma^s: N \rightarrow [0,1]$ for each $s \in \mathcal{M}$. 
We show that $\varphi$ is invariant.
Given $P, P' \in \mathbb{D}^n$ and $a, b \in A$, 
let $\bm{\lambda} \coloneqq \varphi(P)$, $\bm{\lambda}' \coloneqq \varphi(P')$ and
$\bm{\lambda}^s\big|_{\underline{a}^s}^{a^s} = \bm{\lambda}^{\prime\, s}\big|_{\underline{a}^s}^{b^s}$ for all $s \in \mathcal{M}$. We show $\varphi(P)\big|_{\underline{a}}^{a}= \varphi(P')\big|_{\underline{a}}^{b}$.
For each $s \in \mathcal{M}$, let 
$J^s \coloneqq \big\{i \in N: r_1(P_i)^s \in \langle \underline{a}^s, a^s\rangle\big\}$,
$\underline{J}^s \coloneqq  \big\{i \in J^s: \gamma^s(i)>0\big\}$,
$J^{s\, \prime} \coloneqq \big\{i \in N: r_1(P_i')^s \in \langle \underline{a}^s, b^s\rangle\big\}$ and 
$\overline{J}^s \coloneqq \big\{i \in J^{s\, \prime}: \gamma^s(i) > 0\big\}$.
It is clear that $\underline{J}^s \subseteq J^s$ and $\overline{J}^s \subseteq J^{s\, \prime}$.
We further calculate
$\bm{\lambda}^s\big|_{\underline{a}^s}^{a^s} 
= \sum\nolimits_{x^s \in \langle \underline{a}^s,\, a^s\rangle}\sum\nolimits_{x^{-s} \in A^{-s}} \varphi(P)[(x^s, x^{-s})]
= \sum\nolimits_{(i^1,\, \dots,\, i^m) \in N^m}\gamma(i^1, \dots, i^m)\bm{1}\big(r_1(P_{i^s})^s \in \langle \underline{a}^s,\, a^s\rangle\big)
= \sum\nolimits_{i \in J^s}\left[\sum\nolimits_{(i^1,\, \dots,\, i^m) \in N^m:~i^s = i}\gamma(i^1, \dots, i^m)\right]
= \sum\nolimits_{i \in J^s}\gamma^s(i)
= \gamma^s(J^s) = \gamma^s(\underline{J}^s)$,
and symmetrically $\bm{\lambda}^{\prime\,s}\big|_{\underline{a}^s}^{b^s} = \gamma^s(\overline{J}^s)$.
Then, we have $\gamma^s(\underline{J}^s) = \bm{\lambda}^s\big|_{\underline{a}^s}^{a^s} 
= \bm{\lambda}^{\prime\,s}\big|_{\underline{a}^s}^{b^s} = \gamma^s(\overline{J}^s)$,
which by genericity of $\varphi$ implies $\underline{J}^s = \overline{J}^s$.
Moreover, for each $i \in [J^s \backslash \underline{J}^s]\cup [J^{s\, \prime} \backslash \overline{J}^s]$, 
since $\sum\nolimits_{i^{-s}\in N^{m-1}}\gamma(i, i^{-s}) = \gamma^s(i) = 0$,
we know $\gamma(i, i^{-s})=0$ for all $i^{-s}\in N^{m-1}$.
Now, we calculate
\begin{align}
\varphi(P)\big|_{\underline{a}}^{a}
=&~ \sum_{(i^1,\, \dots,\, i^m) \in N^m}\gamma(i^1, \dots, i^m) \bm{1}\big(r_1(P_{i^s})^s \in \langle \underline{a}^s, a^s \rangle~\textrm{for all}~s \in \mathcal{M}\big)\notag\\
=&~ \sum_{(i^1,\, \dots,\, i^m) \in N^m}\gamma(i^1, \dots, i^m) \bm{1}\big(i^s \in J^s~\textrm{for all}~s \in \mathcal{M}\big)\notag\\
=&~ \sum_{(i^1,\, \dots,\, i^m) \in J^1 \times \dots \times J^m}\gamma(i^1, \dots, i^m) \notag\\
=&~ \sum_{(i^1,\, \dots,\, i^m) \in J^1 \times \dots \times J^m}\gamma(i^1, \dots, i^m) \bm{1}\big(\gamma(i^1, \dots, i^m)  > 0\big)\notag\\
=&~ \sum_{(i^1,\, \dots,\, i^m) \in \underline{J}^1 \times \dots \times \underline{J}^m}\gamma(i^1, \dots, i^m) \label{eqn:calculationd}\\
=&~ \sum_{(i^1,\, \dots,\, i^m) \in \overline{J}^1 \times \dots \times \overline{J}^m}\gamma(i^1, \dots, i^m) \notag\\
= &~\varphi(P')\big|_{\underline{a}}^{b} \notag \qquad \textrm{analogous to Eqn.~(\ref{eqn:calculationd}), ~as required.}\notag
\end{align}
Therefore, the generic generalized random dictatorship $\varphi$ satisfies invariance.

\subsection{A random dictatorship is invariant if and only if it is generic}\label{app:genericrd}

First, let $\varphi: \mathbb{D}^n \rightarrow \Delta(A)$ be a generic random dictatorship.
Clearly, $\varphi$ is also a generic generalized random dictatorship.
Immediately, Appendix \ref{app:sm}-\ref{app:invariantgrd} implies that $\varphi$ is invariant.

Next, let a random dictatorship $\varphi: \mathbb{D}^n \rightarrow \Delta(A)$ be invariant.
We show that $\varphi$ is generic.
Let $\varepsilon: N \rightarrow [0,1]$ be the corresponding dictatorial-coefficient function.
Suppose by contradiction that $\varphi$ is not generic, \textit{i.e.}, 
there exist two distinct coalitions $J, J' \subseteq N $ such that 
$\varepsilon(i)>0$ for all $i \in J \cup J'$ and $\varepsilon(J) = \varepsilon(J')$.
Let $\underline{J} \coloneqq J\backslash J'$, $\overline{J} \coloneqq J'\backslash J$ and $J^{\ast} \coloneqq N\backslash [\underline{J}\cup \overline{J}]$.
Clearly, $\underline{J}\cap \overline{J} = \emptyset$ and
$\varepsilon(\underline{J}) = \varepsilon(J)-\varepsilon(J\cap J')
= \varepsilon(J')-\varepsilon(J\cap J') = \varepsilon(\overline{J})$.
Since $J$ and $J'$ are distinct, it is clear that either $\underline{J} \neq \emptyset$ or $\overline{J} \neq \emptyset$.
We claim both $\underline{J} \neq \emptyset$ and $\overline{J} \neq \emptyset$.
Suppose by contradiction that $\underline{J} = \emptyset$, which implies $J \subset J'$ and $\overline{J} \neq \emptyset$.
Then, we have $\varepsilon(J) = \varepsilon(J') = \varepsilon(J)+\varepsilon(\overline{J})$,
which implies $\varepsilon(i) = 0$ for all $i \in \overline{J} \subseteq J'$ - a contradiction.
Therefore, $\underline{J} \neq \emptyset$.
Symmetrically, $\overline{J} \neq \emptyset$.
Thus, we have $\varepsilon(\underline{J}) = \varepsilon(\overline{J}) > 0$.

We first construct two voting profiles $\bm{x} \coloneqq (x_1, \dots, x_n), \bm{x}' \coloneqq (x_1', \dots, x_n') \in A^n$ such that
(i) $x_i = (\underline{a}^1, \underline{a}^2, \underline{a}^{\,-\{1,\,2\}})$ for all $i \in \underline{J}$, $x_j = (\overline{a}^1, \overline{a}^2, \underline{a}^{-\{1,\,2\}})$ for all $j \in \overline{J}$, and
$x_{\ell} = \overline{a}$ for all $\ell \in J^{\ast}$, and
(ii) $x_i' = (\underline{a}^1, \overline{a}^2, \underline{a}^{-\{1,\,2\}})$ for all $i \in \underline{J}$, $x_j' = (\overline{a}^1, \underline{a}^2, \underline{a}^{-\{1,\,2\}})$ for all $j \in \overline{J}$, and
$x_{\ell}' = \overline{a}$ for all $\ell \in J^{\ast}$.
Then, we construct two preference profiles $P, P' \in \mathbb{D}^n$ such that
$r_1(P_i) = x_i$ and $r_1(P_i') = x_i'$ for all $i \in N$.
Let $\bm{\lambda} \coloneqq \varphi(P)$ and $\bm{\lambda}' \coloneqq \varphi(P')$ for notational convenience.
Note that for each $s \in \{1,2\}$,
$\bm{\lambda}^s[\underline{a}^s] = \sum\nolimits_{a^{-s} \in A^{-s}}\varphi(P)[(\underline{a}^s, a^{-s})]
= \sum\nolimits_{z \in \langle \underline{a},\, (\underline{a}^s,\, \overline{a}^{\,-s})\rangle}\varphi(P)[z]
= \sum\nolimits_{i \in N}\varepsilon_i\bm{1}\big(x_i \in \langle \underline{a}, (\underline{a}^s, \overline{a}^{\,-s})\rangle\big)
= \sum\nolimits_{i \in N}\varepsilon_i\bm{1}(x_i^s =\underline{a}^s)
= \varepsilon(\underline{J})$ , and symmetrically 
$\bm{\lambda}^t[\underline{a}^t] = \varepsilon(\underline{J}\cup \overline{J})$ for all $t \in \mathcal{M}\backslash \{1,2\}$.
Similarly, $\bm{\lambda}^{\prime\,1}[\underline{a}^1] =\varepsilon(\underline{J})$,
$\bm{\lambda}^{\prime\,2}[\underline{a}^2] =\varepsilon(\overline{J})$ and 
$\bm{\lambda}^{\prime\,t}[\underline{a}^t] = \varepsilon(\underline{J}\cup \overline{J})$ for all $t \in \mathcal{M}\backslash \{1,2\}$.
Thus, we have $\bm{\lambda}^1[\underline{a}^1] =\varepsilon(\underline{J}) = \bm{\lambda}^{\prime\,1}[\underline{a}^1]$,
$\bm{\lambda}^2[\underline{a}^2] =\varepsilon(\underline{J}) = \varepsilon(\overline{J}) = \bm{\lambda}^{\prime\,2}[\underline{a}^2]$ and
$\bm{\lambda}^t[\underline{a}^t] = \varepsilon(\underline{J}\cup \overline{J}) = \bm{\lambda}^{\prime\,t}[\underline{a}^t]$ for all $t \in \mathcal{M}\backslash \{1,2\}$,
which by invariance of $\varphi$ implies $\bm{\lambda}[\underline{a}] = \bm{\lambda}'[\underline{a}]$.
However, by random dictatorship of $\varphi$,
we know $\bm{\lambda}[\underline{a}] = \varphi(P)[\underline{a}] = \sum\nolimits_{i \in N}\varepsilon(i)\bm{1}(x_i = \underline{a}) = \varepsilon(\underline{J}) > 0$ and
$\bm{\lambda}'[\underline{a}] = \varphi(P')[\underline{a}] = \sum\nolimits_{i \in N}\varepsilon(i)\bm{1}(x_i' = \underline{a}) = 0$
- a contradiction.
Therefore, $\varphi$ must be a generic random dictatorship.


\begin{thebibliography}{39}
\newcommand{\enquote}[1]{``#1''}
\expandafter\ifx\csname natexlab\endcsname\relax\def\natexlab#1{#1}\fi

\bibitem[\protect\citeauthoryear{Bahel and Sprumont}{Bahel and Sprumont}{2021}]{BS2021}
\textsc{Bahel, E., and Y.~Sprumont} (2021): \enquote{Strategy-proof choice with monotonic additive preferences,} \emph{Games and Economic Behavior}, 126, 94--99.

\bibitem[\protect\citeauthoryear{Barber{\`a}}{Barber{\`a}}{2011}]{B2011}
\textsc{Barber{\`a}, S.} (2011): \enquote{Strategy-proof social choice,} in
  \emph{the Handbook of Social Choice and Welfare}, vol.~2, 731--831.

%\bibitem[\protect\citeauthoryear{Barber{\`a}, Dutta, and Sen}{Barber{\`a}
%  et~al.}{2001}]{BDS2001}
%\textsc{Barber{\`a}, S., B.~Dutta, and A.~Sen} (2001):
%  \enquote{Strategy-proof social choice correspondences,} \emph{Journal of
%  Economic Theory}, 101(2), 374--394.

\bibitem[\protect\citeauthoryear{Barber{\`a}, Gul, and Stacchetti}{Barber{\`a}
  et~al.}{1993}]{BGS1993}
\textsc{Barber{\`a}, S., F.~Gul, and E.~Stacchetti} (1993):
  \enquote{Generalized median voter schemes and committees,} \emph{Journal of
  Economic Theory}, 61, 262--289.

\bibitem[\protect\citeauthoryear{Barber{\`a}, Mass\'{o}, and Neme}{Barber{\`a}
  et~al.}{1997}]{BMN1997}
\textsc{Barber{\`a}, S., J.~Mass{\'o}, and A.~Neme} (1997):
  \enquote{Voting under constraints,} \emph{Journal of
  Economic Theory}, 76(2), 298--321.
  
\bibitem[\protect\citeauthoryear{Barber{\`a}, Mass\'{o}, and Neme}{Barber{\`a}
  et~al.}{2005}]{BMN2005}
\textsc{Barber{\`a}, S., J.~Mass{\'o}, and A.~Neme} (2005):
  \enquote{Voting by committees under constraints,} \emph{Journal of
  Economic Theory}, 122(2), 185--205.

\bibitem[\protect\citeauthoryear{Barber{\`a}, Sonnenschein, and
  Zhou}{Barber{\`a} et~al.}{1991}]{BSZ1991}
\textsc{Barber{\`a}, S., H.~Sonnenschein, and L.~Zhou} (1991): \enquote{Voting
  by committees,} \emph{Econometrica}, 59, 595--609.
  
\bibitem[\protect\citeauthoryear{Bastianello and LiCalzi}{Bastianello and LiCalzi}{2019}]{BL2019}
\textsc{Bastianello, L. and M.~LiCalzi} (2019): \enquote{The probability to reach an agreement as a foundation for axiomatic bargaining,} \emph{Econometrica}, 87(3), 837--865.

\bibitem[\protect\citeauthoryear{Ju and Shin}{Ju and Shin}{2025}]{JS2025}
\textsc{Ju, B.-G. and H.~Shin} (2025): \enquote{Nash social ordering, its dual and generalizations over normalized well-being profiles,} \href{https://dcollection.snu.ac.kr/public_resource/pdf/000000188016_20261208172855.pdf}{\emph{\textcolor[rgb]{0.00,0.00,1.00}{Working Paper, Seoul National University}}}.

\bibitem[\protect\citeauthoryear{Border and Jordan}{Border and Jordan}{1983}]{BJ1983}
\textsc{Border, K., and J.~Jordan} (1983): \enquote{Straightforward elections, unanimity and phantom voters,} \emph{Review of Economic Studies}, 50(1), 153--170.

\bibitem[\protect\citeauthoryear{Chambers, Masatlioglu, and Yildiz}{Chamber et~al.}{2025}]{CMY2025}
\textsc{Chambers, C., Y.~Masatlioglu, and K.~Yildiz} (2025): \enquote{Ordered probabilistic choice,} \href{https://arxiv.org/abs/2504.01227}{\emph{\textcolor[rgb]{0.00,0.00,1.00}{Working Paper, University of Maryland}}}.

%\bibitem[\protect\citeauthoryear{Chatterji, Roy, Sadhukhan, Sen, and Zeng}{Chatterji et~al.}{2022}]{CRSSZ2022}
%\textsc{Chatterji, S., S. Roy, S. Sadhukhan, A. Sen,  and H. Zeng} (2022): \enquote{Probabilistic fixed ballot rules and hybrid domains,}
%\emph{Journal of Mathematical Economics}, 100, 102656.

%\bibitem[\protect\citeauthoryear{Chatterji, Sanver, and Sen}{Chatterji et~al.}{2013}]{CSS2013}
%\textsc{Chatterji, S., R. Sanver, and A.~Sen} (2013): \enquote{On domains that admit well-behaved strategy-proof social choice functions,}
%\emph{Journal of Economic Theory}, 148, 1050--1073.

\bibitem[\protect\citeauthoryear{Chatterji, Roy, and Sen}{Chatterji et~al.}{2012}]{CRS2012}
\textsc{Chatterji, S., S. Roy, and A.~Sen} (2011): \enquote{The structure of strategy-proof random social choice functions over product domains and lexicographically separable preferences,}
\emph{Journal of Mathmatical Economics}, 48, 353--366.

\bibitem[\protect\citeauthoryear{Chatterji and Zeng}{Chatterji
  and Zeng}{2018}]{CZ2018}
\textsc{Chatterji, S. and H.~Zeng} (2018): \enquote{On random social choice functions with the tops-only property,}
\emph{Games and Economic Behavior}, 109, 413--435.

\bibitem[\protect\citeauthoryear{Chatterji and Zeng}{Chatterji
  and Zeng}{2019}]{CZ2019}
\textsc{Chatterji, S. and H.~Zeng} (2019): \enquote{Random mechanism design on multidimensional domains,}
\emph{Journal of Economic Theory}, 182, 25--105.

%\bibitem[\protect\citeauthoryear{Chatterji and Zeng}{Chatterji
%  and Zeng}{2023}]{CZ2023}
%\textsc{Chatterji, S. and H.~Zeng} (2023): \enquote{A taxonomy of non-dictatorial unidimensional domains,}
%\emph{Games and Economic Behavior}, 137, 228--269.

%\bibitem[\protect\citeauthoryear{Chatterji and Zeng}{Chatterji and
%  Zeng}{2022}]{CZ2023}
%\textsc{Chatterji, S. and H.~Zeng} (2022): \enquote{
%\href{https://arxiv.org/abs/2201.00496}{\textcolor[rgb]{0.00,0.00,1.00}{A taxonomy of non-dictatorial unidimensional domains}},} \emph{mimeo}.

\bibitem[\protect\citeauthoryear{Dutta, Peters, and Sen}{Dutta et~al.}{2002}]{DPS2002}
\textsc{Dutta, B., H.~Peters, and A.~Sen} (2002): \enquote{Strategy-proof probabilistic mechanisms in economies with pure public goods,}
\emph{Journal of Economic Theory}, 106(2), 392--416.

\bibitem[\protect\citeauthoryear{Fan and Patton}{Fan and Patton}{2014}]{FP2014}
\textsc{Fan, Y. and A.~Patton} (2014): \enquote{Copulas in econometrics,}
\emph{Annual Review of Economics}, 6(1), 179--200.

\bibitem[\protect\citeauthoryear{Frick, Iijima, and Ishii}{Frick et~al.}{2022}]{FII2022}
\textsc{Frick, M., R.~Iijima, and Y.~Ishii} (2022): \enquote{Dispersed behavior and perceptions in assortative societies,}
\emph{American Economic Review}, 112(9), 3063--3105.

\bibitem[\protect\citeauthoryear{Gershkov, Moldovanu, and Shi}{Gershkov et~al.}{2017}]{GMS2017}
\textsc{Gershkov, A., B. Moldovanu, and X. Shi} (2017): \enquote{Optimal voting rules,} \emph{Review of Economic Studies}, 84(2), 688--717.

\bibitem[\protect\citeauthoryear{Gershkov, Moldovanu, and Shi}{Gershkov et~al.}{2020}]{GMS2020}
\textsc{Gershkov, A., B. Moldovanu, and X. Shi} (2020): \enquote{Monotonic norms and othogonal issues in multidimensional voting,} \emph{Journal of Economic Theory}, 129, 105103.

\bibitem[\protect\citeauthoryear{Gresik}{Gresik}{2011}]{G2011}
\textsc{Gresik, T.} (2011): \enquote{The effects of statistically dependent values on equilibrium strategies of bilateral $k$-double auctions,} \emph{Games and Economic Behavior}, 72, 139--148.

\bibitem[\protect\citeauthoryear{Gibbard}{Gibbard}{1973}]{G1973}
\textsc{Gibbard, A.} (1973): \enquote{Manipulation of voting schemes: A general result,} \emph{Econometrica}, 587--601.

\bibitem[\protect\citeauthoryear{Gibbard}{Gibbard}{1977}]{G1977}
\textsc{Gibbard, A.} (1977): \enquote{Manipulation of schemes that mix voting with chance,} \emph{Econometrica}, 665--681.

\bibitem[\protect\citeauthoryear{Ehlers,~Peters,~and~Storcken}{Ehlers, et~al.}{2002}]{EPS2002}
\textsc{Ehlers L., H.~Peters, and T.~Storcken} (2002): \enquote{Strategy-proof probabilistic decision schemes for one-dimensional single-peaked preferences,} \emph{Journal of Economic Theory}, 105(2): 408-434.

%\bibitem[\protect\citeauthoryear{Jaworski, Durante, H\"{a}rdle, and Rychlik}{Jaworski, et~al.}{2010}]{JDHR2010}
%\textsc{Jaworski, P., F.~Durante, W.~H\"{a}rdle, and T.~Rychlik} (2010): \enquote{Copula theory and its applications,} \emph{Springer}. 

\bibitem[\protect\citeauthoryear{Kiguchi, Noguchi, and Takahashi}{Kiguchi, et~al.}{2026}]{KNT2026}
\textsc{Kiguchi, N., S.~Noguchi, and Y.~Takahashi} (2026): \enquote{Robustly optimal voting rule,} \emph{Journal of Economic Theory}, 106219.


\bibitem[\protect\citeauthoryear{Kumar, Roy, Sen, Yadav, and Zeng}{Kumar et~al.}{2021}]{KRSYZ2021b}
\textsc{Kumar, U., S. Roy, A. Sen, S. Yadav, and H.~Zeng} (2013): \enquote{Local-global equivalence for unanimous social choice functions,}
\emph{Games and Economic Behavior}, 130, 299--308.


\bibitem[\protect\citeauthoryear{Le~Breton and Sen}{Le~Breton and
  Sen}{1999}]{LS1999}
\textsc{Le~Breton, M. and A.~Sen} (1999): \enquote{Separable preferences,
  strategyproofness and decomposability,} \emph{Econometrica}, 67, 605--628.

\bibitem[\protect\citeauthoryear{Le~Breton and Weymark}{Le~Breton and
  Weymark}{1999}]{LW1999}
\textsc{Le~Breton, M. and J.~Weymark} (1999): \enquote{Strategy-proof social
  choice with continuous separable preferences,} \emph{Journal of Mathematical
  Economics}, 32, 47--85.

\bibitem[\protect\citeauthoryear{Mishra, Nath, and Roy}{Mishra et~al.}{2018}]{MNR2018}
\textsc{Mishra, D., S.~Nath, and S.~Roy} (2018): \enquote{Separability and decomposition in mechanism design with transfers,} \emph{Games and Economic Behavior}, 109, 240--261.

\bibitem[\protect\citeauthoryear{Nelsen}{Nelsen}{2006}]{N2006}
\textsc{Nelsen, R., B.} (2006): \enquote{An Introduction to Copulas,} \emph{Springer}, Second Edition. 

%\bibitem[\protect\citeauthoryear{Kumar, Roy, Sen, Yadav, and Zeng}{Kumar et~al.}{2021}]{KRSYZ2021a}
%\textsc{Kumar, U., S.~Roy, A.~Sen, S.~Yadav, and H.~Zeng} (2021): \enquote{Local-global equivalence in voting models: A characterization and applications,} \emph{Theoretical Economics}, 16, 1195--1220.

%\bibitem[\protect\citeauthoryear{Kumar, Roy, Sen, Yadav, and Zeng}{Kumar et~al.}{2021}]{KRSYZ2021b}
%\textsc{Kumar, U., S.~Roy, A.~Sen, S.~Yadav, and H.~Zeng} (2021): \enquote{Local global equivalence for unanimous social choice functions,} \emph{Games and Economic Behavior}, 130, 299--308.

%\bibitem[\protect\citeauthoryear{Morimoto and Serizawa}{Morimoto and
%  Serizawa}{2015}]{MS2015}
%\textsc{Morimoto, S. and S.~Serizawa} (2015): \enquote{Strategy-proofness and
%  efficiency with non-quasi-linear preferences: A characterization of minimum
%  price Walrasian rule,} \emph{Theoretical Economics}, 10, 445--487.

%\bibitem[\protect\citeauthoryear{Moulin}{Moulin}{1980}]{M1980}
%\textsc{Moulin, H.} (1980): \enquote{On strategy-proofness and single peakedness,} \emph{Public Choice}, 35(4), 437--455.

\bibitem[\protect\citeauthoryear{Reffgen and Svensson}{Reffgen and Svensson}{2012}]{RS2012}
\textsc{Reffgen, A. and L.-G. Svensson} (2012): \enquote{Strategy-proof voting for multiple public goods,} \emph{Theoretical Economics}, 7, 663--688.

\bibitem[\protect\citeauthoryear{Roy and Sadhukhan}{Roy and Sadhukhan}{2023}]{RS2023}
\textsc{Roy, S. and S.~Sadhukhan} (2023): \enquote{Committee formation under constraints through randomized voting rules on separable domains,} \emph{Journal of Economic Theory}, 209, 105648.

\bibitem[\protect\citeauthoryear{Roy, Sadhukhan, and Sen}{Roy et~al.}{2019}]{RSS2019}
\textsc{Roy, S., S.~Sadhukhan, and A.~Sen} (2019): \enquote{Formation of committees through random voting rules,} \emph{Social Design: Essays in Memory of Leonid Hurwicz}, 219--231, Springer.

%\bibitem[\protect\citeauthoryear{Roberts}{Roberts}{1979}]{R1979}
%\textsc{Roberts, K.} (1979): \enquote{The characterization of implementable choice rules,} \emph{Aggregation and Revelation of Preferences}, 321--349, J-J. Laffont (ed.), North Holland Publishing Company.

%\bibitem[\protect\citeauthoryear{Rochet}{Rochet}{1987}]{R1987}
%\textsc{Rochet, J.-C.} (1987): \enquote{A necessary and sufficient condition for rationalizability in a quasi-linear context,} \emph{Journal of Mathematical Economics}, 16, 191--200.



%\bibitem[\protect\citeauthoryear{Sen}{Sen}{2001}]{S2001}
%\textsc{Sen, A.} (2001): \enquote{ Another direct proof of the Gibbard-Satterthwaite theorem,} \emph{Economic Letters}, 70, 381--385.

%\bibitem[\protect\citeauthoryear{Sato}{Sato}{2013}]{S2013}
%\textsc{Sato, S.} (2013): \enquote{A sufficient condition for the equivalence of strategy-proofness and nonmanipulability by preferences adjacent to the sincere one,} \emph{Journal of Economic Theory}, 148, 259--278.

\bibitem[\protect\citeauthoryear{Satterthwaite}{Satterthwaite}{1975}]{S1975}
\textsc{Satterthwaite, M.~A.} (1975): \enquote{Strategy-proofness and Arrow's conditions:
Existence and correspondence theorems for voting procedures and social welfare
functions,} \emph{Journal of Economic Theory}, 10, 187--217.

\bibitem[\protect\citeauthoryear{Sklar}{Sklar}{1959}]{S1959}
\textsc{Sklar, M.} (1959): \enquote{Fonctions de repartition an dimensions et leurs marges,} \emph{Publ. Inst. Statist. Univ. Paris}, 8, 229--231.



\bibitem[\protect\citeauthoryear{Sprumont}{Sprumont}{1995}]{S1995}
\textsc{Sprumont, Y.} (1995): \enquote{Strategyproof collective choice in economic and political environments,} \emph{Canadian Journal of Economics}, 68--107.


\bibitem[\protect\citeauthoryear{Zhou}{Zhou}{1991}]{Z1991}
\textsc{Zhou, L.} (1991): \enquote{Impossibility of strategy-proof mechanisms in economies with pure public goods,} \emph{Review of Economic Studies}, 58(1), 107--119.



\end{thebibliography}
\end{document}